\documentclass[aps,prd,reprint,longbibliography,nofootinbib,amsmath,amssymb]{revtex4-2}

\usepackage{graphicx}
\usepackage{dcolumn}
\usepackage{bm}
\usepackage{hyperref}

\usepackage{CJK} 
\usepackage[dvipsnames]{xcolor}
\usepackage{derivative}
\usepackage{mathrsfs}
\usepackage{tikz}
\usetikzlibrary{arrows.meta,positioning}

\newcommand{\td}[1]{\widetilde{#1}}
\newcommand{\h}[1]{\widehat{#1}}
\newcommand{\ov}[1]{\bar{#1}}
\newcommand{\K}{\mathscr K}
\newcommand{\C}{\mathcal C}
\newcommand{\A}{\mathcal A}
\newcommand{\B}{\mathcal B}
\newcommand{\M}{\mathcal M}
\newcommand{\hodge}[1]{\,{}^{*}#1}
\newcommand{\sg}{\sqrt{\gamma}}

\begin{document}
\begin{CJK*}{UTF8}{mj}
\title{Consistent Covariant Scale-Bridging for Relativistic Astrophysics:\\
From Kinetic Theory to Radiation Magnetohydrodynamics}

\author{Hyerin Cho (조혜린)}
\email{chyerin@caltech.edu}
\affiliation{TAPIR, Mailcode 350-17, California Institute of Technology,
Pasadena, CA 91125, USA}
\affiliation{Walter Burke Institute for Theoretical Physics,
California Institute of Technology, Pasadena, CA 91125, USA}

\author{Elias R. Most}
\email{emost@caltech.edu}
\affiliation{TAPIR, Mailcode 350-17, California Institute of Technology,
Pasadena, CA 91125, USA}
\affiliation{Walter Burke Institute for Theoretical Physics,
California Institute of Technology, Pasadena, CA 91125, USA}

\date{\today}

\begin{abstract}
Simulations of compact object feeding and feedback must resolve the inner
accretion flow and evolve long enough for the outer gas to respond.
Multizone and cyclic zoom methods have bridged these scales in
hot accretion flows without radiation, but their discontinuities in
space and time complicate the interpretation of the evolving flow. Here we
extend the time-dilation method, which avoids these discontinuities
but was only formulated for Newtonian dynamics, to general relativity
with radiation.
We introduce an effective metric that sets a common local clock rate
for matter and radiation and derive their general-relativistic
equations from kinetic theory in arbitrary spacetimes.
For a stationary spacetime, the
dilated equations preserve the physical steady solutions. Time-translation symmetry gives local and global energy conservation
for a time-independent clock, and axial symmetry gives the
corresponding angular momentum laws.
We project the induction rate onto curls to preserve the magnetic
divergence constraint. A family of non-ideal fields and currents
preserves the ideal MHD stress and accounts for the energy that this
projection exchanges between the field and the gas. We also propose an
extension with distinct local clocks for matter and radiation. In the
Newtonian limit, a slower clock for radiation recovers the
reduced-speed-of-light approximation.
Tests of Bondi accretion, an Alfv\'en wave, a Blandford--Znajek jet, a
light beam, radiative shocks, and a radiation-driven shell confirm
conservation of energy and momentum, preservation of steady states and undilated
motion, and invariance of locally measured wave speeds.
\end{abstract}

\maketitle
\end{CJK*}

\section{\label{sec:intro}Introduction}

Multiscale problems are ubiquitous in high-energy astrophysics.
The Event Horizon Telescope resolves horizon-scale emission from
M87$^*$ \cite{EventHorizonTelescope:2019dse,EventHorizonTelescope:2019pgp},
while \textit{Chandra} resolves the hot gas near its Bondi radius,
some $100$--$200$ pc away \cite{Russell:2015upa}. The fate of that
gas depends in turn on activity in the nucleus. Repeated outbursts
and jets have inflated cavities and driven shocks into the atmosphere that
feeds the black hole \cite{Forman:2003rc}. In luminous active galactic
nuclei such as quasars, disk winds and radiation can likewise transfer
momentum to the gas supply \cite{Tombesi:2015noa,Hopkins:2026obh}.

How much of the gas captured at the Bondi radius reaches the black
hole, and how much of the released energy returns to that gas?
The answer is central to understanding how black holes and their host
galaxies coevolve \cite{Kormendy:2013dxa}.
X-ray cavities constrain the work done by a jet over its lifetime
\cite{Fabian:2012xr}. In principle, simulations can follow the accreting gas and the
outflow through successive episodes and determine how heating the
atmosphere changes the next supply of fuel. However, typical galaxy formation simulations
lack the resolution near the black hole, so they commonly estimate
unresolved accretion from the resolved gas and deposit
a fraction of the accreted rest-mass energy in the surrounding medium
\cite[e.g.,][]{Vogelsberger:2019ynw,Schaye:2014tpa,Weinberger:2016ueb}. These
subgrid prescriptions differ in the form, location, and efficiency of
the injected energy, and their parameters are calibrated rather than
derived, so the coupling between the black hole and its host remains
highly uncertain.

Through successive zoom-in methods, galaxy simulations have followed
gas inflow from cosmological and galactic scales
down to a hot flow within $10^3 r_g$, where $r_g=GM/c^2$ for black hole mass $M$
\cite{Angles-Alcazar:2020kga,Hopkins:2023ipv,Hopkins:2025zmg,Guo:2024gqc}.
General-relativistic magnetohydrodynamic (GRMHD) simulations, which
resolve the event horizon and therefore consistently capture accretion and
feedback, have similarly
followed stellar
winds to the horizon of Sgr A$^*$ \cite{Ressler:2020voz}. These zoom-in simulations can follow
the inflow, but not the outflow it launches back out to the feeding
scale. As a result, they could not reach inflow--outflow equilibrium.

This limitation comes from the wide range of timescales. The Keplerian timescale
grows as $r^{3/2}$, while the smallest cells
near the horizon set the Courant timestep of a globally stepped explicit
simulation. For an M87-like scale separation, evolving for ten Bondi
times at a horizon timestep of $0.01 r_g/c$ would require
$\gtrsim10^{11}$ steps \cite{Cho:2024wsp}.

One way around this is to reduce the dynamic range artificially and
reach equilibrium in the reduced system. Direct GRMHD calculations evolve
feeding and jet launching together by choosing a smaller Bondi radius.
With Bondi radii of $200$--$10^3r_g$, spinning black holes launched
jets from initially nonrotating \cite{Ressler:2021jjr} and rotating
\cite{Lalakos:2022qhl} magnetized inflows, and the jets propagated
beyond the Bondi radius in the rotating case. Even so, long GRMHD runs of Bondi-like
accretion have only reached inflow equilibrium out to at most $10^3 r_g$
\cite{Lalakos:2025msz}.

A new class of scale-bridging methods has recently overcome this
limitation. The multizone method showed that sampling the inner flow
only intermittently allows a much larger timestep, so that the outer
gas can be evolved over its much longer inflow time
\cite{Cho:2023wqr}. Built on spherical coordinates, the multizone method
achieves this by periodically freezing the inner parts of the domain in
gradual steps. By doing so, it achieved black hole accretion--feedback
equilibrium over eight orders of magnitude in radius, for the first
time \cite{Cho:2024wsp}.
It has since followed jets from the horizon to the host galaxy
\cite{Cho:2025lzq} for various spins and Bondi radii, yielding
self-consistent accretion--feedback subgrid prescriptions
\cite{Cho:2026twg}. Cyclic zoom periodically coarsens the inner
Cartesian grid. Within a central mask it holds the fluid variables
fixed while continuing to evolve the coarsened magnetic field
\cite{Guo:2025sjb}.
For time-dependent feedback, a neural operator can learn the map from one
flow state to a later one \cite{2021arXiv210808481K}. Trained on
resolved inner flows, such an operator has supplied time-varying boundary
fluxes to a coarser accretion calculation \cite{Bhojwani:2025rtn}.

The time-dilation method extends this approach to a continuous
formulation in Newtonian dynamics \cite{Hopkins:2025nxt}.
Because it needs no frozen regions or grid remapping, it can be used in
codes with spherical or Cartesian grids as well as in Lagrangian
particle-based codes.
It advances all radii together and slows the inner flow by a prescribed
local clock factor $a$, shifting rapid inner fluctuations to longer coordinate
times. This approach has
allowed quasar simulations with an approximate black hole
potential to follow disk radiation to parsec scales \cite{Hopkins:2026obh}.
This is analogous to the reduced-speed-of-light approximation in
radiation hydrodynamics, which relaxes the timestep imposed by photon
transport
\cite{Gnedin:2001ps,Skinner:2013kfa}. In time dilation, a common
dilation factor $a$ also reduces the coordinate speed of light to $ac$ in flat spacetime
with unit lapse and zero shift. It slows gas dynamics and
matter--radiation exchange along with photon streaming.
A relativistic formulation must identify the observers making the
measurements and
specify how matter, fields, and radiation exchange four-momentum in
curved spacetime. Since the method was first formulated for Newtonian
dynamics, its extension to general relativity and the interpretation of
the dilated simulation state have remained unclear.

Here we present a self-consistent general-relativistic time-dilation
framework, derived from first principles. The local clock slows evolution along the chosen time
vector $k=\partial_t$. We prescribe the local clock rate $a$ through
an effective metric and derive the matter and radiation stress
balances from relativistic kinetic theory.
In deriving them, we introduce a connection with torsion to cancel the
spurious force that a spatial clock gradient would otherwise introduce. For the magnetic field evolution, we project the induction rate onto
curls to preserve the magnetic divergence constraint. On a stationary background,
our continuous framework preserves the physical steady
solutions for any smooth positive clock. When the background and clock
are stationary and external four-forces vanish, the energy density
associated with time translation, weighted by $1/a$, changes only
through the divergence of the physical energy flux. Axial symmetry
gives the corresponding angular momentum balance. At a given
physical state, these fluxes are independent of the clock.

Section~\ref{sec:overview} outlines the construction.
Sections~\ref{sec:observers} and~\ref{sec:boltzmann} define the physical
and effective Eulerian observers and derive the kinetic transport law.
Sections~\ref{sec:radiative-mhd} and~\ref{sec:final-equations} derive
and collect the radiation MHD equations. Section~\ref{sec:interpretation}
identifies the conserved currents and steady fluxes, and
Sec.~\ref{sec:newtonian} takes the Newtonian limit.
Section~\ref{sec:tests} presents numerical tests, and we conclude in
Sec.~\ref{sec:conclusions}.

\section{Overview}\label{sec:overview}

In our fiducial formulation the gas, magnetic field, and radiation
share a local clock with rate $a$. The scheme is designed
to retain the following properties.
\begin{enumerate}
    \item[\textbf{P1.}] \textbf{Total energy and momentum conservation.}
    Local exchanges among gas, fields, and radiation must conserve their
    total energy and momentum. With a time-independent clock, no external
    forces, and a Killing time vector $k$, the energy conservation law
    must balance changes in energy in any fixed
    volume against the physical flux through its boundary.

    \item[\textbf{P2.}] \textbf{Energy and angular momentum along the flow.}
    Under time and axial symmetry, the
    scheme must conserve the energy and angular momentum fluxes per
    unit rest-mass flux along each magnetic surface carrying poloidal
    mass flow provided the total fluxes are tangent to it \cite{1978PhRvD..18.1809B,1990ApJ...363..206T}.

    \item[\textbf{P3.}] \textbf{Preservation of steady states.}
    On a stationary background with compatible fixed physical boundary
    data, the stationary solutions in physical variables must coincide
    with those of the undilated equations for every smooth positive
    clock, including a clock that varies in time.

    \item[\textbf{P4.}] \textbf{Preservation of physical motion.}
    On a stationary background, a particle must follow its undilated phase-space orbit as a
    function of its local time. The particle must also remain on its mass
    shell, and the fluid and radiation equations must follow as moments
    of this particle motion.

    \item[\textbf{P5.}] \textbf{Invariance of local measurements.}
    Using their own proper times, physical and effective Eulerian
    observers must agree on densities, velocities, energies, and momenta.
    The ideal Maxwell tensor $F_\circ$ must reproduce the physical fields.
    In nonradiative MHD the wave families, speeds, and polarizations
    must also agree in the short-wavelength limit.
\end{enumerate}

Other scale-bridging methods fall short of some of these properties.
In multizone GRMHD, energy and angular momentum can cross the radial
boundary of an active zone while the adjacent zone remains frozen
\cite{Cho:2024wsp,Cho:2025lzq}. The active zone can thus lose energy
and angular momentum without a corresponding gain in its neighbor.
In cyclic zoom, the field inside the mask is highly coarsened
and evolves while the gas velocity and thermodynamic variables are
reset at each step \cite{Guo:2025sjb}. The reset removes the gas
response to magnetic stresses, and the coarsening removes small-scale
magnetic structure. Neither prescription enforces the energy and momentum
balances (\textbf{P1}) across the full domain at each step. In regions
where the gas is held fixed, the fluid and field cannot evolve
together or support the full set of MHD waves (\textbf{P5}).

\begin{figure}[!t]
    \centering
    \begin{tikzpicture}[
  node distance=3.2mm and 4mm,
  box/.style={draw, rounded corners=2pt, align=center, font=\footnotesize, inner sep=2.5pt, text width=#1},
  box/.default=44mm,
  kin/.style={box=44mm, fill=blue!6},
  em/.style={box=30mm, fill=orange!10},
  res/.style={box=44mm, fill=green!8},
  arr/.style={-{Latex[length=1.6mm]}, thick, black!70}]
\node[kin] (metric) {\textbf{Effective metric}\\ lapse $a\alpha$, shift $a\beta^i$, same $\gamma_{ij}$\\ (Sec.~\ref{sec:observers})};
\node[kin, below=of metric] (match) {\textbf{Matched observers}\\ same energy $\epsilon$ and momentum $p_i$};
\node[kin, below=of match] (torsion) {\textbf{Torsion connection} $\h\nabla$\\ cancels the spurious $\nabla a$ force\\ $\dot x^i=a\,\partial_{p_i}H,\ \dot p_i=-a\,\partial_i H$\\ (Sec.~\ref{sec:single-particle})};
\node[kin, below=of torsion] (boltz) {\textbf{Dilated Boltzmann equation}\\ rescaled distribution $\ov f=f/a$\\ (Sec.~\ref{sec:dilated-boltzmann})};
\node[kin, below=of boltz] (mom) {\textbf{Moments}\\ $\ov M^\mu$, $\ov T_{\rm m}^{\mu\nu}$, $\ov R^{\mu\nu}$,\\ and exchange $G^\nu$\\ (Sec.~\ref{sec:radiative-mhd})};
\node[em, right=of boltz, yshift=4mm] (em) {\textbf{Electromagnetic}\\ \textbf{sector}\\ non-ideal closure,\\ $T_{\rm EM}^{\mu\nu}$, and\\ induction equation\\ (Sec.~\ref{sec:MHD})};
\node[res, below=4.5mm of mom] (total) {\textbf{Total stress balance}\\ internal forces $G^\nu$, $f_{\rm L}^\nu$ cancel\\ final equations (Sec.~\ref{sec:final-equations})};
\node[res, below=of total] (cons) {\textbf{Conserved currents and steady fluxes}\\ Killing energy, angular momentum,\\ and Bernoulli integrals\\ (Sec.~\ref{sec:interpretation})};
\node[box=44mm, below=of cons, fill=black!4] (tests) {\textbf{Numerical tests} (Sec.~\ref{sec:tests})\\ HD, MHD, radiation, and RHD};
\draw[arr] (metric) -- (match); \draw[arr] (match) -- (torsion); \draw[arr] (torsion) -- (boltz); \draw[arr] (boltz) -- (mom);
\draw[arr] (mom) -- (total); \draw[arr] (total) -- (cons); \draw[arr] (cons) -- (tests);
\draw[arr] (metric.east) -| (em.north);
\draw[arr] (em.south) |- (total.east);
\end{tikzpicture}
    \caption{\label{fig:derivation-flow}Flow of the derivation. The
    kinetic chain (left) and the electromagnetic sector (right) combine
    in the total stress balance, from which the conserved currents and
    steady fluxes follow.}
\end{figure}
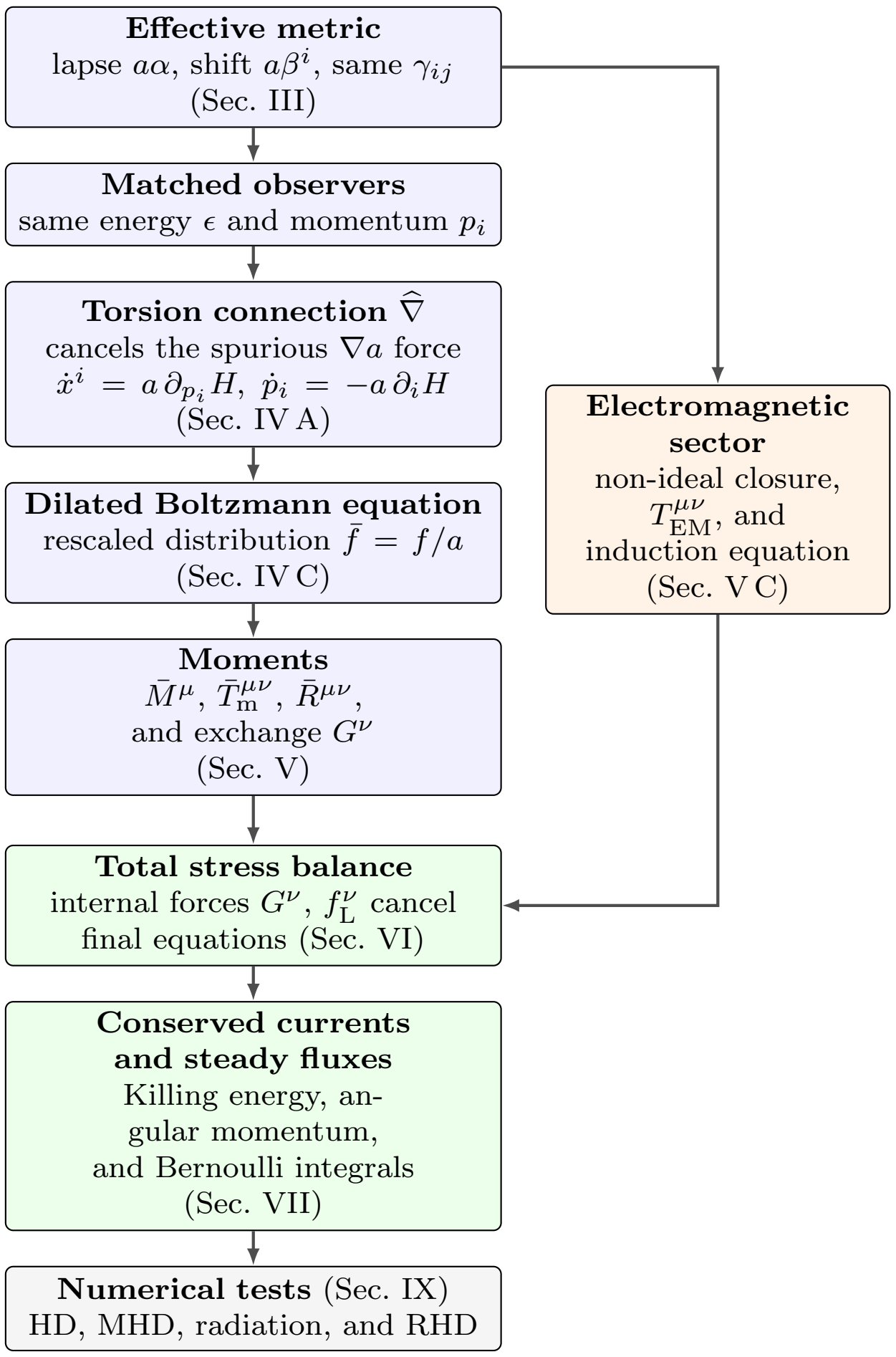

Figure~\ref{fig:derivation-flow} outlines how we extend the
time-dilation method of Ref.~\cite{Hopkins:2025nxt} to relativity.
We establish properties \textbf{P1}--\textbf{P5} analytically in
Sec.~\ref{sec:interpretation} and test them numerically in Sec.~\ref{sec:tests}.

Far from the black hole, MHD signal speeds can be much
smaller than $c$ and photon transport can limit the timestep. In
Sec.~\ref{sec:two-clocks} we therefore consider an extension in which
radiation has its own clock rate $a'$. We discuss how this choice
affects conservation in Sec.~\ref{sec:two-clock-conservation} and
show how $a'<a$ gives the reduced-speed-of-light approximation \cite{Skinner:2013kfa} in
Sec.~\ref{sec:newtonian-rsla}.

\subsection{Effective geometry and local clocks}
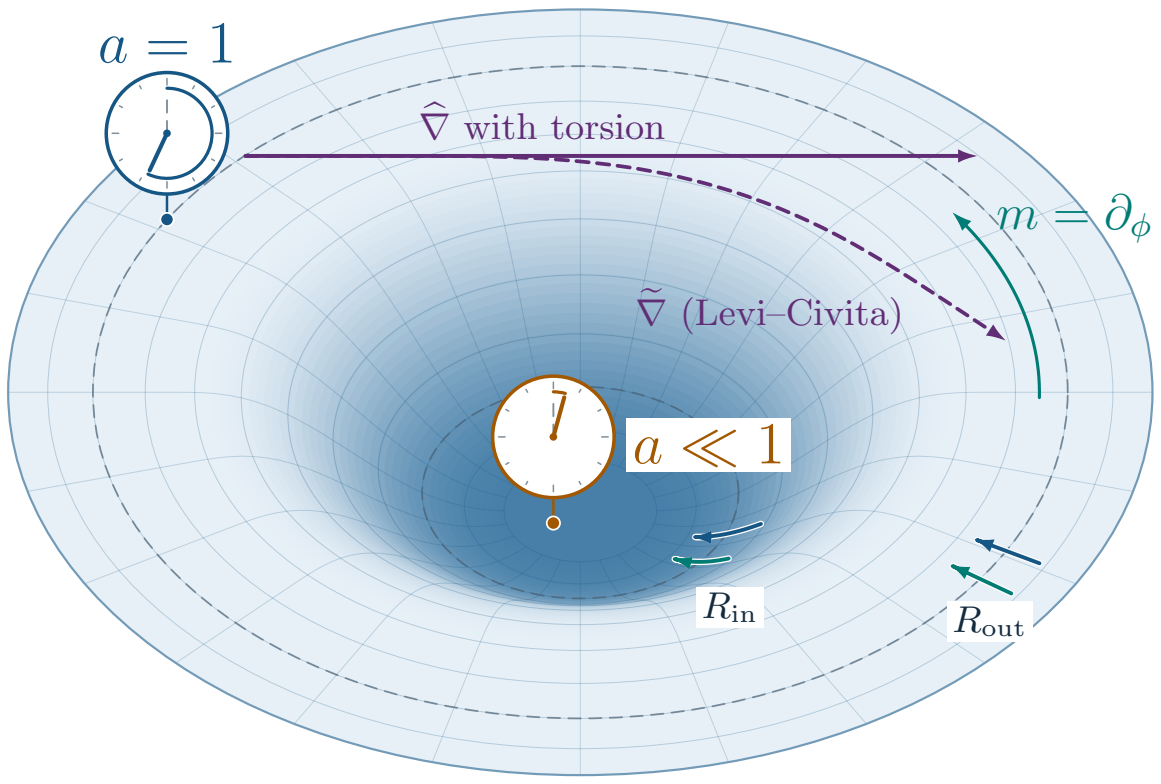
\begin{figure}[!t]
    \centering
    \resizebox{\columnwidth}{!}{\begingroup
\definecolor{Ink}{HTML}{142B3F}
\definecolor{Muted}{HTML}{4B6072}
\definecolor{Blue}{HTML}{155684}
\definecolor{Teal}{HTML}{007C75}
\definecolor{Amber}{HTML}{A15800}
\definecolor{WellRay}{HTML}{612D75}
\definecolor{WellRim}{HTML}{E7F0F7}
\definecolor{WellFloor}{HTML}{477FA8}

\newcommand{\wellclock}[4]{%
  \begin{scope}[shift={(#1,#2)}]
    \draw[#4, line width=.6pt] (0,0) -- (0,.22);
    \filldraw[fill=#4,draw=white,line width=.42pt] (0,0) circle (.047);
    \begin{scope}[shift={(0,.61)}]
      \filldraw[fill=white,draw=#4,line width=.85pt] (0,0) circle (.43);
      \foreach \angle in {0,30,...,330} {
        \pgfmathsetmacro{\tickstart}{ifthenelse(mod(\angle,90)==0,.342,.365)}
        \draw[Muted!70,line width=.37pt] (\angle:\tickstart) -- (\angle:.388);
      }
      \pgfmathsetmacro{\handangle}{90-205*#3}
      \draw[Muted!70, densely dashed, line width=.46pt] (0,0) -- (90:.29);
      \draw[#4,line width=.78pt] (90:.319)
        arc[start angle=90,end angle=\handangle,radius=.319];
      \draw[#4,line width=1pt] (0,0) -- (\handangle:.29);
      \fill[#4] (0,0) circle (.027);
    \end{scope}
  \end{scope}%
}

\begin{tikzpicture}[
    x=1.20cm,y=1.20cm,
    line cap=round,line join=round,
    every node/.style={text=Ink,inner sep=0pt},
    flow/.style={-{Latex[length=1.75mm,width=1.15mm]},line width=.75pt},
    declare function={
      ramp(\r)=max(0,min(1,(\r-.40)/(2.85-.40)));
      blend(\r)=ramp(\r)^3*(10-15*ramp(\r)+6*ramp(\r)^2);
      lift(\r)=cos(42)*1.13*(blend(\r)-1);
      vertical(\r,\t)=sin(42)*\r*sin(\t)+lift(\r);
    }
]
\path[use as bounding box] (-4.18,-2.80) rectangle (4.26,2.80);
\fill[white] (-4.18,-2.80) rectangle (4.26,2.80);

\foreach \band in {76,75,...,1} {
  \pgfmathsetmacro{\radius}{4.05*\band/76}
  \pgfmathsetmacro{\shade}{100*(1-blend(\radius))}
  \fill[WellFloor!\shade!WellRim] (0,{lift(\radius)})
    ellipse[x radius=\radius,y radius={sin(42)*\radius}];
}
\foreach \radius in {.54,.82,1.12,1.43,1.75,2.07,2.4,2.73,3.08,3.45,3.77} {
  \draw[Blue,opacity=.24,line width=.23pt] (0,{lift(\radius)})
    ellipse[x radius=\radius,y radius={sin(42)*\radius}];
}
\foreach \angle in {0,15,...,345} {
  \draw[Blue,opacity=.21,line width=.23pt]
    plot[domain=.54:4.05,samples=39,variable=\r]
      ({\r*cos(\angle)},{vertical(\r,\angle)});
}
\draw[Blue!55!WellRim,line width=.53pt] (0,0)
  ellipse[x radius=4.05,y radius={4.05*sin(42)}];

\foreach \radius in {1.12,3.45} {
  \draw[Muted,opacity=.65,densely dashed,line width=.45pt] (0,{lift(\radius)})
    ellipse[x radius=\radius,y radius={sin(42)*\radius}];
  \foreach \offset/\fluxcolor in {10/Blue,-10/Teal} {
    \pgfmathsetmacro{\angle}{-32+\offset/\radius}
    \pgfmathsetmacro{\start}{\radius+.27}
    \pgfmathsetmacro{\finish}{\radius-.27}
    \draw[flow,\fluxcolor,line width=.93pt,
          preaction={draw=white,line width=1.55pt}]
      plot[domain=\start:\finish,samples=17,variable=\r]
        ({\r*cos(\angle)},{vertical(\r,\angle)});
  }
}
\node[font=\small,fill=white,inner sep=1.3pt] at (1.06,-1.52) {\(R_{\mathrm{in}}\)};
\node[font=\small,fill=white,inner sep=1.3pt] at (2.90,-1.62) {\(R_{\mathrm{out}}\)};

\draw[flow,WellRay,line width=.9pt,dash pattern=on 3pt off 2pt]
  plot[smooth] coordinates {
    (-2.370,1.673) (-2.096,1.673) (-1.823,1.673) (-1.549,1.673) (-1.275,1.673)
    (-1.002,1.673) (-0.728,1.670) (-0.455,1.663) (-0.182,1.649) (0.089,1.625)
    (0.358,1.590) (0.622,1.542) (0.879,1.480) (1.129,1.405) (1.369,1.318)
    (1.600,1.219) (1.820,1.111) (2.031,0.994) (2.234,0.872) (2.433,0.745)
    (2.628,0.618) (2.824,0.489) (3.019,0.361)
  };
\draw[flow,WellRay,line width=.95pt] (-2.37,1.673) -- (2.82,1.673);
\node[text=WellRay,font=\small,anchor=south] at (-.27,1.79)
  {\(\widehat{\nabla}\) with torsion};
\node[text=WellRay,font=\small,anchor=north] at (1.34,.74)
  {\(\widetilde{\nabla}\) (Levi--Civita)};

\pgfmathsetmacro{\rimx}{3.45*cos(148)}
\pgfmathsetmacro{\rimy}{vertical(3.45,148)}
\wellclock{\rimx}{\rimy}{1}{Blue}
\node[text=Blue,font=\Large] at (\rimx,2.47) {\(a=1\)};
\pgfmathsetmacro{\floorx}{.23*cos(214)}
\pgfmathsetmacro{\floory}{vertical(.23,214)}
\wellclock{\floorx}{\floory}{.075}{Amber}
\node[anchor=west,text=Amber,font=\Large,fill=white,inner sep=1.5pt]
  at (.32,{.55+\floory}) {\(a\ll 1\)};

\draw[flow,Teal] plot[domain=-1:36,samples=30,variable=\t]
  ({3.25*cos(\t)},{vertical(3.25,\t)});
\node[anchor=west,text=Teal,font=\large] at (2.94,1.23) {\(m=\partial_\phi\)};
\end{tikzpicture}%
\endgroup%
}
    \caption{Stationary, axisymmetric clock factor {$a(R)$} on a flat,
    zero-shift background. The surface height represents $a$, and the
    clocks show proper time elapsed over the same $\Delta t$ for
    $a=0.075$ at the center and $a=1$ at the rim. The projected photon paths
    share initial data. Torsion in $\h\nabla$ (solid) cancels the deflection
    produced by the effective Levi-Civita connection $\td\nabla$ (dashed).
    Blue and teal radial arrows mark fluxes of Killing energy
    ($k=\partial_t$) and axial angular momentum ($m=\partial_\phi$, curved
    arrow), respectively. In steady flow without external four-forces or
    flux through the top or bottom of the annulus, each integrated flux
    is equal at $R_{\rm in}$ and $R_{\rm out}$.}
    \label{fig:clock-well}
\end{figure}

A local clock factor $a\in(0,1]$ slows evolution along the time vector
$k$. In coordinates with $k=\partial_t$, the effective
metric~\eqref{eq:effmetric} scales the lapse and shift by $a$ at fixed
spatial metric $\gamma_{ij}$, so the effective Eulerian observer
measures proper time $\mathrm{d}\td\tau=a\alpha\,\mathrm{d}t$.
We match
particle states by requiring the physical and effective Eulerian
observers to measure the same energy and momentum. With the
Levi-Civita connection of the effective metric, introducing the local
clock generates a spurious force proportional to gradients of $a$.
A torsion connection $\h\nabla$ cancels this force
(Fig.~\ref{fig:clock-well}). On a stationary background, free
particles follow their undilated phase-space orbits at the rate $a$
(Sec.~\ref{sec:single-particle}).
In flat spacetime, a spatially varying clock can delay one light ray
relative to another without bending either path.

\subsection{Kinetic moments and conserved currents}

We evolve the distribution function $f$ along these characteristics
(Sec.~\ref{sec:dilated-boltzmann}). Its transport equation contains a
source proportional to spatial gradients of $a$, which leaves a
discretization residual when $a$ varies across a cell. We therefore
rescale the distribution as $\bar f=f/a$, which absorbs this source
into the flux and puts the kinetic equation, and hence its moments, in
conservative form (Sec.~\ref{sec:rescaled-boltzmann}). The moments of
$\bar f$ give the
rest-mass current $\ov M^\mu$, the matter stress $\ov T_{\rm m}^{\mu\nu}$,
and the radiation stress $\ov R^{\mu\nu}$, which obey the schematic
balances
\begin{align*}
 \h{\nabla}_\mu(a\ov M^\mu)&=0,\\
 \h{\nabla}_\mu(a\ov T_{\rm m}^{\mu\nu})&=f_{\rm L}^\nu+G^\nu,\\
 \h{\nabla}_\mu(a\ov R^{\mu\nu})&=-G^\nu,\\
 \h{\nabla}_\mu T_{\rm EM}^{\mu\nu}&=-f_{\rm L}^\nu.
\end{align*}
Here $G^\nu=a\ov G^\nu$ and $f_{\rm L}^\nu$ are the radiation and
Lorentz four-force densities on the gas in the effective metric.
Adding the three stress equations cancels both internal forces, so the
total stress determines the flux of every conserved spacetime symmetry,
such as the Killing energy and axial angular momentum
(Secs.~\ref{sec:global-conservation} and~\ref{sec:killing-currents}).

\subsection{Magnetic transport and the Lorentz force}

The electromagnetic sector requires two choices (Sec.~\ref{sec:MHD}).
First, satisfying properties \textbf{P1}--\textbf{P5} at the same time requires relaxing
the ideal MHD approximation. We present a non-ideal closure that gives equal and opposite Lorentz
forces on matter and field without introducing additional forces
(Sec.~\ref{sec:MHD}).
Second, putting the clock factor $a$ inside the induction curl adds a
term $\bm\nabla a\times(\bm w\times\bm B)$, where
$w^i=\alpha v^i-\beta^i$ is the undilated coordinate velocity. This
term drives artificial induction even where the undilated rate
vanishes. We instead multiply the physical induction rate by $a$ and
project out the part that would generate $\bm\nabla\cdot\bm B\neq0$
where $a$ varies. The resulting
induction law is conservative, keeps $\bm\nabla\cdot\bm B=0$, and
preserves the steady states of induction.

\section{Physical and Dilated Geometries}\label{sec:observers}
\subsection{Physical Eulerian Observer}
We use metric signature $(-,+,+,+)$, geometrized units $G=c=1$, and absorb $4\pi$
into the electromagnetic fields and currents. The covariant volume
form is positively oriented in the order $(t,x^1,x^2,x^3)$.
In the $3+1$ decomposition \cite{Arnowitt:1962hi}, the lapse
$\alpha$, shift $\beta^i$, and spatial metric $\gamma_{ij}$ give
\begin{equation*}
    \mathrm ds^2=-\alpha^2\mathrm dt^2
        +\gamma_{ij}(\mathrm dx^i+\beta^i\mathrm dt)
                     (\mathrm dx^j+\beta^j\mathrm dt).
\end{equation*}
The four-velocity of the physical Eulerian observer is the future-directed
unit normal to the constant-$t$ slices in $g$,
\begin{equation*}
    n_\mu=-\alpha\delta^t{}_\mu,\qquad
    n^\mu=(1,-\beta^i)/\alpha .
\end{equation*}

\subsection{Effective Eulerian Observer}
For a prescribed dilation factor $a(t,x^i)\in(0,1]$, we define the
effective metric $\td g$ by replacing $\mathrm dt$ with
$a\,\mathrm dt$ in the line element while keeping the
coordinates fixed,
\begin{equation}\label{eq:effmetric}
    {\mathrm d\td s}^2=-a^2\alpha^2\mathrm dt^2
        +\gamma_{ij}(\mathrm dx^i+a\beta^i\mathrm dt)
                     (\mathrm dx^j+a\beta^j\mathrm dt).
\end{equation}
Equivalently,
\begin{equation}\label{eq:defL}
    L^\mu{}_\nu=\operatorname{diag}(a,1,1,1)
\end{equation}
gives $\td g_{\mu\nu}=L^\rho{}_\mu L^\sigma{}_\nu g_{\rho\sigma}$.
The induced metric remains $\gamma_{ij}$,
while the effective lapse and shift are $\td\alpha=a\alpha$ and
$\td\beta^i=a\beta^i$. The four-velocity of the effective Eulerian
observer is the future-directed unit normal to these slices in $\td g$,
\begin{equation*}
    \td n_\mu=a n_\mu,\qquad
    \td n^\mu=(1,-\td\beta^i)/\td\alpha .
\end{equation*}
Along the respective worldlines, the two metrics give
$\mathrm d\tau=\alpha\,\mathrm dt$ and
$\mathrm d\td\tau=a\alpha\,\mathrm dt$. For zero shift the worldlines
coincide, and the two proper times differ wherever $a\ne1$.
The physical metric $g$ may depend on time.
The inverse metric and volume factor are
\begin{equation}
    \td g^{\mu\nu}=\begin{pmatrix}
    -1/\td\alpha^2 & \td\beta^j/\td\alpha^2\\
    \td\beta^i/\td\alpha^2 & \gamma^{ij}-\td\beta^i\td\beta^j/\td\alpha^2
    \end{pmatrix},
\end{equation}
\begin{equation*}
    \sqrt{-\td g}=a\sqrt{-g}=\td\alpha\sqrt{\gamma},\qquad \gamma=\det(\gamma_{ij}).
\end{equation*}
We use $\td g$ for index operations and the Hodge dual unless
stated otherwise, e.g., $k_\mu=\td g_{\mu\nu}k^\nu$.

In the Newtonian limit, the potential of a gravitating mass both
slows nearby clocks and accelerates free particles.\footnote{In a
weak, static field with zero shift and $c=1$, the Newtonian potential
$\Phi_{\rm N}$ gives $g_{tt}=-(1+2\Phi_{\rm N})+O(\Phi_{\rm N}^2)$.
Thus $\alpha=\sqrt{-g_{tt}}=1+\Phi_{\rm N}+O(\Phi_{\rm N}^2)$ and
$\boldsymbol\nabla\alpha\simeq\boldsymbol\nabla\Phi_{\rm N}$.
For slow particles, $-\Gamma^i{}_{tt}=-\alpha\gamma^{ij}\partial_j\alpha
\simeq-\partial^i\Phi_{\rm N}$ gives the Newtonian acceleration.}
The dilation factor $a$ enters the effective lapse as
$\td\alpha=a\alpha$ and thus plays a role analogous to the
physical lapse under the Levi-Civita connection $\td\nabla$. In Fig.~\ref{fig:clock-well},
the physical background is flat and $\td\alpha=a$. A spatial gradient in
$a$ then produces a spurious gravitational force.\footnote{Reference~\cite{Hopkins:2025nxt}
identified this effect and removed the resulting terms from the final equations on an ad hoc basis.}
The gradient of
$a$ deflects the photon transported by $\td\nabla$ (dashed).
Property \textbf{P4} instead requires the clock to change only how fast the
photon moves along its path, not the path itself.
We therefore introduce a metric-compatible connection $\h\nabla$ with torsion
that cancels the clock-gradient force and gives the straight path
(solid). We use the first lower connection index for the derivative.
The coefficients are
\begin{equation}\label{eq:Gamma_hat}
    \h\Gamma^\rho{}_{\mu\nu}
       =\td\Gamma^\rho{}_{\mu\nu}-k_\mu\Omega^\rho{}_{\nu},
\end{equation}
where $\td\Gamma$ is the Levi-Civita connection of $\td g$ and
\begin{equation*}
    \Omega_{\mu\nu}=\frac{\chi_\mu n_\nu-n_\mu\chi_\nu}{\alpha},
    \qquad \chi_\mu=\partial_\mu\ln a .
\end{equation*}
See Sec.~\ref{sec:single-particle} and Eq.~\eqref{eq:dpidt_dilated} for a demonstration and discussion of the cancellation of this term in the equation of motion.
Antisymmetry of $\Omega_{\mu\nu}$ gives metric compatibility
$\h\nabla\td g=0$. The torsion is
$\mathcal T^\rho{}_{\mu\nu}=-k_\mu\Omega^\rho{}_\nu
+k_\nu\Omega^\rho{}_\mu$. For a spatially uniform clock,
$\chi_\mu$ is parallel to $n_\mu$ and $\Omega_{\mu\nu}=0$.

\section{\label{sec:boltzmann}Kinetic theory}

We derive the kinetic equation from the motion of individual particles
in the effective geometry.

\subsection{Single-particle motion}\label{sec:single-particle}

For a particle of rest mass $m_{\rm p}$, the physical Eulerian observer
measures energy $\epsilon=-n_\mu p^\mu$ and spatial momentum $p_i$,
with $\epsilon^2=m_{\rm p}^2+\gamma^{ij}p_i p_j$. The physical momentum
covector is $p_\mu=(-H,p_i)$, with coordinate-time Hamiltonian
\begin{equation}
    H(t,x^i,p_i)=\alpha\epsilon-\beta^i p_i .
\end{equation}
The physical geodesic has coordinate velocity and momentum rate
\begin{equation*}
    V^i \equiv \frac{\mathrm dx^i}{\mathrm dt}=\omega^i,\qquad F_i\equiv\frac{\mathrm dp_i}{\mathrm dt}=\Phi_i,
\end{equation*}
where $\omega^i\equiv \partial_{p_i}H$ and $\Phi_i\equiv-\partial_i H$
\cite{Bacchini:2018zom}.

According to property \textbf{P5}, we match the energy $\epsilon$ and spatial
momentum $p_i$ measured by the effective Eulerian observer,
$\td n_\mu=a n_\mu$, to those measured by the physical one. This
gives the effective momentum
\begin{equation}
    q_\mu=(-aH,p_i),\qquad q^t=\frac{\epsilon}{a\alpha},
    \qquad \td g^{\mu\nu}q_\mu q_\nu=-m_{\rm p}^2 ,
\end{equation}
so that $-\td n_\mu q^\mu=\epsilon$ and both observers measure the
same spatial velocity $v^i=\gamma^{ij}p_j/\epsilon$.

Geodesic motion under the Levi-Civita connection $\td \nabla$ gives the spatial momentum
rate $\mathrm dp_i/\mathrm dt = -\partial_i(aH)$, which depends
explicitly on the spatial gradient of the dilation factor (Fig.~\ref{fig:clock-well}).
The geodesic equation for the torsion connection in Eq.~\eqref{eq:Gamma_hat},
\begin{equation}\label{eq:geodesic}
    q^\nu\h\nabla_\nu q_\mu=0
\end{equation}
adds $-q_t q_\lambda\Omega^\lambda{}_i/q^t=H\partial_i a$
to $\mathrm dp_i/\mathrm dt$, using
$q_\lambda\Omega^\lambda{}_i=q^t\partial_i\ln a$.
The resulting momentum rate is
\begin{equation}\label{eq:dpidt_dilated}
    \frac{\mathrm dp_i}{\mathrm dt} = -a\partial_i H.
\end{equation}
The coordinate velocity and momentum rate are therefore
\begin{equation}\label{eq:Vtilde}
    \td V^i\equiv\frac{q^i}{q^t}=a\omega^i,
    \qquad
    \td F_i\equiv \frac{\mathrm dp_i}{\mathrm dt} =a\Phi_i .
\end{equation}
Both rates per unit coordinate time acquire a factor $a$, while
the locally measured velocity $v^i$ is unchanged. Metric compatibility
ensures that Eq.~\eqref{eq:geodesic} preserves the mass shell,
$q^\mu q_\mu=-m_{\rm p}^2$.

The rate $\Phi_i$ supplies the physical gravitational force. For a charged particle with charge $e$, the effective field $F_{\mu\nu}$ adds
the Lorentz contribution, i.e., $q^\nu\h{\nabla}_\nu q_\mu = e F_{\mu\nu}q^\nu$, and leads to
\begin{equation}
    \frac{\mathrm dp_i}{\mathrm dt}=a\Phi_i+\frac{eF_{i\nu}q^\nu}{q^t} .
\end{equation}

For free particles, $\h{\nabla}$ multiplies both the coordinate
velocity and the momentum rate by $a$, as in Eq.~\eqref{eq:Vtilde}.
On a stationary background, $\mathrm d\theta=a(t,x^i(t))\,\mathrm dt$
recovers the physical phase-space orbit. In inertial Minkowski
coordinates, $p_i$ is constant and the path is straight
(Fig.~\ref{fig:clock-well}). For charged particles the Lorentz term
also scales with $a$ when the effective field matches the physical
field $\mathcal F$ through $F_{it}=a\mathcal F_{it}$ and
$F_{ij}=\mathcal F_{ij}$.

\subsection{General-relativistic Boltzmann--Vlasov equation}

On the physical spacetime with metric $g$, the distribution
$f(x^\mu,p_i)$ obeys the general-relativistic Boltzmann--Vlasov
equation~\cite{2002rbet.book.....C,Acuna-Cardenas:2021nkj},
\begin{equation}\label{eq:boltzmann_vlasov}
    p^\mu\partial_\mu f
    +\frac{\mathrm dp_i}{\mathrm d\lambda}\partial_{p_i}f=\C[f],
\end{equation}
where
\begin{equation*}
    \frac{\mathrm dp_i}{\mathrm d\lambda}= p^\mu\nabla_\mu p_i + \Gamma^{\nu}{}_{\mu i}p^\mu p_\nu.
\end{equation*}
Here $p^\mu=g^{\mu\nu}p_\nu$,  $\Gamma$ is the Levi-Civita connection of
$g$, and $\C[f]$ is the collision term.
For particles of charge $e$ in the physical electromagnetic field
$\mathcal F_{\mu\nu}$, the Lorentz force gives
$p^\mu\nabla_\mu p_i=e\mathcal F_{i\mu}p^\mu$.
For free particles, $p^\mu\nabla_\mu p_i=0$ gives
$\mathrm dp_i/\mathrm dt=\Phi_i$, and the mixed derivatives
cancel in the phase-space divergence,
\begin{equation*}
    \partial_i V^i+\partial_{p_i}F_i
      =\partial_i\partial_{p_i}H-\partial_{p_i}\partial_i H=0 .
\end{equation*}
Thus the phase-space flow is incompressible at each $t$.

\subsection{Dilated Boltzmann-Vlasov equation}\label{sec:dilated-boltzmann}

In the effective geometry the Boltzmann--Vlasov equation reads
\begin{equation}\label{eq:Boltzmann_q}
    q^\mu\partial_\mu f
    +\frac{\mathrm dp_i}{\mathrm d\td\lambda}\partial_{p_i}f=\C[f],
\end{equation}
with
\begin{equation*}
    \frac{\mathrm dp_i}{\mathrm d\td\lambda}= q^\mu\h\nabla_\mu q_i + \h\Gamma^{\nu}{}_{\mu i}q^\mu q_\nu,
\end{equation*}
where $p_i=q_i$ and $\partial_\mu$ holds $p_i$ fixed. For a species of charge $e$ and an effective electromagnetic field $F$, $q^\mu \h\nabla_\mu q_i = eF_{i\mu} q^\mu$.

On a time slice the invariant momentum measure
$\mathrm dP=\mathrm d^3p_i/(\sqrt\gamma\,\epsilon)$ combines with
$\sqrt{-\td g}\,q^t=\sqrt\gamma\,\epsilon$ to give
\begin{equation*}
 \sqrt{-\td g}\,q^t\,\mathrm d^3x\,\mathrm dP
 =\mathrm d^3x\,\mathrm d^3p_i .
\end{equation*}

For free particles, Eq.~\eqref{eq:Vtilde} gives the phase-space
divergence
\begin{equation}\label{eq:phase_space_div}
    \partial_i\td V^i+\partial_{p_i}\td F_i
      =\omega^i\partial_i a.
\end{equation}
For a charged species, the Lorentz force adds
$eaF_{ij}\,\partial_{p_i}\partial_{p_j}H$ to this divergence, but this
term vanishes by the antisymmetry of $F_{ij}$, so
Eq.~\eqref{eq:phase_space_div} holds for charged particles as well.

The coordinate-time conservative form of Eq.~\eqref{eq:Boltzmann_q} is
\begin{equation}\label{eq:boltzmann_conservative}
    \K[f] = \frac{\td{\alpha}}{\epsilon}\C[f] + (\omega^i \partial_i a)f,
\end{equation}
with the operator
\begin{equation}\label{eq:boltzmann_flux_operator}
    \K[f] \equiv \partial_t f + \partial_i (\td{V}^i f) + \partial_{p_i} (\td{F}_if).
\end{equation}

\subsubsection{Local clock rescaling}\label{sec:rescaled-boltzmann}

{\interlinepenalty=10000
The flux equation for $f$ contains the source $f\omega^i\partial_i a$.
Discretizing the source and flux divergence separately can leave a
residual when $a$ varies appreciably across a cell. The earlier
scheme required $|\nabla\ln a|\,\Delta x\ll1$
\cite{Hopkins:2025nxt}.\par}

Writing $f=a\ov f$ absorbs the spatial source into the flux. The
product rule for Eq.~\eqref{eq:boltzmann_flux_operator} gives
\begin{equation}
    \frac{1}{a}\K[a\ov f]=\K[\ov f]+
    \ov f\bigl(\partial_t\ln a+\td V^i\partial_i\ln a\bigr).
\end{equation}
The spatial gradient term $\ov{f}\omega^i \partial_i a$ cancels.
With
\begin{equation}
    \sigma\equiv k^\mu\chi_\mu=\partial_t\ln a,
\end{equation}
the rescaled equation is
\begin{equation}\label{eq:boltzmann_fbar}
    \K[\ov f]=\frac{\td\alpha}{\epsilon}\ov{\C}[\ov f]-\sigma\ov f,
\end{equation}
where $\ov{\C}[\ov f]\equiv\C[a\ov f]/a$. A time-independent clock has
$\sigma=0$.

Using $\partial_t\ov f+\sigma\ov f=a^{-1}\partial_t f$ gives the
equation for the original distribution,
\begin{equation}
    a^{-1}\partial_t f+\partial_i(\omega^i f)
    +\partial_{p_i}\!\left(\frac{\td F_i}{a} f\right)
    =\frac{\alpha}{\epsilon}\C[f].
\label{eq:boltzmann_f_original}
\end{equation}
For neutral particles, $\td F_i/a=\Phi_i$, so the spatial
transport, momentum-space transport, and collision terms
have their undilated forms. The dilation factor appears
only in the time derivative term.
For spatially uniform $a$, the rescaled time derivative
can be written as $\partial_\theta$, where $\mathrm d\theta=a(t)\,\mathrm dt$.
Spatially varying $a$ does not generally admit such a global
time reparametrization.

\subsection{Moment equations}\label{sec:moment-equation}

We define the first and second moments
\begin{equation}\label{eq:kinetic-moments}
\begin{aligned}
    \ov \M^\mu &= \int q^\mu \ov f\,\mathrm dP,
    &\qquad \ov \M^{\mu\nu} &= \int q^\mu q^\nu \ov f\,\mathrm dP,
\end{aligned}
\end{equation}
for the rescaled distribution functions.

Multiplying Eq.~\eqref{eq:boltzmann_fbar} by a phase-space weight
$W(x^\mu,p_i)$ and integrating by parts gives the following balance
when the weighted flux through the momentum boundary vanishes,
\begin{equation}\label{eq:weighted-kinetic-balance}
\begin{aligned}
    &\frac{1}{\sqrt{-\td g}}\partial_\mu
       \left(\sqrt{-\td g}\int q^\mu W\ov f\,\mathrm dP\right)\\
    &\quad=\int\left[W\ov{\C}[\ov f]
        +\ov f\left(\frac{\mathrm dW}{\mathrm d\td\lambda}
                     -\sigma q^t W\right)\right]\mathrm dP,
\end{aligned}
\end{equation}
where the weights $W=1$ and $W=q^\nu$ give the number
current and stress-energy balances, respectively. For $W=1$, the derivative of the weight vanishes. For $W=q^\nu$, the
derivative obeys $\mathrm dq^\nu/\mathrm d\td\lambda=q^\mu\h\nabla_\mu q^\nu-\h\Gamma^\nu{}_{\mu\lambda}q^\mu q^\lambda$, where the first term gives the force moment.

In terms of the Levi-Civita covariant derivative, the moment equations are given by
\begin{align}
    \td\nabla_\mu\ov \M^\mu&=\ov c+\frac{\sigma}{\alpha}n_\mu\ov \M^\mu,
        \label{eq:general_divM1}\\
    \td\nabla_\mu\ov \M^{\mu\nu}&=\A[\ov \M]^\nu+\ov F_{\rm ext}^\nu
        +\ov S^\nu+\frac{\sigma}{\alpha}n_\mu\ov \M^{\mu\nu}.
        \label{eq:general_divM2}
\end{align}
The collision moments $\ov c$ and $\ov S^\nu$ give net particle
production and four-momentum transfer,
\begin{equation}
    \ov c=\int\ov{\C}[\ov f]\,\mathrm dP,\qquad
    \ov S^\nu=\int q^\nu\ov{\C}[\ov f]\,\mathrm dP.
\end{equation}
For a symmetric tensor $X^{\mu\nu}$, the connection
correction from Eq.~\eqref{eq:Gamma_hat} is
\begin{equation}\label{eq:clock-stress-source}
    \A[X]^\nu\equiv k_\lambda\Omega^\nu{}_\mu X^{\lambda\mu}.
\end{equation}
This source compensates for the artificial dilation-gradient force introduced
by the Levi-Civita connection of $\td g$.
The external four-force density is
\begin{equation}\label{eq:external-force-moment}
    \ov F_{\rm ext}^\nu\equiv\int\ov f\,(q^\mu\h\nabla_\mu q^\nu)\,\mathrm dP.
\end{equation}

For completeness, we also show the equations for the unrescaled moments, $\td{\M}^\mu = a\ov{\M}^\mu$ and $\td{\M}^{\mu\nu}=a \ov{\M}^{\mu\nu}$,
\begin{equation}\label{eq:general_divM_unrescaled}
    \h\nabla_\mu \td\M^\mu=a\ov c,\qquad \h\nabla_\mu \td\M^{\mu\nu}=a(\ov F_{\rm ext}^\nu
        +\ov S^\nu).
\end{equation}
Expanding the hatted derivative in the unrescaled equations gives
explicit gradients of $a$. On the other hand, the spatial momentum equations of
the rescaled system, Eq.~\eqref{eq:general_divM2}, $\A[\ov \M]_i$
cancels the clock-gradient force from $\td\Gamma$. In the energy
equation the remaining term proportional to $\partial_i a$ cancels
when we expand the spatial flux divergence
(Appendix~\ref{app:physical-operator}).

\section{Radiative GRMHD Equations}\label{sec:radiative-mhd}

\subsection{Radiation transport}\label{sec:radiation}

We first derive the radiation equations. We treat radiation through
angle-dependent transport of the full photon distribution or through
a moment scheme analogous to the fluid equations. We briefly discuss the full
Boltzmann form and defer its
detailed derivation to Appendix~\ref{app:spectral_rad}. We then derive
the gray two-moment (M1) equations.

\subsubsection{Full Boltzmann transport}\label{sec:full-boltzmann-transport}
For photons, the velocity $v^i$ of Sec.~\ref{sec:single-particle} is
the unit propagation direction $\ell^i=\gamma^{ij}p_j/\epsilon$, and the
photon distribution $f(t,x^i,p_i)$ obeys
Eq.~\eqref{eq:boltzmann_f_original} with
$\omega^i=\alpha\ell^i-\beta^i$ and $\td F_i/a=\Phi_i$.
The local clock thus scales photon streaming and collisions together.
Appendix~\ref{app:spectral_rad} writes this equation in conservative
form for the rescaled specific intensity $\ov I_\epsilon=\epsilon^3 f/a$,
including the changes in photon energy and direction along each ray.
The angular distribution then determines the radiation pressure directly.

\subsubsection{Moment transport}\label{sec:moment-transport}
The moment equations of Sec.~\ref{sec:moment-equation} apply directly
to photons. Taking Eq.~\eqref{eq:general_divM2} for the radiation
stress-energy tensor $\ov R^{\mu\nu}=\int q^\mu q^\nu\ov f\,\mathrm dP$,
with no external force, gives
\begin{equation}\label{eq:divR}
\begin{aligned}
    \td\nabla_\mu\ov R^{\mu\nu}
       &=\A[\ov R]^\nu-\ov G^\nu-\sigma\ov R^{t\nu},\\
    \ov G^\nu&\equiv-\int q^\nu\ov{\C}[\ov f]\,\mathrm dP ,
\end{aligned}
\end{equation}
where $\ov G^\nu$ is the rescaled radiation four-force density acting
on matter (Sec.~\ref{sec:radiation-coupling}).

We decompose the second moment into quantities measured by the effective Eulerian observer,
\begin{align*}
    \ov E &\equiv
        \td n_\mu\td n_\nu\ov R^{\mu\nu},\\
    \ov F^\mu &\equiv
        -\gamma^\mu{}_\alpha\td n_\beta\ov R^{\alpha\beta},\\
    \ov P^{\mu\nu} &\equiv
        \gamma^\mu{}_\alpha\gamma^\nu{}_\beta
        \ov R^{\alpha\beta},
\end{align*}
where
$\gamma^\mu{}_\nu=\delta^\mu{}_\nu+\td n^\mu\td n_\nu$
projects onto the spatial hypersurface. These are the rescaled energy
density, energy flux, and stress measured by this observer.
The physical Eulerian moments satisfy
$(E,F^i,P^{ij})=a(\ov E,\ov F^i,\ov P^{ij})$.
The radiation stress-energy tensor is therefore
\begin{equation}
    \ov R^{\mu\nu}
    =\ov E\,\td n^\mu\td n^\nu
     +\td n^\mu\ov F^\nu+\ov F^\mu\td n^\nu
     +\ov P^{\mu\nu}.
\end{equation}
A gray two-moment scheme evolves $\ov E$ and $\ov F^i$. The M1
closure \cite{Levermore1984,2013MNRAS.429.3533S} supplies the pressure,
\begin{align}
 \ov P^{ij}
 &=\ov E\left(\frac{1-\chi_{\rm M1}}{2}\gamma^{ij}
       +\frac{3\chi_{\rm M1}-1}{2}l_F^i l_F^j\right),\\
 \chi_{\rm M1}
 &=\frac{3+4\mathfrak f^2}{5+2\sqrt{4-3\mathfrak f^2}},
 \qquad \mathfrak f=\frac{|\ov{\bm F}|}{\ov E},
\end{align}
where $l_F^i=\ov F^i/|\ov{\bm F}|$ and the norm uses $\gamma_{ij}$.
For zero flux the pressure is isotropic, and for zero radiation
energy the realizable pressure and flux both vanish. The common
factor $1/a$ cancels from $\mathfrak f$.
At fixed photon energy, the spectral moment equations also require a
closure for the third angular moment entering the energy-space flux
(Appendix~\ref{sec:radiation-moments}).

\subsubsection{Radiation--matter exchange}\label{sec:radiation-coupling}
We evaluate the collision operator using the physical distribution
$f=a\ov f$. Since $p^\mu=L^\mu{}_\nu q^\nu$ and
$\ov\C[\ov f]=\C[a\ov f]/a$, the physical four-force density on the
gas is $G_{\rm phys}^\mu=aL^\mu{}_\nu\ov G^\nu$
from Eq.~\eqref{eq:divR}. For gas with four-velocity
$\td u^\mu=(L^{-1})^\mu{}_\nu u^\nu$ (Sec.~\ref{sec:HD}),
the rescaled comoving radiation energy density
and flux are
\begin{equation}
    \ov E_0=\ov R^{\mu\nu}\td u_\mu\td u_\nu,\qquad
    \ov F_0^\mu=-(\delta^\mu{}_\rho+\td u^\mu\td u_\rho)
        \ov R^{\rho\nu}\td u_\nu .
\end{equation}
For thermal emission, absorption, and isotropic coherent scattering
with energy-independent opacities, the gray four-force is~\cite{2013MNRAS.429.3533S}
\begin{equation}\label{eq:radiation-gray-force}
    \ov G^\mu=
       \kappa_a\left(\ov E_0-\frac{a_{\rm R}T^4}{a}\right)\td u^\mu
       +(\kappa_a+\kappa_s)\ov F_0^\mu .
\end{equation}
Here $\kappa_a$ and $\kappa_s$ are the inverse mean free paths for
absorption and scattering in the gas frame, $T$ is the gas temperature,
and $a_{\rm R}$ is the radiation constant. Net heating vanishes when
the comoving energy density $E_0=a\ov E_0$ equals $a_{\rm R}T^4$.
A nonzero comoving flux can still transfer momentum and do work on
moving gas in the Eulerian frame.

The collision terms enter the matter and radiation equations with
opposite signs,
\begin{equation}\label{eq:radiation-paired-exchange}
\begin{aligned}
    \left.\partial_t(\sqrt{-\td g}\,\ov T_{\rm m}^{t}{}_\nu)
       \right|_{\rm coll}&=+\sqrt{-\td g}\,\ov G_\nu,\\
    \left.\partial_t(\sqrt{-\td g}\,\ov R^{t}{}_\nu)
       \right|_{\rm coll}&=-\sqrt{-\td g}\,\ov G_\nu ,
\end{aligned}
\end{equation}
where $\ov G_\nu=\td g_{\nu\mu}\ov G^\mu$. In terms of the physical
four-force density $G_{\mathrm{phys},\nu}$,
$\sqrt{-\td g}\,\ov G_i=\sqrt{-g}\,G_{\mathrm{phys},i}$ and
$\sqrt{-\td g}\,\ov G_t=a\sqrt{-g}\,G_{\mathrm{phys},t}$.
The sources cancel for any $a(t,x^i)$ (\textbf{P1}).

The clock slows collisions and streaming by the same factor $a$
in Eq.~\eqref{eq:boltzmann_f_original}, leaving the optical depth
through a stationary column of gas unchanged (Appendix~\ref{app:spectral-collisions}).
Where $a$ varies little over the length and duration of a process,
the local diffusion, cooling, and dynamical times in coordinate units
all increase by $1/a$. A distant absorber can evolve at a different
rate from the source (Sec.~\ref{sec:beam-variability}).

\subsection{Fluid equations}\label{sec:HD}

We combine the moment equations for massive species, such as electrons
and ions, to obtain the fluid equations coupled to electromagnetic fields.
For a species $s$ with particle mass $m_s$ and charge $e_s$, we define the
moments and collisional terms as
\begin{align*}
    \ov{N}^\mu_s = \int \ov{f}_s q^\mu_s \,dP_s, \qquad &\ov{T}^{\mu\nu}_{{\rm m},s} =\int \ov{f}_s q^\mu_s q^\nu_s \,dP_s,\\
    \ov{c}_s = \int \ov{\C}_s \, dP_s,\qquad &\ov{S}^\nu_s = \int \ov{\C}_s q^\nu_s \, dP_s.
\end{align*}

For charged particles the Lorentz force enters as a source,
\begin{equation*}
    q^\nu_s \h{\nabla}_\nu q_{s\mu} = e_sF_{\mu\nu}q^\nu_s,
\end{equation*}
so Eq.~\eqref{eq:external-force-moment} gives the external force
\begin{equation*}
    \ov{F}^\mu_{\rm ext,s} = e_s F^{\mu}{}_{\nu} \ov{N}_{s}^\nu.
\end{equation*}
We assume collisions conserve rest mass, $\sum_s m_s\ov c_s=0$,
and exchange four-momentum with radiation according to
Eq.~\eqref{eq:radiation-paired-exchange}, $\sum_s\ov S_s^\nu=\ov G^\nu$.
Summing Eqs.~\eqref{eq:general_divM1} and~\eqref{eq:general_divM2}
over the massive species, with a weight $m_s$ in the first equation,
gives
\begin{align}\label{eq:continuity}
    \td{\nabla}_\mu \ov{M}^\mu &= \frac{\sigma}{\alpha}n_\mu\ov{M}^\mu\\ \label{eq:divT_m}
    \td{\nabla}_\mu \ov{T}^{\mu\nu}_{\rm m} &= \A[\ov{T}_{\rm m}]^{\nu} + F^{\nu\lambda} \ov{J}_\lambda + \ov{G}^\nu + \frac{\sigma}{\alpha}n_\mu \ov{T}^{\mu\nu}_{\rm m},
\end{align}
where $\ov{M}^\mu \equiv \sum_s m_s \ov{N}_s^\mu$, $\ov{T}^{\mu\nu}_{\rm m} \equiv \sum_s \ov{T}^{\mu\nu}_{\rm m,s}$, and $\ov{J}^\mu \equiv \sum_s e_s \ov{N}^\mu_s$.

The macroscopic fluid variables are the rest-mass density $\rho$, the
internal-energy density $u$, and the four-velocity $\td u^\mu$. We define
the fluid four-velocity in the Eckart frame using the total particle
currents $\td N^\mu=\sum_s\td N_s^\mu$ and $\ov N^\mu=\sum_s\ov N_s^\mu$,
\begin{equation}\label{eq:eckart-current}
    \td u^\mu
    =\frac{\td N^\mu}{\sqrt{-\td N_\nu\td N^\nu}}
    =\frac{\ov N^\mu}{\sqrt{-\ov N_\nu\ov N^\nu}}.
\end{equation}
All contractions here use the effective metric $\td g$.
Since $\td N^\mu=a\ov N^\mu$, the rescaling cancels
between the current and its norm, giving the same
four-velocity for the rescaled and unrescaled currents.
For the matched physical and dilated distributions,
the four-velocities satisfy $\td u^t=u^t/a, \td u^i=u^i$, where $u^\mu$ is the Eckart four-velocity in the physical
metric $g$.
We take the rest-mass current to be aligned with $\td u^\mu$ and adopt a
perfect-fluid closure. The unrescaled comoving densities
$\rho$ and $u$ are then defined through
\begin{equation}
\begin{aligned}
    \ov M^\mu &= \frac{\rho\,\td u^\mu}{a},\\
    \ov T_{\rm m}^{\mu\nu}
    &=\frac{
        (\rho+u+p)\td u^\mu\td u^\nu
        +p\,\td g^{\mu\nu}}{a},
\end{aligned}
\end{equation}
where $p=(\gamma_{\rm ad}-1)u$ is the gas pressure.

In the physical metric $g$, the Eulerian three-velocity is
\begin{equation*}
    v^i = \frac{(\delta^i{}_\mu+n^i n_\mu)u^\mu}{\Gamma}, \quad \Gamma=-n_\mu u^\mu=(1-\gamma_{ij}v^i v^j)^{-1/2}
\end{equation*}
where $\Gamma$ is the Lorentz factor measured by the physical Eulerian
observer. The matched dilated fluid state has the same Eulerian
three-velocity $v$ and Lorentz factor $\Gamma$, so its four-velocity satisfies
\begin{equation}
    \td{u}^\mu = \Gamma (\td{n}^\mu + v^\mu), \qquad v^\mu=(0,v^i).
\end{equation}
Although the Eulerian three-velocity is unchanged between the physical and dilated metric, the fluid coordinate velocity is rescaled, $\td{V}^i =\td{u}^i/\td{u}^t = aw^i$, where $w^i = \alpha v^i -\beta^i$ is the physical coordinate velocity.

\subsection{Electromagnetic equations}\label{sec:MHD}

In ideal MHD the Lorentz force does no work in the fluid frame and
has no component along the magnetic field. We show below that, when
the clock varies in space, the force required by four-momentum
conservation can violate these conditions even for a divergence-free
magnetic field (Sec.~\ref{sec:ideal-mhd-force}). We therefore relax
the ideal MHD approximation and construct a non-ideal closure for the
Lorentz force that preserves the ideal MHD stress.

In the undilated system, the physical Faraday tensor $\mathcal F_{\mu\nu}$
of Sec.~\ref{sec:boltzmann} and the electric four-current
$\mathcal J^\mu$ obey Maxwell's equations,
\begin{equation*}
 \nabla_\nu \mathcal F^{\mu\nu}=\mathcal J^\mu,\qquad
 \nabla_\nu {}^{*}\mathcal F^{\mu\nu}=0,
\end{equation*}
where the covariant derivative and Hodge dual use $g$. The Eulerian
observer $n^\mu$ measures electric and magnetic fields
\begin{equation*}
 E^\mu=\mathcal F^{\mu\nu}n_\nu,\qquad
 B^\mu={}^{*}\mathcal F^{\nu\mu}n_\nu,
\end{equation*}
both orthogonal to $n^\mu$. The normal projections of Maxwell's
equations give the constraints $D_i E^i=-n_\mu \mathcal J^\mu$
and $D_i B^i=0$, where $D_i$ is the covariant derivative of
$\gamma_{ij}$. The spatial projections give the Amp\`ere and Faraday
evolution laws, respectively.

\subsubsection{Magnetic field evolution}\label{sec:magnetic-evolution}

For an ideal MHD state, $\mathcal F_{\mu\nu}u^\nu=0$. To match the
local electric and magnetic fields measured by the two Eulerian
observers (\textbf{P5}), we apply the clock map $L$
of Eq.~\eqref{eq:defL} to both indices of the physical Faraday tensor.
This gives the ideal seed
\begin{equation}\label{eq:clocked-faraday-seed}
 (F_\circ)_{\mu\nu}=L^\rho{}_\mu L^\sigma{}_\nu\,\mathcal F_{\rho\sigma}.
\end{equation}
Thus $(F_\circ)_{ti}=a\,\mathcal F_{ti}$ and
$(F_\circ)_{ij}=\mathcal F_{ij}$. Since $L^\mu{}_\nu\td u^\nu=u^\mu$, the seed
satisfies $F_\circ^{\mu\nu}\td u_\nu=0$. Its comoving magnetic field
is $b_\circ^\nu=\hodge F_\circ^{\mu\nu}\td u_\mu$.
The dual of the seed and the magnetic flux density are
\begin{align*}
 {}^{*}F_\circ^{\mu\nu}
    &=b_\circ^\mu\td u^\nu-b_\circ^\nu\td u^\mu,\\
 \mathcal B^i&=\sqrt{-\td g}\,{}^{*}F_\circ^{it}
    =\sqrt{-g}\,{}^{*}\mathcal F^{it}=\sqrt\gamma B^i .
\end{align*}
Since $\td u^i/\td u^t=a w^i$, with $w^i=\alpha v^i-\beta^i$,
the spatial components satisfy
\begin{equation*}
 \sqrt{-\td g}\,{}^{*}F_\circ^{ij}
 =a(\mathcal B^i w^j-\mathcal B^j w^i)=-a[ijk]Q_k ,
\end{equation*}
where $[123]=+1$ and $Q_k=\sqrt\gamma[k\ell m]w^\ell B^m$.

We denote the magnetic source of the seed by
$K_\circ^\mu=\h\nabla_\nu{}^{*}F_\circ^{\mu\nu}$.
Expanding the connection of Eq.~\eqref{eq:Gamma_hat} and using
$k_\nu\Omega^\nu{}_t=0$ and $k_\nu\Omega^\nu{}_j=\partial_j\ln a$
gives
\begin{equation}\label{eq:seed-induction-rate}
\begin{aligned}
 &\sqrt{-\td g}\bigl(K_\circ^i
   +k_\nu\Omega^i{}_\lambda{}^{*}F_\circ^{\lambda\nu}\bigr)\\
 &\quad=\partial_t\mathcal B^i-[ijk]\partial_j(aQ_k)
              +[ijk](\partial_j a)Q_k\\
 &\quad=\partial_t\mathcal B^i-a[ijk]\partial_j Q_k .
\end{aligned}
\end{equation}
The trace of the torsion correction cancels the clock gradient in
$\partial_j(aQ_k)$. The term containing $\Omega^i{}_\lambda$ acts on
the free index and vanishes for zero shift.

Setting the left-hand side of Eq.~\eqref{eq:seed-induction-rate} to
zero would give the induction equation
$\partial_t\mathcal B^i=a\sqrt\gamma\,(\bm\nabla\times\bm Q)^i$,
where $(\bm\nabla\times\bm Q)^i=[ijk]\partial_j Q_k/\sqrt\gamma$ is
the undilated induction rate. Its divergence,
\begin{equation*}
 \partial_t\partial_i\mathcal B^i
   =\sqrt\gamma\,(\bm\nabla\times\bm Q)^i\partial_i a ,
\end{equation*}
can be nonzero even for $\partial_i\mathcal B^i=0$. We therefore project
$a\bm\nabla\times\bm Q$ onto the space of curls compatible with the prescribed
boundary fluxes,
\begin{align}
 \partial_i\mathcal B^i&=0,\nonumber\\
 \partial_t\mathcal B^i
   &=\sqrt\gamma\,[\mathsf P_{\rm curl}(a\bm\nabla\times\bm Q)]^i .
 \label{eq:induction-flux}
\end{align}
The orthogonal projection $\mathsf P_{\rm curl}$ gives the closest
admissible rate (Appendix~\ref{app:magnetic-fixed-points}). The
projected and undilated induction laws have the same stationary
solutions (\textbf{P3}), and for spatially uniform $a$ the projection leaves
$a\bm\nabla\times\bm Q$ unchanged.

\subsubsection{Lorentz force in ideal MHD}\label{sec:ideal-mhd-force}

We denote the change in the induction rate due to the projection by
\begin{equation*}
 \bm C_B\equiv\mathsf P_{\rm curl}(a\bm\nabla\times\bm Q)-a\bm\nabla\times\bm Q .
\end{equation*}
For zero shift, Eqs.~\eqref{eq:seed-induction-rate}
and~\eqref{eq:induction-flux} give $\td\alpha K_\circ^i=C_B^i$.
The projection can thus produce a spatial magnetic current even
when $\partial_i\mathcal B^i=0$. To determine the force on the gas, we define the
Maxwell sources and stress for an arbitrary field $F$ in the
effective geometry,
\begin{align}
 I^\mu[F]&=\h\nabla_\nu F^{\mu\nu},\qquad
 K^\mu[F]=\h\nabla_\nu{}^{*}F^{\mu\nu},\\
 T_{\rm EM}^{\mu\nu}[F]
 &=F^{\mu\lambda}F^\nu{}_\lambda
   -\tfrac14\td g^{\mu\nu} F^{\rho\sigma}F_{\rho\sigma}.
\end{align}
Metric compatibility and covariant constancy of the volume form
give the Maxwell stress identity
\begin{equation}\label{eq:maxwell-stress-identity}
 \h\nabla_\mu T_{\rm EM}^{\mu\nu}[F]
   =-F^{\nu\lambda}I_\lambda-{}^{*}F^{\nu\lambda}K_\lambda .
\end{equation}

The force on matter in Eq.~\eqref{eq:divT_m} follows from the
Lorentz forces on the individual particles (\textbf{P4}). For $F=F_\circ$,
requiring the gas to gain the four-momentum lost by the field (\textbf{P1})
gives
\begin{equation*}
 F_\circ^{\nu\lambda}(a\ov J_\lambda-I_{\circ\lambda})
       ={}^{*}F_\circ^{\nu\lambda}K_{\circ\lambda},
\end{equation*}
where $I_\circ^\mu=I^\mu[F_\circ]$. The left-hand side is orthogonal
to both $\td u^\mu$ and $b_\circ^\mu$, whereas the right-hand side
lies in their span. For $b_\circ^2>0$, the two sides can agree
only if
\begin{equation}\label{eq:ideal-force-conditions}
 \td u_\mu K_\circ^\mu=0,\qquad b_{\circ\mu}K_\circ^\mu=0 .
\end{equation}
However, $K_\circ^\mu$ is not free. The projected induction law,
Eq.~\eqref{eq:induction-flux}, which preserves
$\partial_i\mathcal B^i=0$, fixes it through $\td\alpha K_\circ^i=C_B^i$,
and nothing in that law guarantees Eq.~\eqref{eq:ideal-force-conditions}.
Hence, with the matched Maxwell stress and the Lorentz force of
Sec.~\ref{sec:HD}, ideal MHD cannot satisfy \textbf{P1}--\textbf{P5} for arbitrary
clocks while preserving the magnetic constraint.\footnote{
Consider a flat $2\pi$-periodic box with unit physical lapse and
zero shift. For any divergence-free magnetic field,
$K_\circ^t=-\partial_i B^i/a=0$ and
Eq.~\eqref{eq:seed-induction-rate} gives
$aK_\circ^i=\partial_t B^i-a(\bm\nabla\times\bm Q)^i$. At one instant take
\begin{equation*}
 a=a_0+\delta a\cos x,\quad
 \bm B=B_0\bm e_x,\quad \bm w=w_0\cos y\,\bm e_y ,
\end{equation*}
with $0<a\leq1$, $\delta a\ne0$, $B_0\ne0$ and $0<|w_0|<1$.
Here $\bm\nabla\times\bm Q=w_0 B_0\sin y\,\bm e_x$ and
$\bm b_\circ=B_0\bm e_x/\Gamma$. Since $K_\circ^t=0$ and the
gas moves along $y$, Eq.~\eqref{eq:ideal-force-conditions}
requires $K_\circ^x=K_\circ^y=0$ wherever $\cos y\ne0$. Hence
\begin{equation*}
 \partial_t B^x=a w_0 B_0\sin y,\qquad \partial_t B^y=0 .
\end{equation*}
Averaging $\partial_i\partial_t B^i=0$ over the periodic $z$
direction eliminates $\partial_z\partial_t B^z$ and would require
$w_0 B_0(\partial_x a)\sin y=0$ wherever $\cos y\ne0$.
This fails, for example, at $x=\pi/2$ and $y=\pi/4$.}

\subsubsection{Non-ideal closure for projected induction}\label{sec:projected-induction}

We now seek an auxiliary field $F$ that preserves the Maxwell stress
of $F_\circ$ and supplies the required four-force through an electric
current. Writing $J_{\rm eff}^\mu=I^\mu-I_{\rm comp}^\mu$, we can absorb
the magnetic term in Eq.~\eqref{eq:maxwell-stress-identity} into the
Lorentz force if the compensating current $I_{\rm comp}^\mu$ satisfies
\begin{equation}\label{eq:I'eq}
 F^{\nu\lambda}I_{{\rm comp},\lambda}
       =-{}^{*}F^{\nu\lambda}K_\lambda .
\end{equation}
Defining the comoving fields by
$e^\mu=F^{\mu\nu}\td u_\nu$ and $b^\mu={}^{*}F^{\nu\mu}\td u_\nu$,
we obtain the work condition $e_\mu I_{\rm comp}^\mu=b_\mu K^\mu$ by
contracting Eq.~\eqref{eq:I'eq} with $\td u_\nu$.
An electric field parallel to $b^\mu$ permits this work and preserves the
vanishing Poynting flux of the seed in the fluid frame.\footnote{In a
comoving orthonormal frame the Maxwell stress gives
$T_{\rm EM}^{0i}=F^{0j}F^i{}_j=(\bm e\times\bm b)^i$. This flux
vanishes for the ideal seed, $\bm e=0$, and for $\bm e=\lambda\bm b$,
even when the latter field does work on a field-aligned current.}
We therefore take
\begin{equation}\label{eq:aligned-comoving-fields}
 e^\mu=\lambda b^\mu .
\end{equation}
Let $X_\parallel^\mu$ and $X_\perp^\mu$ be the projections of a
four-vector $X^\mu$ onto the plane spanned by $\td u^\mu$ and $b^\mu$
and its orthogonal complement, respectively. For $b^2>0$ and
$\lambda\ne0$, $F$ is invertible, with ${}^{*}F=-F/\lambda$ on the first
plane and ${}^{*}F=\lambda F$ on the second. The force balance then fixes the
compensating current,
\begin{equation}\label{eq:aligned-compensating-current}
 I_{\rm comp}^\mu=\lambda^{-1}K_\parallel^\mu-\lambda K_\perp^\mu .
\end{equation}

To retain the seed's comoving energy density, the auxiliary fields
must satisfy $e^2+b^2=b_\circ^2$. Matching the magnetic tension fixes
their common axis along $b_\circ^\mu$. We can therefore write
$b^\mu=\cos\theta\,b_\circ^\mu$ and $e^\mu=-\sin\theta\,b_\circ^\mu$,
so that $\lambda=-\tan\theta$ in Eq.~\eqref{eq:aligned-comoving-fields}.
The corresponding duality rotation,
\begin{equation}\label{eq:def_Fnonideal}
 F^{\mu\nu}
   =\cos\theta\,F_\circ^{\mu\nu}
       +\sin\theta\,{}^{*}F_\circ^{\mu\nu},
\end{equation}
preserves the stress, $T_{\rm EM}^{\mu\nu}[F]=T_{\rm EM}^{\mu\nu}[F_\circ]$,
and puts a fraction $\sin^2\theta$ of the comoving field energy
in the electric field. The ideal seed is recovered for $\theta=0$, which requires
$K_{\circ,\parallel}^\mu=0$, i.e., Eq.~\eqref{eq:ideal-force-conditions}.
Since the projected induction law generally gives a nonzero
$K_{\circ,\parallel}^\mu$, we choose a constant $\theta$ with $\sin\theta\cos\theta\ne0$, so that $F$ is
invertible wherever $b_\circ^2>0$.
Since $I_{\rm comp}^\mu$ in Eq.~\eqref{eq:aligned-compensating-current}
satisfies Eq.~\eqref{eq:I'eq}, the stress identity~\eqref{eq:maxwell-stress-identity}
for $F$ gives the Lorentz force
\begin{equation}\label{eq:hdivT_EM}
\begin{aligned}
 f_{\rm L}^\nu=F^{\nu\lambda}J_{{\rm eff},\lambda}
   &=-\h\nabla_\mu T_{\rm EM}^{\mu\nu}[F_\circ]\\
   &=F_\circ^{\nu\lambda}I_{\circ\lambda}
     +{}^{*}F_\circ^{\nu\lambda}K_{\circ\lambda},
\end{aligned}
\end{equation}
where we used $T_{\rm EM}[F]=T_{\rm EM}[F_\circ]$ and, in the last step,
Eq.~\eqref{eq:maxwell-stress-identity} for $F_\circ$.
As a macroscopic closure for Eq.~\eqref{eq:divT_m}, we use the
auxiliary field $F$ and set $a\ov J^\mu=J_{\rm eff}^\mu$. The resulting force density
$F^{\nu\lambda}J_{{\rm eff},\lambda}/a$ cancels the opposite term
in the balance for $\ov T_{\rm EM}^{\mu\nu}=T_{\rm EM}^{\mu\nu}/a$.

Although the force balance requires the auxiliary field $F$, the
evolution uses only the ideal seed $F_\circ$. The induction law,
Eq.~\eqref{eq:induction-flux}, evolves the magnetic flux of $F_\circ$.
The Lorentz force cancels when the matter and electromagnetic stress
balances are combined, and the combined stress contains only
$T_{\rm EM}[F]=T_{\rm EM}[F_\circ]$. The rotated auxiliary field therefore does not appear in the final
MHD evolution equations in practice.

For $B_i=\gamma_{ij}B^j$, the seed's magnetic
four-vector satisfies $b_\circ^t=\Gamma B_i v^i/\td\alpha$ and
$b_\circ^i=B^i/\Gamma+b_\circ^t\td V^i$. The resulting stress is
\begin{equation}\label{eq:T_EM_ideal}
 T_{\rm EM}^{\mu\nu}=
 b_\circ^2\td u^\mu\td u^\nu+
 \tfrac12 b_\circ^2\td g^{\mu\nu}-b_\circ^\mu b_\circ^\nu.
\end{equation}

We note one caveat of this closure. The projection does work
$e_\mu J_{\rm eff}^\mu=-b_{\circ\mu}K_\circ^\mu$ on the gas in the
fluid frame. This work can have either sign, so the projection can heat
or cool the gas locally
(Appendix~\ref{app:ideal-seed-obstruction}).

\section{Final equations}\label{sec:final-equations}

We collect the equations for gray radiation MHD with a common
clock rate $a$. Both angular transport and the M1 closure couple
to the same MHD equations.
The rescaled Eulerian mass density is
$D\equiv-\rho\td u^\mu\td n_\mu/a=\rho\Gamma/a$, and the rescaled
MHD and radiation stresses are
\begin{align}
 \ov T^{\mu\nu}
   &=\frac{1}{a}\Big[(\rho h+b_\circ^2)\td u^\mu\td u^\nu
       +(p+b_\circ^2/2)\td g^{\mu\nu}
       -b_\circ^\mu b_\circ^\nu\Big],\nonumber\\
 \ov R^{\mu\nu}&=\ov E\td n^\mu\td n^\nu
       +\td n^\mu\ov F^\nu+\ov F^\mu\td n^\nu+\ov P^{\mu\nu},
 \label{eq:killing-full-stress}
\end{align}
where $h=1+(u+p)/\rho$ is the gas enthalpy per unit rest mass and
$b_\circ^2=\td g_{\alpha\beta}b_\circ^\alpha b_\circ^\beta$. The radiation
moments measured by the effective Eulerian observer already contain
the factor $1/a$. The physical stresses are
$T_{\rm MHD}=aL\ov T L^{\mathsf T}$ and $R=aL\ov R L^{\mathsf T}$,
so the total physical stress is $\mathcal T=aL(\ov T+\ov R)L^{\mathsf T}$.
The mass, MHD energy and momentum, and magnetic field evolve according to
\begin{widetext}
    \begin{align}
    \partial_t(\sg D) + \partial_i(\sg D\td{V}^i) &= -\sigma \sg D\\ \label{eq:final_divT}
    \partial_t(\sqrt{-\td{g}}\,\ov{T}^t_\mu) + \partial_j (\sqrt{-\td{g}}\,\ov{T}^{j}_\mu) &= \sqrt{-\td{g}}\left\{\td{\Gamma}^{\lambda}_{\nu \mu}\ov{T}^{\nu}_\lambda + \A[\ov{T}]_\mu +\ov{G}_\mu -\sigma \ov{T}^t_\mu\right\}\\
    \partial_t \B^i &= \sqrt\gamma\,[\mathsf P_{\rm curl}(a\bm\nabla\times\bm Q)]^i,\label{eq:final-induction}
\end{align}
\end{widetext}
where $\sigma=\partial_t\ln a$. The pressure law is given in
Sec.~\ref{sec:HD}. The projection $\mathsf P_{\rm curl}$ is applied to the induction rate to preserve the initial constraint
$\partial_i\B^i=0$. The Lorentz four-force cancels in the MHD stress
balance. Either of the following radiation equations supplies the
four-force $\ov G_\mu$ on matter.

\emph{Gray angular transport.} For each direction $\bm\ell$, evolve
the frequency-integrated intensity $\ov I=I/a$ in the effective
Eulerian frame. Its density $\ov{\mathcal U}=\sqrt\gamma\,\ov I$ obeys
\begin{equation}\label{eq:gray-angular}
\begin{aligned}
 \partial_t\ov{\mathcal U}
 &+\partial_i(\td V^i\ov{\mathcal U})
  +\nabla_\Omega\cdot(\dot{\bm\ell}\,\ov{\mathcal U})\\
 &=(\mathcal Q-\sigma)\ov{\mathcal U}+\mathcal S .
\end{aligned}
\end{equation}
Here $\td V^i=a(\alpha\ell^i-\beta^i)$ is the photon coordinate
velocity. The angular drift $\dot{\bm\ell}$ and fractional energy
change $\mathcal Q$ along a ray are independent of photon energy
(Appendix~\ref{app:spectral-transfer}). For $s^\mu=\td n^\mu+\ell^\mu$
and $\mathcal D=-s^\mu\td u_\mu$, the gray collision source is
$\mathcal S=\sqrt{-\td g}\,\mathcal D^{-3}\ov{\mathcal S}_0$,
where $\ov{\mathcal S}_0$ is the rescaled intensity change per unit
path length in the fluid frame (Appendix~\ref{app:spectral-collisions}).
The angular moments give the radiation stress and the force on the gas,
\begin{align*}
 \ov R^{\mu\nu}&=\int s^\mu s^\nu\ov I\,\mathrm d\Omega,\\
 \sqrt{-\td g}\,\ov G^\nu&=-\int s^\nu\mathcal S\,\mathrm d\Omega .
\end{align*}

\emph{Gray two-moment transport.} Alternatively, evolve the four
radiation energy and momentum densities $\sqrt{-\td g}\,\ov R^t{}_\mu$
according to
\begin{equation}\label{eq:final-divR}
\begin{aligned}
 &\partial_t(\sqrt{-\td g}\,\ov R^t{}_\mu)
  +\partial_j(\sqrt{-\td g}\,\ov R^j{}_\mu)\\
 &\quad=\sqrt{-\td g}\left(
   \td\Gamma^\lambda_{\nu\mu}\ov R^\nu{}_\lambda
   +\A[\ov R]_\mu-\ov G_\mu-\sigma\ov R^t{}_\mu\right).
\end{aligned}
\end{equation}
The M1 closure in Sec.~\ref{sec:moment-transport} supplies the
radiation pressure from $\ov E$ and $\ov F^i$. An interaction model
such as Eq.~\eqref{eq:radiation-gray-force} gives $\ov G_\mu$, which
enters the radiation and MHD balances with opposite signs.

\subsubsection*{Valencia energy equation}

The rescaled Valencia energy density is $\ov\tau=\ov T^{\mu\nu}\td n_\mu\td n_\nu-D$.
Projecting Eq.~\eqref{eq:final_divT} along $-\td n_\mu$ and subtracting the rest-mass balance gives
\begin{equation}\label{eq:valencia-energy}
\begin{aligned}
 &\partial_t(\sg\ov\tau)+\partial_i\!\left[\sqrt{-\td g}
    (\ov S^i-Dv^i)-\sg\,\td\beta^i\ov\tau\right]\\
 &\quad=\sqrt{-\td g}\,\Bigl[\ov S^{ij}\td K_{ij}-\ov S^i\partial_i\ln\td\alpha\\
 &\qquad\quad-\td n_\mu\bigl(\A[\ov T]^\mu+\ov G^\mu\bigr)
       -\sigma\ov\tau/\td\alpha\Bigr].
\end{aligned}
\end{equation}
Here $\ov S^i$ and $\ov S^{ij}$ are the energy flux and spatial stress of
$\ov T^{\mu\nu}$ measured by the effective Eulerian observer, and
$\td K_{ij}=(\mathcal L_{\td{\bm\beta}}\gamma_{ij}-\partial_t\gamma_{ij})/(2\td\alpha)$
is the effective extrinsic curvature.

\subsection{Distinct observers for matter and radiation}\label{sec:two-clocks}

Keeping the clock rate $a$ for the gas and magnetic field, we can
prescribe a second dilation factor $0<a'(t,x^i)\leq1$ for radiation.
Replacing $a$ by $a'$ in the construction of Sec.~\ref{sec:observers}
defines a separate effective metric and Eulerian observer for radiation.
In a region of constant rates, photons propagate and interact at
$a'/a$ times their usual rates in MHD time. The optical depth through
a stationary column of gas is therefore unchanged.

To see how the two clocks enter the exchange of energy and momentum,
we write Eqs.~\eqref{eq:final_divT} and~\eqref{eq:final-divR} in
physical variables (Appendix~\ref{app:physical-operator}). On a
stationary spacetime the flux divergence and metric source of a
stress $S^{\mu\nu}$ give the rate
\begin{equation*}
 \mathcal H_\nu[S]\equiv
 \tfrac12 S^{\alpha\beta}\partial_\nu g_{\alpha\beta}
 -\frac{1}{\sqrt{-g}}\partial_i(\sqrt{-g}\,S^i{}_\nu).
\end{equation*}
The MHD and radiation stresses then obey
\begin{equation}\label{eq:two-clock-stresses}
\begin{aligned}
 \partial_t T_{\rm MHD}^t{}_\nu
 &=a\left(\mathcal H_\nu[T_{\rm MHD}]+G_{{\rm phys},\nu}\right),\\
 \partial_t R^t{}_\nu
 &=a'\left(\mathcal H_\nu[R]-G_{{\rm phys},\nu}\right).
\end{aligned}
\end{equation}
We evaluate a single four-force density $G_{\rm phys}$ from the
physical state of the gas and radiation. To compute the rescaled
force $\ov G'$ from Eq.~\eqref{eq:radiation-gray-force}, we use
$a'$ and express the gas four-velocity in the radiation metric.
With $L'=\operatorname{diag}(a',1,1,1)$ the contravariant components
of the two rescaled forces are related by
\begin{equation*}
 G_{\rm phys}=a'L'\ov G'=aL\ov G,\qquad
 \ov G=\frac{a'}{a}L^{-1}L'\ov G' .
\end{equation*}
The exchange terms in Eq.~\eqref{eq:two-clock-stresses} thus sum to
$(a-a')G_{{\rm phys},\nu}$ per unit coordinate time. They cancel
when we divide each equation by its own rate. Both rates drop out
in steady flow, and $a'=a$ recovers Eq.~\eqref{eq:radiation-paired-exchange}.

\section{Interpretation}\label{sec:interpretation}
We first consider the common clock. On a stationary background, $a$
multiplies the undilated rates of change of the physical matter and
radiation energy and momentum densities
(Appendix~\ref{app:continuum-properties}). For the nonlocal magnetic
induction equation~\eqref{eq:final-induction}, the projection removes
only the component of the induction rate along the wave vector in
Fourier space, which a curl does not have. It therefore leaves the MHD
wave speeds unchanged at leading order for waves short compared with
the scale of $a$.

At finite opacity, the matter--radiation four-force enters the
gray M1 equations without derivatives, so it does not affect the wave
speeds. At fixed physical state and wave vector, the clock thus
multiplies every wave frequency by $a$. The wave modes and the speeds
$\xi^i$ measured by the Eulerian observer are unchanged, while the
coordinate speeds become
\begin{equation}\label{eq:dilated-wavespeed}
 \td\lambda^i=\td\alpha\,\xi^i-\td\beta^i
   =a(\alpha\xi^i-\beta^i)=a\lambda^i.
\end{equation}
This holds for all seven MHD modes and, for $\ov E>0$ and
$\mathfrak f<1$, all four radiation modes. For explicit evolution, the
Courant condition
$\Delta t\le C_{\rm CFL}\min_{\rm cells,\,i}(\Delta x^i/\max_{\rm modes}|\td\lambda^i|)$
thus allows a timestep larger by $1/a$ in each cell, consistent with
the time-dilation method \cite{Hopkins:2025nxt}.

\subsection{Variability of a radiation beam}\label{sec:beam-variability}

As pointed out in Ref.~\cite{Cho:2024wsp}, interpreting variability has
been one of the main weaknesses of earlier scale-bridging methods. A
continuous clock in this framework lets us relate variability in the inner flow to the
signal received by the outer gas.

We illustrate this with a radiation beam.
How often does gas at $a=1$ receive pulses of radiation from
the dilated inner accretion flow? Consider a collisionless beam
propagating along $+x$ in flat spacetime, with $\alpha=1$, $\beta^i=0$ and
a stationary dilation factor $a(x)>0$. The photon energy and
direction are constant (Appendix~\ref{app:spectral-transfer}).
With $\ov{\mathcal U}=I/a$ and $\td V^x=a$,
Eq.~\eqref{eq:gray-angular} for the gray intensity $I$ reduces to
\begin{equation*}
 \partial_t(I/a)+\partial_x I=0.
\end{equation*}
With the travel time $T(x)=\int_0^x\mathrm dy/a(y)$, the general
solution is $I(x,t)=F[T(x)-t]$. For a source at $x_s$ and a receiver
at $x_r>x_s$, both at rest,
\begin{equation*}
 I(x_r,t)=I(x_s,t-\Delta T),\qquad
 \Delta T=T(x_r)-T(x_s).
\end{equation*}
Every pulse takes the same time $\Delta T$ to reach the gas, so the
time between pulses in simulation time $t$ is the same at the receiver
as at emission.

\begin{figure*}[t]
 \centering
\begin{tikzpicture}[
    x=1pt,y=1pt,font=\footnotesize,
    beam/.style={TealBlue!85!black,line width=.85pt},
    dilation/.style={Violet!80!black,dashed,line width=.7pt},
    probe/.style={BurntOrange!90!black},
    local spectrum/.style={probe,line width=1.15pt},
    coordinate spectrum/.style={RoyalBlue!85!black,line width=.8pt,
                                dash pattern=on 2.4pt off 1.4pt},
    frame/.style={black!80,line width=.45pt},
    guide/.style={black!14,line width=.35pt},
    tick/.style={font=\scriptsize,inner sep=1.5pt},
    line join=round]
  \input{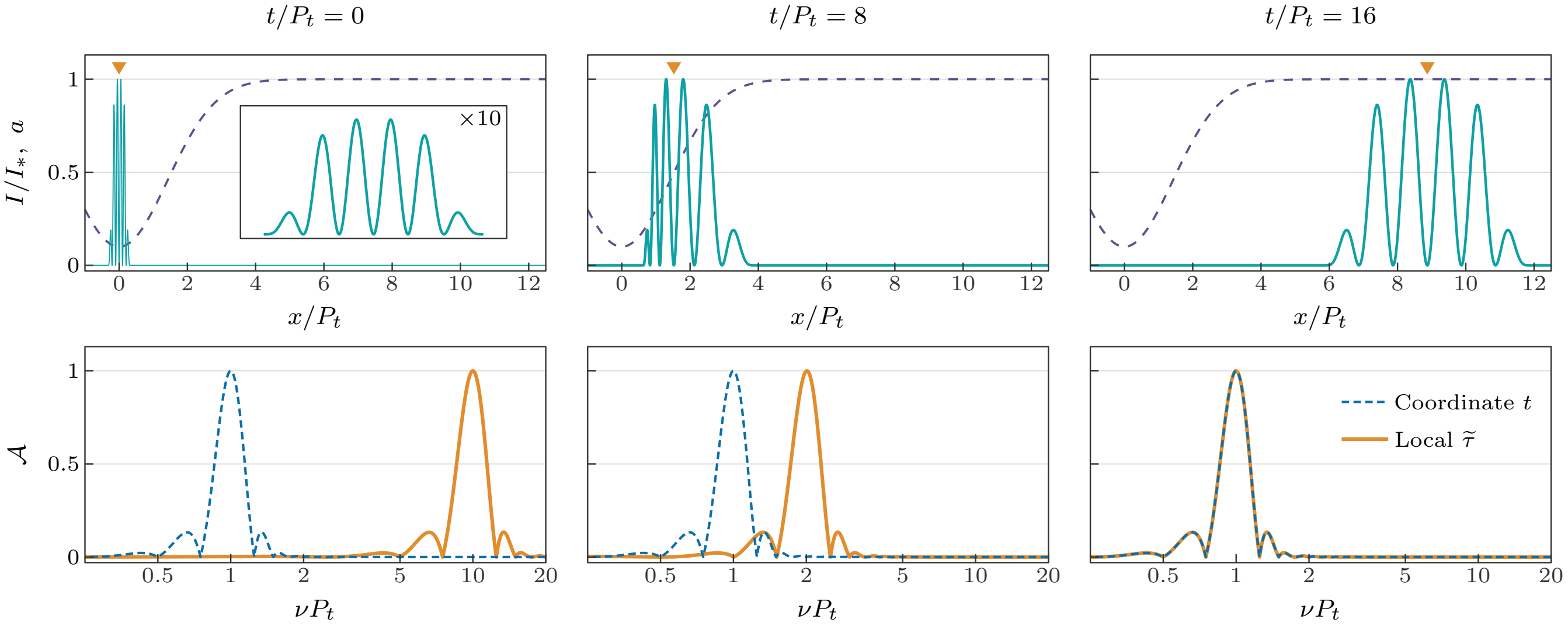}
  \foreach \offset/\epoch/\profile/\location/\logshift in {
      0/0/\beamStart/\probeStart/\shiftStart,
      162/8/\beamMiddle/\probeMiddle/\shiftMiddle,
      324/16/\beamEnd/\probeEnd/\shiftEnd}{
    \begin{scope}[xshift=\offset pt]
      \node at (63.25,80) {$t/P_t=\epoch$};
      \begin{scope}[x=11pt,y=60pt]
        \foreach \y in {0.5,1}
          \draw[guide] (-1,\y) -- (12.5,\y);
        \draw[dilation] plot coordinates {\beamClock};
        \ifnum\epoch=0
          \draw[beam,line width=.35pt] (-1,0) -- plot coordinates {\profile} -- (12.5,0);
        \else
          \draw[beam] (-1,0) -- plot coordinates {\profile} -- (12.5,0);
        \fi
        \fill[probe] (\location,1.025) -- ++(-2.4pt,4pt) -- ++(4.8pt,0) -- cycle;
        \draw[frame] (-1,-.03) rectangle (12.5,1.13);
        \foreach \x in {0,2,...,12}
          \draw[frame] (\x,.015) -- (\x,-.03) node[tick,below] {$\x$};
        \foreach \y in {0,0.5,1}{
          \draw[frame] (-1,\y) -- ++(2.7pt,0);
          \ifnum\epoch=0
            \node[tick,left] at (-1,\y) {$\y$};
          \fi}
      \end{scope}
      \ifnum\epoch=0
        \node[rotate=90] at (-33,33) {$I/I_\ast,\ a$};
        \begin{scope}[xshift=82pt,yshift=10pt,x=110pt,y=37pt]
          \filldraw[frame,fill=white] (-.39,-.035) rectangle (.39,1.12);
          \draw[beam] plot coordinates {\beamStart};
          \node[tick,anchor=north east] at (.39,1.12) {$\times 10$};
        \end{scope}
      \fi
      \node at (63.25,-17) {$x/P_t$};

      \begin{scope}[xshift=35.977pt,yshift=-94pt,x=78.031pt,y=60pt]
        \foreach \y in {0.5,1}
          \draw[guide] (-.60206,\y) -- (1.30103,\y);
        \begin{scope}
          \clip (-.60206,-.03) rectangle (1.30103,1.13);
          \begin{scope}[shift={(\logshift,0)}]
            \draw[local spectrum] plot coordinates {\beamSpectrum};
          \end{scope}
          \draw[coordinate spectrum] plot coordinates {\beamSpectrum};
        \end{scope}
        \draw[frame] (-.60206,-.03) rectangle (1.30103,1.13);
        \foreach \u/\f in {-.30103/0.5,0/1,.30103/2,.69897/5,1/10,1.30103/20}
          \draw[frame] (\u,.015) -- (\u,-.03) node[tick,below] {$\f$};
        \foreach \y in {0,0.5,1}{
          \draw[frame] (-.60206,\y) -- ++(2.7pt,0);
          \ifnum\epoch=0
            \node[tick,left] at (-.60206,\y) {$\y$};
          \fi}
      \end{scope}
      \node at (63.25,-111) {$\nu P_t$};
      \ifnum\epoch=0
        \node[rotate=90] at (-33,-61) {$\mathcal A$};
      \fi
      \ifnum\epoch=16
        \draw[coordinate spectrum] (70,-44) -- (85,-44)
          node[tick,right,black] {Coordinate $t$};
        \draw[local spectrum] (70,-56) -- (85,-56)
          node[tick,right,black] {Local $\td\tau$};
      \fi
    \end{scope}}
\end{tikzpicture}
 \caption{\label{fig:beam-variability}A radiation packet with
 intensity $I=I_\ast W\sin^2[\pi(T(x)-t)/P_t]$, where the smooth window
 $W$ spans six cycles, propagates out of a region with $a(0)=0.1$. The upper panels show the gray intensity
 in units of its peak value $I_\ast$ (solid) and the dilation
 factor $a(x)$ (dashed). The inset shows the initial packet at
 ten times the horizontal scale. Each triangle marks a fixed
 observer at the position of the packet center in that snapshot.
 The lower panels show the Fourier amplitude $\mathcal A$ of
 $\delta I=I-I_\ast W/2$ over the
 full passage at each marked position. We normalize each spectrum
 to its amplitude at the modulation frequency on the corresponding
 clock. The peak stays near $\nu P_t=1$ in simulation time $t$
 (dashed). In effective proper time $\td\tau$ (solid) it shifts
 from $\nu P_t\simeq10$ to $\nu P_t\simeq1$.}
\end{figure*}

For a modulation of coordinate period $P_t$, the phase is
$\varphi=2\pi[T(x)-t]/P_t$. Both Eulerian observers of
Sec.~\ref{sec:observers} remain at fixed $x$. The physical observer
measures the coordinate frequency $\nu_t$, since
$\mathrm d\tau=\mathrm dt$. The effective observer measures the local
frequency $\nu_{\rm loc}$ in cycles per unit proper time $\td\tau$, with
$\mathrm d\td\tau=a(x)\,\mathrm dt$. Thus
\begin{align}
 \nu_t &=-\frac{1}{2\pi}\partial_t\varphi=\frac{1}{P_t},
 \nonumber\\
 \nu_{\rm loc} &=-\frac{1}{2\pi}\td n^\mu\partial_\mu\varphi
             =\frac{\nu_t}{a(x)} .
 \label{eq:beam-frequencies}
\end{align}
Since $\nu_t$ is fixed along the beam and the coordinate speed is
$a(x)$, the wavelength $a(x)P_t$ grows as the beam leaves the dilated
region.

Figure~\ref{fig:beam-variability} shows this for a six-cycle packet in
$a(x)=1-0.9\exp[-x^2/(4P_t^2)]$. At each marked position we Fourier
transform the intensity over the passage of the packet. In simulation
time the spectrum peaks at $\nu P_t\simeq1$ everywhere. In local time
the three effective observers measure $\nu_{\rm loc}P_t=10$, $2.01$
and $1.00$, respectively. This redshift of the intensity modulation
reflects the different clock rates. The photon energy itself is conserved along each ray,
since $\mathcal Q=0$ in Eq.~\eqref{eq:radiation-redshift}.
This differs from the local measurements of \textbf{P5}. There, the
effective and physical observers measure the same velocities and
energies, and only the coordinate rates change. Here, the modulation
frequency is fixed in coordinate time along the beam, so observers at
different $a$ measure different local frequencies. The modulation
records the clock of the source rather than the local state.

\textit{Variability driven by the inner flow.} If we prescribe
$P_t$ as in Fig.~\ref{fig:beam-variability}, the received period
is independent of $a_s=a(x_s)$. Now let the inner flow set the
emission times. Suppose the flow has constant Eulerian speed
$v$ in a region of uniform $a_s$ and carries density maxima
spaced by $\ell$ past a fixed emitting surface at $x_s$.
If each passage produces a pulse, an effective observer at
the surface measures a period $P_s=\ell/v$.
Since the maxima move at coordinate speed
$|\mathrm dx/\mathrm dt|=a_s v$, the gas at $a(x_r)=1$ receives
the pulses with period
\begin{equation}\label{eq:beam-received}
 P_{\rm rec}=P_t=\frac{P_s}{a_s}.
\end{equation}
The gas receives $\Delta t/P_t=a_s\Delta t/P_s$ cycles in a
time $\Delta t$. For example, in $\Delta t=10^3P_s$ the inner
flow completes one cycle for $a_s=10^{-3}$, whereas the
undilated flow completes $10^3$ cycles at the same $\ell$ and $v$.

We now return to the interpretation of variability raised at the
beginning of this section. For a light curve $I_s(\td\tau_s)$ measured
in the source's local time, the gas receives
$I(x_r,t)=I_s[a_s(t-\Delta T)]$. Rescaling time by $a_s$ therefore
recovers the source light curve, and a periodic signal is recovered
exactly, with period $P_s$. Over a simulation time $\Delta t$, however, the
gas samples only $a_s\Delta t$ of the source's local time. For a
turbulent source, rescaling cannot recover the fluctuations, or their
forces on the outer gas, that the undilated flow would produce in the
remaining $(1-a_s)\Delta t$.

\textit{Momentum deposited in the outer gas.} We now consider the
implication for radiative feedback. What matters is the momentum the
outer gas receives over its response time $t_{\rm resp}$. Consider an optically thin scattering layer at rest,
illuminated by the flux $F_\ast[1+\eta\cos\Phi(t)]$ with $0<\eta<1$.
By Eq.~\eqref{eq:radiation-gray-force}, the oscillating part of the force
integrates to zero over each cycle, so over $t_{\rm resp}$ it changes
the impulse from its steady value by at most a fraction
$\eta P_t/(\pi t_{\rm resp})$. The dilated calculation therefore gives
the correct momentum deposition to leading order when the gas receives
many pulses per response time,
\begin{equation}\label{eq:beam-averaging}
 \frac{P_s}{a_s}\ll t_{\rm resp}.
\end{equation}
When it receives less than a cycle, the impulse can depart from its
steady value by up to the fraction $\eta$, even for
$\Delta T\ll t_{\rm resp}$.

\subsection{Global conservation of energy and momentum}\label{sec:global-conservation}

Each symmetry of the physical background gives a conserved quantity
for any clock. Let $\xi$ be a Killing vector of the physical metric
$g$ that commutes with the time vector $k=\partial_t$. Along the
physical geodesic with affine parameter $\lambda$, we have
$p^\mu\nabla_\mu p_\nu=0$ and $\mathrm dt/\mathrm d\lambda=p^t$. Since
Eq.~\eqref{eq:Vtilde} multiplies both phase-space rates by $a$, a free
particle obeys
\begin{equation*}
 \frac{\mathrm d}{\mathrm dt}(p_\nu\xi^\nu)
 =\frac{a}{p^t}\frac{\mathrm d}{\mathrm d\lambda}(p_\nu\xi^\nu)
 =\frac{a}{p^t}p^\mu p^\nu\nabla_{(\mu}\xi_{\nu)}=0 ,
\end{equation*}
where $\nabla$ is the Levi-Civita connection of $g$ and the last
equality follows from the Killing equation. Thus a free particle
conserves its energy $-p_t$ and, in axial symmetry, its angular
momentum $p_\phi$, for any smooth positive clock $a(t,x^i)$.

The coupled system of gas, field, and radiation conserves the same
quantities. Let $\mathcal T^{\mu\nu}=T_{\rm MHD}^{\mu\nu}+R^{\mu\nu}$
be the total physical stress, and define its physical current,
coordinate density, and flux by
\begin{equation*}
 j_\xi^\mu=\mathcal T^\mu{}_\nu\xi^\nu,\qquad
 U_\xi=\sqrt{-g}\,j_\xi^t,\qquad
 \Phi_\xi^i=\sqrt{-g}\,j_\xi^i ,
\end{equation*}
with indices lowered by $g$. The energy current is $-j_k^\mu$ and
the angular momentum current is $j_m^\mu$ for $m=\partial_\phi$.
On a time-dependent metric, the balance for the energy density
$-U_k$ includes the geometric source
$-\sqrt{-g}\,\mathcal T^{\mu\nu}\partial_t g_{\mu\nu}/(2a)$
from Eq.~\eqref{eq:physical-mixed-balance}.
The Lorentz forces cancel between gas and field, and the radiation
four-forces cancel between gas and photons. On a stationary metric
and in the absence of external forces, contracting the physical stress balance
\eqref{eq:physical-mixed-balance} with $\xi^\nu$ gives
\begin{equation}\label{eq:knuTmunu}
 \frac{1}{a}\partial_t U_\xi+\partial_i\Phi_\xi^i
 =\frac{\sqrt{-g}}{2}\mathcal T^{\mu\nu}
     (\mathcal L_\xi g)_{\mu\nu}=0 .
\end{equation}
Here the spatial derivatives of $\xi^\nu$ from the flux combine
with the metric source to give the Lie derivative of $g$.

The clock changes only the rate of accumulation, not the physical
flux. At a given state $\Phi_\xi^i$ is independent of $a$. When
$\partial_t U_\xi=0$, the net flux through every closed surface
therefore vanishes for any $a(t,x^i)$. In a steady, axisymmetric outflow the
energy and angular momentum fluxes through successive cross sections
therefore agree if neither quantity escapes through the sides.

When the flow is not steady, the clock also enters the conserved
charge. For a stationary clock, integration over a fixed coordinate
volume $V$ gives
\begin{equation}\label{eq:global-killing-charge}
 \frac{\mathrm d}{\mathrm dt}\int_V\frac{U_\xi}{a}\,\mathrm d^3x
 =-\oint_{\partial V}\Phi_\xi^i\,\mathrm d\Sigma_i ,
\end{equation}
where $\mathrm d\Sigma_i$ is the outward directed coordinate area
element. The conserved energy is thus $-\int_V (U_k/a)\,\mathrm d^3x$.
The integrand reduces to the usual energy density
$-U_k=-\sqrt{-g}\,\mathcal T^t{}_t$ where $a=1$. For a time-dependent
clock the right-hand side of Eq.~\eqref{eq:global-killing-charge}
acquires the term
$-\int_V(\partial_t\ln a)\,U_\xi/a\,\mathrm d^3x$.

\subsection{The Bernoulli integral of radiation MHD}\label{sec:killing-currents}

The clock also leaves the Bernoulli integrals unchanged, i.e., the
energy and angular momentum carried per unit rest mass. The physical
rest-mass current $\rho u^\mu$ obeys the same balance as $j_\xi^\mu$
in Eq.~\eqref{eq:knuTmunu}. For a direction $i$ with $u^i\ne0$, the
flux of Killing momentum per unit rest-mass flux is
\begin{equation}\label{eq:bernoulli-clock-ratio}
 \mathcal B_\xi=\frac{j_\xi^i}{\rho u^i}
 =\frac{\mathcal T^i{}_\nu\xi^\nu}{\rho u^i}
 \qquad (\text{no sum on }i).
\end{equation}
This ratio depends only on the physical state, not on $a$. It is
independent of $i$ only where $j_\xi^i$ is parallel to $\rho u^i$,
i.e., where no energy or angular momentum crosses the streamlines.
In a steady flow, $\mathcal B_\xi$ is then constant along each
streamline (Appendix~\ref{app:continuum-bernoulli}).
For pure hydrodynamics, $j_\xi^i=\rho u^i\,h\,u_\nu\xi^\nu$, so
$\mathcal B_\xi=h\,u_\nu\xi^\nu$ is independent of $i$, and
$-\mathcal B_k=-hu_t$ is the relativistic Bernoulli constant.

In a stationary, axisymmetric flow, $\mathcal B_\xi$ is constant on
each magnetic surface to which the total fluxes are tangent. In
axisymmetry the magnetic field lines lie on surfaces of constant
magnetic flux $\Psi$. Below, $A\in\{r,\theta\}$ denotes the poloidal
coordinates. For
$\xi=k$, $-\mathcal B_k$ is the total energy per unit rest mass, and
for $\xi=m$, $\mathcal B_m$ is the angular momentum per unit rest
mass. The angular momentum balance
$a^{-1}\partial_t(\sqrt{-g}\,j_m^t)+\partial_A(\sqrt{-g}\,j_m^A)=0$
holds even when the physical metric
depends on time. With both symmetries, the poloidal divergences of
the mass, energy, and angular momentum fluxes vanish for any clock.
If the total flux is tangent to a regular magnetic surface carrying
poloidal mass flux, $j_\xi^A=\rho u^A\mathcal B_\xi$, and mass
conservation gives
\begin{equation*}
 0=\partial_A(\sqrt{-g}\,\rho u^A\mathcal B_\xi)
   =\sqrt{-g}\,\rho u^A\partial_A\mathcal B_\xi .
\end{equation*}
The conserved energy and angular momentum on each such surface are
therefore the undilated integrals
\begin{align}
 \mathcal E(\Psi)&=-\frac{\mathcal T^A{}_t}{\rho u^A},\nonumber\\
 \mathcal L(\Psi)&=\frac{\mathcal T^A{}_\phi}{\rho u^A},
 \label{eq:killing-surface}
\end{align}
where either poloidal component with nonzero mass flux gives the same
ratio. In stationary, axisymmetric ideal MHD with
$\mathcal F_{t\phi}=0$, the MHD fluxes are tangent to the magnetic
surface (Appendix~\ref{app:continuum-bernoulli}). Setting
$R^{\mu\nu}=0$ in Eq.~\eqref{eq:killing-surface} then recovers the
integrals of Ref.~\cite{1978PhRvD..18.1809B}.

Freely streaming radiation can change these integrals by carrying
energy and angular momentum across magnetic surfaces. At optical
depth $\tau\ll1$, a photon traveling in the unit spatial direction
$\ell^\mu$ has physical null direction $l^\mu=n^\mu+\ell^\mu$. In
terms of the physical Eulerian gray intensity $I(\bm\ell)$, the full
ratio through the chosen surface is
\begin{equation}\label{eq:killing-thin}
 \mathcal B_\xi=
 \frac{\left(T_{\rm MHD}{}^A{}_\nu
       +\int I(\bm\ell)l^A l_\nu\,\mathrm d\Omega\right)
        \xi^\nu}{\rho u^A}.
\end{equation}
For one freely streaming beam the angular moment is $E l^A l_\nu$,
where $E$ is its physical Eulerian energy density. Photons crossing the side of a mass tube move Killing
energy and angular momentum into neighboring tubes, so even a
collisionless beam can carry energy independently of the gas.

Trapped radiation instead moves with the gas and adds to its
enthalpy. At $\tau\gg1$ the leading comoving radiation pressure is
$E_0/3$, where $E_0$ is the physical comoving energy density
\cite{Shibata:2011kx}. For $\xi=k,m$ the poloidal pressure flux
vanishes because $\xi^A=0$, and
\begin{equation}\label{eq:killing-thick}
 \mathcal B_\xi\simeq
 \frac{T_{\rm MHD}{}^A{}_\nu\xi^\nu}{\rho u^A}
 +\frac{4E_0}{3\rho}\,u_\nu\xi^\nu .
\end{equation}
Trapped radiation thus increases the specific enthalpy by
$4E_0/(3\rho)$. At finite mean free path, a diffusive flux can carry
energy across the surface (Appendix~\ref{app:killing-radiation}).

\subsubsection{Radial flux diagnostics}

Radially integrated fluxes diagnose these balances in a simulation.
Define the inward mass current $j_M^\mu=-\rho u^\mu$ and the outward
energy current $j_E^\mu=-\mathcal T^\mu{}_{t}$. The mass balance and
Eq.~\eqref{eq:knuTmunu} then give, for $X=M,E$,
\begin{equation}\label{eq:physical-energy-mass-balance}
 a^{-1}\partial_t(\sqrt{-g}\,j_X^t)
      +\partial_i(\sqrt{-g}\,j_X^i)=0 .
\end{equation}
In a stationary flow the integrated radial fluxes of mass and energy
are constant in radius over a full sphere, or over an angular domain
with zero net flux through its sides. During a transient their radial
variation follows from the first term of
Eq.~\eqref{eq:physical-energy-mass-balance} and any angular boundary
flux. With axial symmetry the angular momentum flux is also constant.
Including radiation, the radial diagnostics are
\begin{align}
 \dot M(r)&=-\int \sqrt{-g}\,\rho u^r\,\mathrm d\theta\,\mathrm d\phi,\\
 \dot E_{\rm out}(r)&=-\int\sqrt{-g}\,\mathcal T^r{}_t\,
                      \mathrm d\theta\,\mathrm d\phi,\\
 \dot L_{\rm out}(r)&=\int\sqrt{-g}\,\mathcal T^r{}_\phi\,
                      \mathrm d\theta\,\mathrm d\phi,\\
 \dot E_{\rm net}(r)&=\dot E_{\rm out}(r)+\dot M(r).
\end{align}
Here $\dot M$ is the accretion rate, and
$\dot E_{\rm out}$ and $\dot L_{\rm out}$ are the outward energy and
angular momentum fluxes. The net energy outflow rate
$\dot E_{\rm net}$ excludes the rest-mass energy of the accreting gas
($c=1$).

\subsection{Conservation and Bernoulli integrals for two clocks}
\label{sec:two-clock-conservation}

With distinct clock rates, we must separate the MHD and radiation
contributions to the Killing density of Sec.~\ref{sec:global-conservation}.
We write
$U_\xi=U_{{\rm MHD},\xi}+U_{\gamma,\xi}$, where
$U_{\gamma,\xi}=\sqrt{-g}\,R^t{}_\nu\xi^\nu$.
Dividing the two stress equations~\eqref{eq:two-clock-stresses} by
$a$ and $a'$, respectively, and contracting their sum with $\xi^\nu$
gives
\begin{equation}\label{eq:two-clock-killing}
 \frac{\partial_t U_{{\rm MHD},\xi}}{a}
 +\frac{\partial_t U_{\gamma,\xi}}{a'}
 +\partial_i\Phi_\xi^i=0 .
\end{equation}
For stationary clocks the energy and angular momentum balances thus
follow from Eq.~\eqref{eq:global-killing-charge} with $U_\xi/a$
replaced by $U_{{\rm MHD},\xi}/a+U_{\gamma,\xi}/a'$. The physical flux
$\Phi_\xi^i$ at a given state is unchanged. Time-dependent clocks add
the source
$U_{{\rm MHD},\xi}\partial_t(1/a)+U_{\gamma,\xi}\partial_t(1/a')$
per unit coordinate volume.

Radiation that accumulates in the flow can change the Bernoulli
ratio when $a'\neq a$. The rest-mass balance involves only $a$.
Written in the form of Eq.~\eqref{eq:knuTmunu}, Eq.~\eqref{eq:two-clock-killing}
has the additional source $(1/a-1/a')\partial_t U_{\gamma,\xi}$ on
the right. If $j_\xi^i=\mathcal B_\xi\rho u^i$, so that no energy or angular
momentum crosses the streamlines, and the remaining density
$j_\xi^t-\mathcal B_\xi\rho u^t$ is steady, Eq.~\eqref{eq:killing-streamline}
with this additional source gives
\begin{equation}\label{eq:two-clock-bernoulli}
 \sqrt{-g}\,\rho u^t\frac{\mathrm d\mathcal B_\xi}{\mathrm dt}
 =\left(1-\frac{a}{a'}\right)\partial_t U_{\gamma,\xi}.
\end{equation}
In steady, axisymmetric flow the right-hand side vanishes, and we
recover Eq.~\eqref{eq:killing-surface} on each magnetic surface
carrying poloidal mass flux, provided the total energy or angular
momentum flux is tangent to the surface.

\section{Newtonian limit}\label{sec:newtonian}

In the Newtonian limit, our equations reduce to the time-dilation
method of Ref.~\cite{Hopkins:2025nxt}, except for the magnetic
constraint. Take a weak, static field with zero shift,
$\alpha=1+\Phi_{\rm N}/c^2+O(c^{-4})$ and a spatial metric that is flat
up to $O(c^{-2})$, and
assume that $v^2$, $p/\rho$, $u/\rho$, and $B^2/\rho$ are small
compared with $c^2$. We subtract the rest-mass balance from the
energy balance for $-T_{\rm MHD}^\mu{}_t$
in Eq.~\eqref{eq:physical-mixed-balance} before expanding. The leading
energy density and flux, excluding rest mass and potential energy, are
\begin{align}
 e_{\rm N}&=u+\tfrac12\rho v^2+\tfrac12 B^2,\\
 \bm F_{\rm N}&=(e_{\rm N}+p+\tfrac12 B^2)\bm v
                     -(\bm v\cdot\bm B)\bm B .
\end{align}
The metric source in the spatial momentum equation gives the gravitational force
$-\rho\nabla\Phi_{\rm N}$. The mass balance turns the potential-energy
flux $\Phi_{\rm N}\rho\bm v$ into the work term
$-\rho\bm v\cdot\nabla\Phi_{\rm N}$. In units with $c=1$ the
leading gas and field equations are
\begin{align}
 a^{-1}\partial_t\rho+\bm\nabla\cdot(\rho\bm v)&=0,\\
 \rho(a^{-1}\partial_t+\bm v\cdot\bm\nabla)\bm v
   &=-\bm\nabla p+(\bm\nabla\times\bm B)\times\bm B \nonumber\\
   &\quad-\rho\bm\nabla\Phi_{\rm N}+\bm f_{\rm r},
       \label{eq:newtonian-momentum}\\
 a^{-1}\partial_t e_{\rm N}+\bm\nabla\cdot\bm F_{\rm N}
   &=-\rho\bm v\cdot\bm\nabla\Phi_{\rm N}+q_{\rm r},\\
 \partial_t\bm B&=\mathsf P_{\rm curl}
                    [a\bm\nabla\times(\bm v\times\bm B)] .
       \label{eq:newtonian-induction}
\end{align}
Here $\bm f_{\rm r}$ and $q_{\rm r}$ are the leading physical
radiation momentum and energy sources on matter, with
$q_{\rm r}=-G_{\mathrm{phys},t}$ in these units.

As in Ref.~\cite{Hopkins:2025nxt}, the clock multiplies every flux
divergence and source by the same factor $a$. The difference is the
magnetic field. That work kept $\bm\nabla\cdot\bm B=0$ by divergence
cleaning, whereas here $\mathsf P_{\rm curl}$ enforces it on the scaled
induction rate when $a$ varies in space.

The projection can heat or cool the gas, as in the relativistic
case. Combining the energy, momentum, and magnetic equations gives the
internal-energy balance
\begin{align}
 (a^{-1}\partial_t+\bm v\cdot\bm\nabla)u
   &+(u+p)\bm\nabla\cdot\bm v \nonumber\\
   &=q_{\rm r}-\bm v\cdot\bm f_{\rm r}
      -a^{-1}\bm B\cdot\bm C_B,\label{eq:projected-heating}\\
 \bm C_B&=\partial_t\bm B
         -a\bm\nabla\times(\bm v\times\bm B).\nonumber
\end{align}
The last term transfers energy between the magnetic field and the
gas with a sign that depends on the state,
as in Eq.~\eqref{eq:dilated-gas-entropy}. Total stress conservation
alone therefore guarantees neither an entropy inequality nor a
positive internal energy.

\subsection{Reduced speed of light}\label{sec:newtonian-rsla}

Different clocks for radiation and MHD give the reduced-speed-of-light
approximation.
We apply the extension of Sec.~\ref{sec:two-clocks} in Minkowski
coordinates with constant $a$ and $a'$. In the time $\theta=at$
measured by the MHD observer, photons travel at $\hat c=(a'/a)c$,
which is reduced for $a'<a$. Restoring $c$ in Eq.~\eqref{eq:two-clock-stresses},
the gas and radiation energy balances become
\begin{align*}
 \partial_\theta e_{\rm N}+\bm\nabla\cdot\bm F_{\rm N}&=q_{\rm r},\\
 \frac{c}{\hat c}\partial_\theta E+\bm\nabla\cdot\bm F&=-q_{\rm r}.
\end{align*}
As in Ref.~\cite{Skinner:2013kfa}, the factor $c/\hat c$ multiplies
only the time derivatives of the radiation energy and momentum
densities $E$ and $\bm F/c^2$. The sources and the free-streaming
flux $|\bm F|=cE$ retain the physical speed of light.
Adding the two equations gives the conserved energy density
$e_{\rm N}+(c/\hat c)E$, in agreement with
Eq.~\eqref{eq:two-clock-killing} after subtracting rest mass and
multiplying by $a$. For $a'=a$ we recover $\hat c=c$.

The reduced speed must still exceed the gas signal speeds. For
radiation to cross the domain by free streaming or diffusion in much
less than a gas crossing time, we require
$\hat c\gg v_{\max}\max(1,\tau_{\max})$
[Eq.~(35) of Ref.~\cite{Skinner:2013kfa}], where $v_{\max}$ is the
maximum gas signal speed and $\tau_{\max}$ the largest optical
depth of interest. Sections~\ref{sec:test-pulse} and~\ref{sec:test-acoustic}
illustrate how reducing $\hat c$ affects pulse absorption and the
damping of acoustic waves.

\subsection{Local magnetorotational instability}\label{sec:mri}

We now investigate how time dilation affects the magnetorotational
instability (MRI) in the Newtonian version of the equations. The MRI
drives
angular momentum transport in accretion disks
\cite{1991ApJ...376..214B}. To compare its growth with the orbital
motion, consider an unstratified Newtonian disk
with angular velocity $\Omega(R)$, density $\rho_0$, and a uniform
vertical field $B_z$. For an axisymmetric incompressible mode with
wave vector $(k_x,0,k_z)$, let $\mu=k_z/|\bm k|$ and
$\omega_{\rm A}=k_z B_z/\sqrt{\rho_0}$. The shear
$q_{\rm sh}=-\mathrm d\ln\Omega/\mathrm d\ln R$ sets the squared
epicyclic frequency $\kappa_{\rm ep}^2=2(2-q_{\rm sh})\Omega^2$.

Let $a_0(t)$ be the clock at the center of a local patch. For
negligible radiation force and a clock nearly uniform across the
wave packet (i.e., the MRI wavelength $\lambda_{\rm MRI} \ll a/|\nabla a|$), modes proportional to $\exp(\lambda\td\tau)$ with
$\mathrm d\td\tau=a_0(t)\,\mathrm dt$ obey the undilated dispersion
relation (Appendix~\ref{app:mri}),
\begin{align}
 (\lambda^2+\omega_{\rm A}^2)^2
  +\mu^2\kappa_{\rm ep}^2\lambda^2
  -2\mu^2 q_{\rm sh}\Omega^2\omega_{\rm A}^2=0 .
 \label{eq:mri-dispersion}
\end{align}
A positive root $\lambda$ gives an instantaneous growth rate
$s(t)=a_0(t)\lambda$ in simulation time. For $0<q_{\rm sh}<2$,
the fastest mode is vertical and grows at the rate
\begin{equation}
 s_{\max}(t)=a_0(t)\frac{q_{\rm sh}\Omega}{2}.
 \label{eq:mri-coordinate-peak}
\end{equation}
Since $a_0(t)$ also slows the orbital motion, the fastest mode in a
Keplerian disk grows by $3\pi/2$ e-foldings per orbit even when the
clock varies in time.

\begin{figure*}
    \centering
    \includegraphics[width=\textwidth]{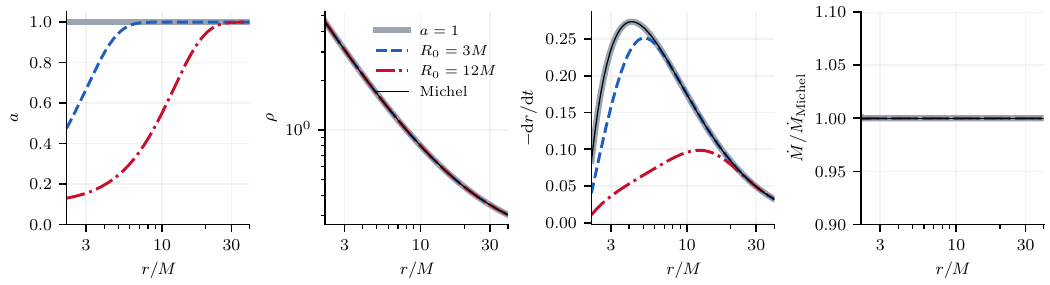}
    \caption{\label{fig:bondi}Michel (relativistic Bondi) accretion at $t=375 r_g/c$, at the maximum
    of the dilation, for $a=1$ and the dilation factors with
    $R_0=3 r_g$ and $12 r_g$, on a grid of $N=1024$ cells. From left to right, the panels show the
    dilation factor, the gas density, the coordinate inflow speed $-\mathrm dr/\mathrm dt$, and
    the mass accretion rate normalized by the Michel value. Thin black
    lines show the Michel solution.}
\end{figure*}

\section{Numerical tests}\label{sec:tests}

We first use six numerical tests with a common clock to assess the properties listed in
Sec.~\ref{sec:overview}. Bondi accretion
(Sec.~\ref{sec:test-bondi}) tests preservation of steady states (\textbf{P3}) and
the hydrodynamic Bernoulli constant (\textbf{P2}). The Alfv\'en wave
(Sec.~\ref{sec:test-alfven}) tests the invariance of local measurements
(\textbf{P5}). The Blandford--Znajek jet~\cite{Blandford:1977ds} (Sec.~\ref{sec:test-bz-jet}) tests
energy and angular momentum conservation (\textbf{P2}) in the MHD sector. The
light beam (Sec.~\ref{sec:test-beam}) tests preservation of physical motion
(\textbf{P4}). The radiative shock (Sec.~\ref{sec:test-radiative-shock}) tests
conservation (\textbf{P1}) and preservation of steady states (\textbf{P3}) with
radiation--matter exchange. The dust shell
(Sec.~\ref{sec:test-dust-shell}) tests that a radiatively driven flow
follows its undilated history in local time (\textbf{P4}).

We then test the extension of Sec.~\ref{sec:two-clocks} in flat spacetime
with different constant clocks for MHD and radiation. Pulse absorption (Sec.~\ref{sec:test-pulse})
tests the relative weights of gas and radiation in
Eq.~\eqref{eq:two-clock-killing}. Damped acoustic waves
(Sec.~\ref{sec:test-acoustic}) test how the ratio $a'/a$ affects the
coupled dynamics.

We used \texttt{H-AMR}~\cite{Liska:2019uqw,Liska:2022jdy} for the
Blandford--Znajek jet test. The other tests use standalone codes written
for this work. Each subsection describes the scheme used in its test.
For the black-hole tests our units of mass, length, and time
are the black-hole mass $M$, $r_g=GM/c^2$, and $t_g=r_g/c$, respectively.
Unless stated otherwise, the tests use a dilation factor of the form
\begin{gather}
 a(t,\bm x)=1-A\,e^{-[d(\bm x)/R_0]^2}\,s_{\rm dil}(t),\label{eq:test-dilation-profile}\\
 s_{\rm dil}(t)=\begin{cases}\sin^2(\pi t/P) & \text{time dependent},\\
 1 & \text{static},\end{cases}\nonumber
\end{gather}
where $d(\bm x)$ is the distance from the center of the dilated region, $R_0$
its width, and $A=0.9$ its depth, so that $a\ge0.1$. A time-dependent
dilation factor returns to $a=1$ every period $P$ and is most dilated
at $t=P/2$ modulo $P$. We give the profile parameters for each test that uses it.

\subsection{HD: Bondi accretion}\label{sec:test-bondi}

We use the relativistic spherical accretion solution of
Michel~\cite{Michel1972} in Schwarzschild spacetime to test whether a
clock that varies in space and time preserves the equilibrium in one
dimension.

We use Schwarzschild coordinates, with lapse
$\alpha=(1-2 r_g/r)^{1/2}$, zero shift, and $\gamma_{\rm ad}=4/3$, on the
radial domain $2.2<r/r_g<40$ with logarithmic spacing, where $r_g = GM/c^2$ is the gravitational radius. The initial state
and the ghost cells at both boundaries hold the transonic Michel solution with
sonic radius $8M$. The flow is supersonic
at the inner boundary. The dilation factor
of Eq.~\eqref{eq:test-dilation-profile} has $d=r$, $P=50\,r_g/c$, and
$R_0=3\,r_g$ or $12\,r_g$. At the center of the innermost cell for
$N=1024$, the minimum values are $0.48$ and $0.13$, respectively. We compare these
two cases with $a=1$.

\begin{figure*}
    \centering
    \includegraphics[width=\textwidth]{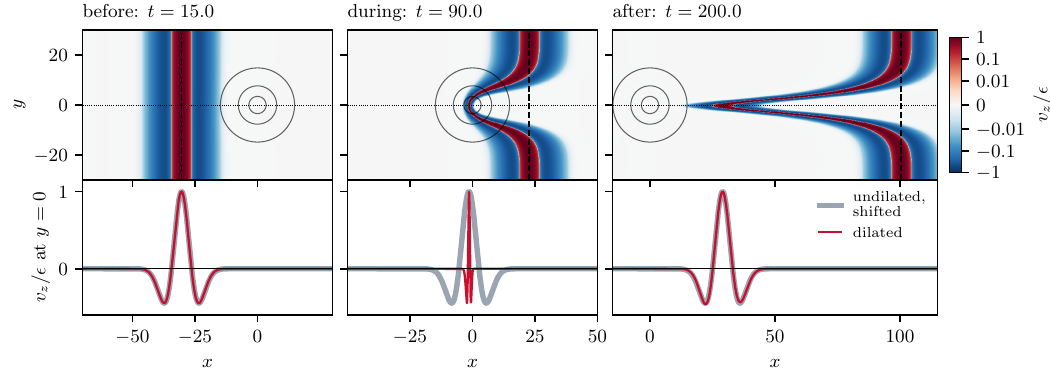}
    \caption{\label{fig:alfven}Shear Alfv\'en packet crossing a dip in
    the static dilation factor with $R_0=10$ (contours at
    $a=0.2$, $0.5$, and $0.9$), before (left), during (middle), and after
    (right) passage. Color shows $v_z/\epsilon$ on a symmetric
    logarithmic scale. Dashed lines mark the undilated packet center,
    $x=-41+c_At$. Bottom: $v_z/\epsilon$ along the axis
    $y=0$ (dotted line in the top panels), compared with the undilated
    profile shifted to the same peak.}
\end{figure*}

Figure~\ref{fig:bondi} shows all three dilation cases at $t=375\,t_g$, at the maximum of the dilation, after the solutions have converged to the
Michel solution at second order. The density and the mass accretion rate
$\dot M$ follow the Michel solution for all three dilation factors. Only the coordinate
velocity $\mathrm dr/\mathrm dt=a\alpha v^r$ changes, by the factor
$a$. The accretion rate is nevertheless unchanged, because the conserved
mass density $\sqrt{-\td g}\,\ov M^t=\sqrt\gamma\,\rho\Gamma/a$ is larger by
$1/a$, which offsets the slower coordinate speed. The radial flux
$\sqrt{-\td g}\,\ov M^r=\sqrt{-g}\,\rho u^r$ is therefore the physical
one. Equivalently, the dilated region holds $1/a$ times more mass but
takes $1/a$ times longer to drain. The rate $\dot M$ is constant in radius even
while $a$ changes in time, as expected from
Eq.~\eqref{eq:physical-energy-mass-balance}. The feedback efficiency
$\eta\equiv\dot E_{\rm net}/\dot M=-0.1718$ for
all three dilation factors, equal to the Michel value $-(h_\infty-1)$,
where $h_\infty$ is the specific enthalpy at large radius. Since
$h_\infty-1\approx c_{s,\infty}^2/(\gamma_{\rm ad}-1)$, $|\eta|$ scales as
the inverse Bondi radius: it is large here because $R_B\approx20M$, and
the same relation gives $|\eta|\sim10^{-5}$ for the
$R_B\approx2\times10^5\,r_g$ of Ref.~\cite{Cho:2023wqr}.

\subsection{MHD: Alfv\'en wave}\label{sec:test-alfven}
Here we follow a shear Alfv\'en packet as it passes a localized dip in the dilation factor. This
tests the local slowdown of the characteristic speeds
(Sec.~\ref{sec:interpretation})
and the projected induction law. We use a flat background with
$\alpha=1$ and $\beta^i=0$, and a static dilation factor
of the form of Eq.~\eqref{eq:test-dilation-profile} with $d=(x^2+y^2)^{1/2}$ and
$R_0=10$, whose minimum is $0.1$ at the origin. The periodic domain
$[-80,80)^2$ is covered by $1708^2$ cells.
The background gas has $\gamma_{\rm ad}=5/3$, $p=10^{-4}$, and
$\rho=1-2.5p$, so that $\rho+u+p=1$, and is threaded by
$\bm B=(1,0,0)$, which gives $c_A=1/\sqrt2$. The initial perturbation is
a $z$-polarized packet,
\begin{equation}
    v_z=\epsilon\left(1-\frac{s^2}{16}\right)e^{-s^2/32},
    \qquad s=x+41,
\end{equation}
with $\epsilon=10^{-6}$ and the $B_z$ of a single right-moving Alfv\'en
mode, periodized over the box.

On this background the fluid equations of Sec.~\ref{sec:final-equations} reduce to
$\partial_t q+a\,\partial_j\bm F^j(q)=0$ for the special-relativistic MHD
conserved variables $q=(\rho\Gamma,S_i,\tau)$ and their fluxes $\bm F^j$.
Here $S_i=T_{\rm MHD}^t{}_i$ and $\tau=-T_{\rm MHD}^t{}_t-\rho\Gamma$.

Figure~\ref{fig:alfven} shows $v_z$ before, during, and after passage.
The Alfv\'en wave perturbation $v_z$ propagates independently along each row of
constant $y$ with $\mathrm dx/\mathrm dt=a\,c_A$
The part of the front that crosses the dip slows down and emerges
delayed with its original profile restored. The front therefore becomes V-shaped, with the
largest delay on the axis, while rows with $|y|\gtrsim25$ are
unaffected. The 1D slices along the axis (bottom panels) show that the
packet is compressed inside the dip. There it moves at $a\,c_A$ and
its wavelength is $a$ times the original. It recovers its original
wavelength after leaving the dip.

\subsection{MHD: Blandford--Znajek jet}\label{sec:test-bz-jet}
A jet powered by a spinning black hole tests the MHD sector in a Kerr
spacetime.
We evolve accretion onto a black hole of spin $a_*=0.9$ in
Kerr--Schild coordinates with $\gamma_{\rm ad}=5/3$, starting from the
prograde torus-like initial condition of Ref.~\cite{Cho:2025lzq}. Initially, the
gas has the temperature and radial velocity of the Bondi
solution with sonic radius $r_s=16\,r_g$ and the Bondi radius
$R_B/r_g\simeq400$.
The density is $\rho\propto f(\theta)(r+R_B)/r$,
with $f=0.01$ within $0.4$ rad of the poles and $f=1$ elsewhere, and the
gas co-rotates with the black hole with $t_g\,u^\phi=0.5\,(r/r_g)^{-3/2}$. A weak,
nearly vertical seed field with $\beta\sim100$ threads the domain. We use this setup because it reproduces
the stable jet of a Fishbone--Moncrief torus~\cite{FishboneMoncrief1976}
almost immediately, without waiting for the gas to reach the black hole (see, e.g., the discussion in
Ref.~\cite{Cho:2025ffs}). The grid has $160\times64\times64$
cells in $(\log r,\theta,\phi)$ over $r_g<r<32768\,r_g$, with an
excised polar cone of $2.8^\circ$ at each pole.

The dilation factor Eq.~\eqref{eq:test-dilation-profile} has $d=r$,
$R_0=10\,r_g$, and $P=500\,t_g$. At the most dilated instant, $a=0.12$
at the horizon.

\begin{figure}
    \centering
    \includegraphics[width=\columnwidth]{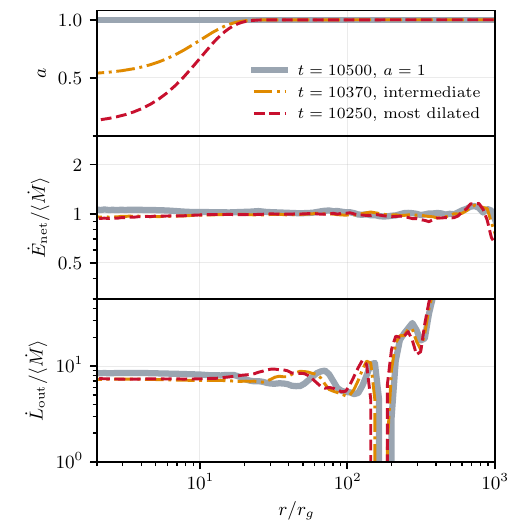}
    \caption{\label{fig:bz-jet-power}Blandford--Znajek jet diagnostics. Dilation factor (top), net energy
    flux $\dot E_{\rm net}(r)$ (middle), and angular momentum flux
    $\dot L_{\rm out}(r)$ (bottom), normalized by the accretion rate
    at $r=5\,r_g$ averaged over one dilation cycle,
    $10^4\,t_g\le t\le10{,}500\,t_g$. The curves show the most dilated
    instant, $t=10{,}250\,t_g$, an intermediate instant, $t=10{,}370\,t_g$, and
    undilated instant, $t=10{,}500\,t_g$.}
\end{figure}

\begin{figure*}
    \centering
    \includegraphics[width=0.93\textwidth]{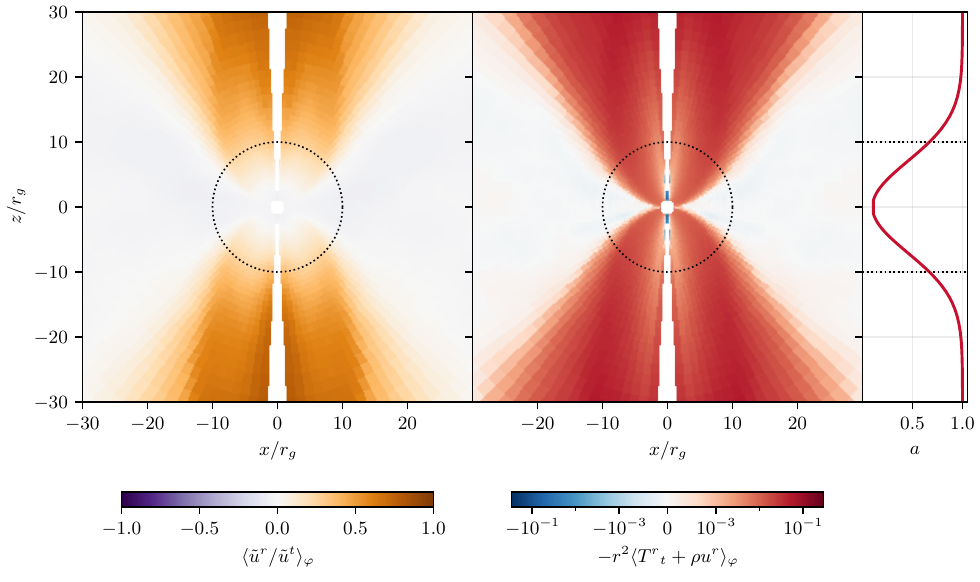}
    \caption{\label{fig:bz-jet-slices}Blandford--Znajek jet at the most
    dilated instant, $t=10{,}250\,t_g$. The azimuthally averaged meridional
    slices show the coordinate radial velocity
    $\td u^r/\td u^t=a\,u^r/u^t$ (left) and the $r^2$-weighted radial
    energy-flux density $-r^2\langle T^r{}_t+\rho u^r\rangle_\varphi$
    (middle), where $T^r{}_t=T_{\rm MHD}^r{}_t$. The right panel shows
    the dilation factor along the polar axis, $a(z)$. The
    dotted circles and lines at $r=10\,r_g$ mark the dilated region.}
\end{figure*}

Figure~\ref{fig:bz-jet-power} shows that $\dot E_{\rm net}$ is constant
in radius at the most dilated instant over
$2r_g<r<20r_g$, where $a$ rises from $0.14$ to $0.98$. No feature
appears where $a$ changes. The profile stays flat
out to a few hundred $r_g$. The
efficiency $\dot E_{\rm net}/\langle\dot M\rangle\sim1$ agrees with
previous time-averaged GRMHD simulations at this spin~\cite{Tchekhovskoy:2012JPhCS,Cho:2025lzq}, although our values are measured instantaneously.

Figure~\ref{fig:bz-jet-slices} shows the flow when the dilation is
strongest. Inside $r\approx10\,r_g$ the coordinate velocity
$\td u^r/\td u^t=a\,u^r/u^t$ is reduced by the factor $a$. The signal speeds are reduced by the same
factor, so the timesteps are longer by
about $1/a$. The middle panel weights the radial energy-flux density
by $r^2$.
The $r^2$-weighted radial energy-flux density remains nearly unchanged across the dilated region consistent with preservation of the steady-state energy outflow (Eq.~\ref{eq:physical-energy-mass-balance})

\subsection{Radiation: Light beam in Schwarzschild spacetime}\label{sec:test-beam}

Here we simulate a light beam bent by gravity~\cite{2013MNRAS.429.3533S} to test the radiation sector in curved spacetime with a radially varying dilation. It tests the effect illustrated in Fig.~\ref{fig:clock-well}: a
gradient of $a$ acts like an additional lapse gradient, so light
transported by the effective Levi-Civita connection $\td\nabla$ would
bend toward small $a$ even where the physical spacetime does not bend
it.

The test setup is as follows. We evolve radiation alone, so the radiation is collisionless and the gray M1 moment
equations (Sec.~\ref{sec:radiation}) contain no exchange terms. We use the equatorial plane
of the Schwarzschild metric in Schwarzschild coordinates, with lapse
$\alpha=(1-2M/r)^{1/2}$ and zero shift. The domain $2.6M<r<3.5M$, $0<\phi<\pi/2$ has $120\times240$ cells.
A beam with $E=1$ and $F^{\hat\phi}=(1-10^{-6})E$ enters tangentially
through the $\phi=0$ boundary over $|r-r_0|<0.05\,\Delta r$, with
$r_0=3M$ and $\Delta r=0.9M$ the radial width of the domain. The rest of
the domain starts empty, and the other boundaries are outflow.

We use a static dilation factor
Eq.~\eqref{eq:test-dilation-profile} with $d=r-r_{\rm in}$ and
$R_0=\Delta r/2$. It is $0.1$ at the inner edge $r_{\rm in}$ and $0.98$
at the outer edge. A static $a$ only rescales $\partial_t$, so the steady
beam should follow the same path as for $a=1$ and take longer to reach
it.

\begin{figure}
    \centering
    \includegraphics[width=\columnwidth]{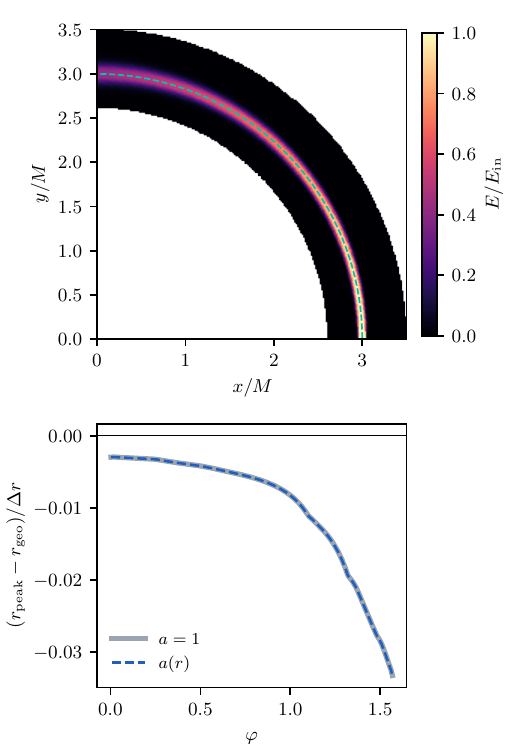}
    \caption{\label{fig:m1-beam}Steady light beam in the equatorial plane
    of the Schwarzschild metric, launched tangentially at $r_0=3M$. Top:
    radiation energy density $E$ for $a=1$, with the null geodesic (dashed).
    Bottom: radial offset of the beam peak from the geodesic, in units of
    the domain width $\Delta r$, for $a=1$ and the static $a(r)$.}
\end{figure}

Figure~\ref{fig:m1-beam} shows the steady beam. In both dilated and undilated cases, the beam
follows the null geodesic closely. This demonstrates that the correction term $\A$ cancels the spurious dilation-gradient force that would otherwise bend the beam farther inward.

\subsection{RHD: Radiative shock}\label{sec:test-radiative-shock}

Here we test the radiation--matter interaction as gas and radiation
reach an equilibrium through absorption and emission across a
stationary radiative shock. A time-dependent dilation factor also
tests the $\sigma$ sources. We use a
gas pressure dominated shock and a radiation pressure dominated shock,
corresponding to tests 2 and 4a of Ref.~\cite{2013MNRAS.429.3533S}.
We use the same initial states, adiabatic index $\gamma_{\rm ad}=5/3$,
gray absorption opacities, and radiation constants, with scattering set
to zero. The radiation starts isotropic in the fluid
frame, with the tabulated fluid-frame energy density on each side. The domain
$[-120,120]$ is covered by $1200$ cells, with the
initial states held fixed at both boundaries.

For a flat background with $\alpha=1$, $\beta^i=0$, and $B=0$, the
final equations (Sec.~\ref{sec:final-equations}) reduce to
special-relativistic gray radiation hydrodynamics in the rescaled
variables. The radiation pressure follows from the M1
closure, and the exchange from the gray four-force of
Eq.~\eqref{eq:radiation-gray-force}.

We compare four dilation factors.
The three spatially uniform choices are $a=1$, $a=1/4$, and
$a(t)=0.7+0.3\cos(t/20)$. The fourth choice is the static
profile of Eq.~\eqref{eq:test-dilation-profile} with $d=|x|$,
$R_0=6$, and $A=0.65$, so $a(0)=0.35$.

\begin{figure*}
    \centering
    \includegraphics[width=\textwidth]{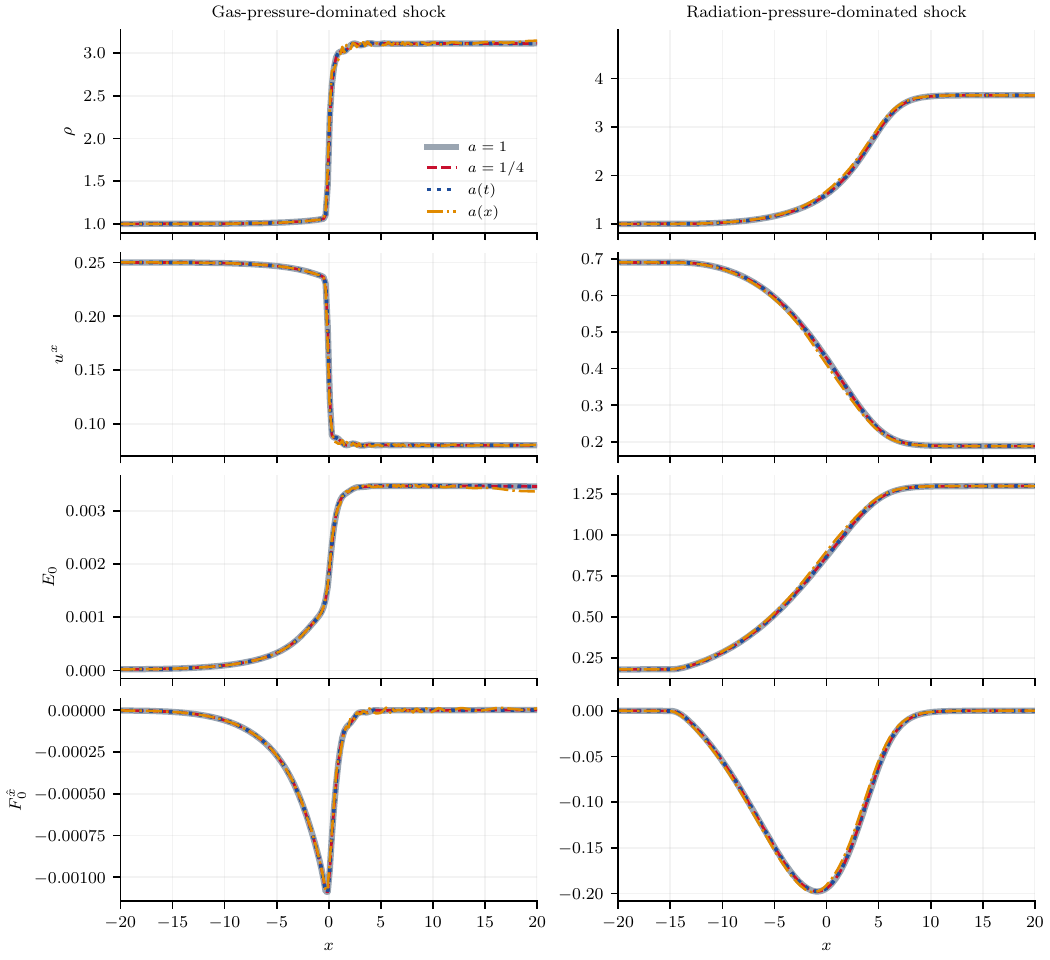}
    \caption{\label{fig:radiative-shock}Gas-pressure-dominated (left) and
    radiation-pressure-dominated (right) radiative shocks, tests 2 and 4a
    of Ref.~\cite{2013MNRAS.429.3533S}, at equal elapsed
    time $\theta=400$ for four dilation factors: $a=1$, $a=1/4$,
    $a(t)=0.7+0.3\cos(t/20)$, and $a(x)=1-0.65\,e^{-(x/6)^2}$. From top to
    bottom, the panels show the gas density, the gas four-velocity, and
    the comoving radiation energy density $E_0$ and flux $F_0^{\hat x}$.}
\end{figure*}

Figure~\ref{fig:radiative-shock} compares the four profiles for each
shock at the same elapsed local time
$\theta(x,t)=\int_0^t a(t',x)\,\mathrm dt'=400$. For the spatially varying clock, each cell is sampled at $t=400/a(x)$. The profiles agree closely across all prescribed dilation choices. Note that in the radiation pressure dominated case, radiation pressure smooths the shock front than in the gas pressure dominated case.

\subsection{RHD: Radiative dust shell}\label{sec:test-dust-shell}

We test the radiation--matter interaction in a dynamical setting,
in which a central luminosity accelerates a dusty shell outward. We adapt the expanding-shell test of
Ref.~\cite{Skinner:2013kfa} to flat spacetime in spherical symmetry. The initial shell has density
$\rho_{\rm d}=e^{-(r-R_{\rm sh})^2/2w^2}/(\sqrt{2\pi}\,w\,r^2)$ with $R_{\rm sh}=1$
and $w=0.06$, in gas with ambient density $\rho_{\rm bg}=10^{-6}$. It starts
at rest and cold, with sound speed $3\times10^{-4}$ and
$\gamma_{\rm ad}=5/3$. Dust and gas share one velocity, and a passive
tracer marks the dusty material, which alone has mass opacity
$\kappa=1$. The inverse mean free path is $\kappa_a+\kappa_s=\rho_{\rm d}\kappa$.
The dust is in radiative equilibrium, so the four-force of
Eq.~\eqref{eq:radiation-gray-force} transfers only momentum and
mechanical work. An isotropic Gaussian source of width $0.125$ and
luminosity $L=4\pi K/\kappa$ with $K=2\times10^{-5}$ sits at the
origin. For a cold, geometrically thin shell at $a=1$, a steady
flux $L/(4\pi R^2)$ gives $\mathrm dR/\mathrm dt=v$ and
$\mathrm dv/\mathrm dt=\kappa L/(4\pi R^2)=K/R^2$.
The domain $0\le r\le3$ has $1024$ uniform cells, a reflecting origin,
and an outflow outer boundary.
Before $t=0$ the radiation relaxes to
its steady field with the gas held fixed.

We compare $a=1$ with the
dilation factor of Eq.~\eqref{eq:test-dilation-profile} with $d=r$,
$R_0=3R_{\rm sh}$, and $P=50$. We evolve both shells to
$\theta(t)=400$.

\begin{figure*}
    \centering
    \includegraphics[width=\textwidth]{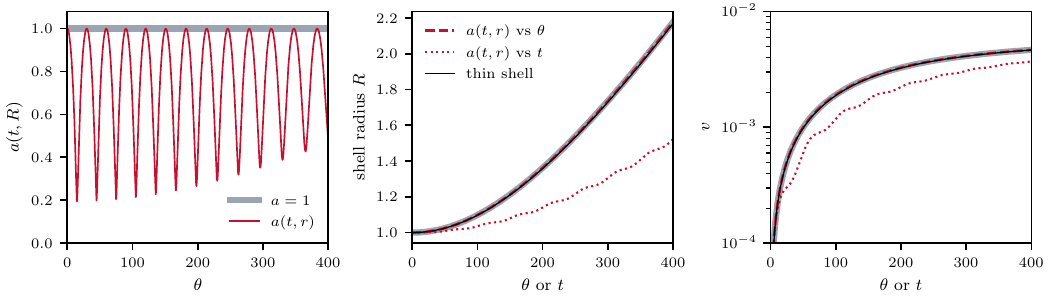}
    \caption{\label{fig:dust-shell}Radiation-driven dust shell for $a=1$
    and the dilation factor with $R_0=3R_{\rm sh}$ and $P=50$, against the
    elapsed local time $\theta$ along the shell. From left to right, the
    panels show the dilation factor at the shell, the shell radius, and
    its velocity. In the middle and right panels the dilated run
    is also plotted against coordinate time $t$ (dotted). For $a=1$,
    $t=\theta$. The thin black lines show the cold thin-shell solution.}
\end{figure*}

Figure~\ref{fig:dust-shell} shows the radius $R$ of the dusty
material, measured at its centroid, and its velocity $v$. Plotted against the
elapsed local time along the shell,
$\theta(t)$, the dilated shell
follows the undilated one. In
coordinate time, the dilated shell lags, periodically slowing down and speeding up as $a$ varies. The dilation factor thus slows the shell's coordinate
evolution without changing its physical history.

\subsection{RHD: Absorption of a radiation pulse}\label{sec:test-pulse}

\begin{figure*}[!t]
    \centering
    \includegraphics[width=\textwidth]{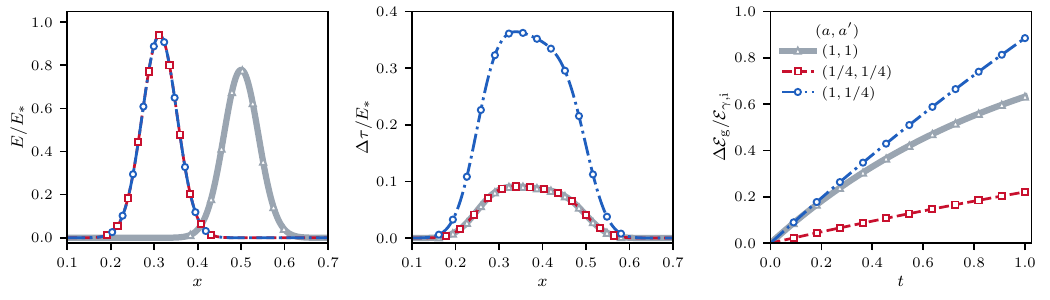}
    \caption{\label{fig:absorbing-pulse}Absorption of a weak
    radiation pulse for three pairs of clock rates $(a,a')$.
    The radiation energy density at $t=1/4$ (left) and the gain in gas
    energy density after the pulse travels $d=1/4$ (middle) are
    normalized by the initial peak $E_\ast$. The right panel shows the
    total energy gained by the gas in units of the initial pulse energy.
    Symbols show the numerical solutions, and lines show the weak-pulse
    predictions.}
\end{figure*}

The next two subsections test different clock rates for MHD and radiation.
We first consider a radiation wave propagating through a fixed,
purely absorbing medium [Sec.~4.1.2 of Ref.~\cite{Skinner:2013kfa}].

To test how much energy the gas gains for $a'\ne a$, we launch
a localized pulse along $+x$ and evolve both the gas and radiation.
We keep $c=1$ and denote the gas energy density excluding rest mass
by $\tau=-T_{\rm MHD}^t{}_t-\rho\Gamma$.
The unmagnetized gas starts at rest with $\rho=1$, $T=10^{-8}$,
$p=\rho T$ and $\gamma_{\rm ad}=5/3$. We take $\kappa_a=1$,
$\kappa_s=0$ and $a_{\rm R}=1$. Initially $F^x=E=E_{\rm i}(x)$, with
\begin{equation*}
 E_{\rm i}(x)=E_\ast\exp\!\left[
 \frac{\cos[2\pi(x-1/4)]-1}{(2\pi w)^2}\right],
\end{equation*}
where $E_\ast=10^{-6}$ and $w=0.04$.

For a weak pulse in cold gas we can neglect gas motion and
thermal emission to leading order. Equation~\eqref{eq:radiation-gray-force}
then gives $G_{\rm phys}^t\simeq G_{\rm phys}^x\simeq\kappa_a E$.
The pulse travels a distance $d=a't$ in MHD time $\theta=at$.
Integrating along the photon trajectory and at fixed $x$, respectively,
gives the radiation energy density and the gain in gas energy
density excluding rest mass,
\begin{align*}
 E(x,t)&\simeq E_{\rm i}(x-d)e^{-\kappa_a d},\\
 \Delta\tau(x,t)&\simeq\frac{a}{a'}\int_0^d
 \kappa_a E_{\rm i}(x-s)e^{-\kappa_a s}\,\mathrm ds .
\end{align*}
With $\mathcal E_{\rm g}=\int\tau\,\mathrm dx$ and
$\mathcal E_\gamma=\int E\,\mathrm dx$, periodicity and
Eq.~\eqref{eq:two-clock-killing} give
\begin{equation}\label{eq:pulse-gain}
 \frac{\Delta\mathcal E_{\rm g}}{\mathcal E_{\gamma,\rm i}}
 =-\frac{a}{a'}\frac{\Delta\mathcal E_\gamma}{\mathcal E_{\gamma,\rm i}}
 \simeq\frac{a}{a'}(1-e^{-\kappa_a d}).
\end{equation}
The first equality holds even when the gas moves and emits.

\begin{figure*}[!t]
    \centering
    \includegraphics[width=\textwidth]{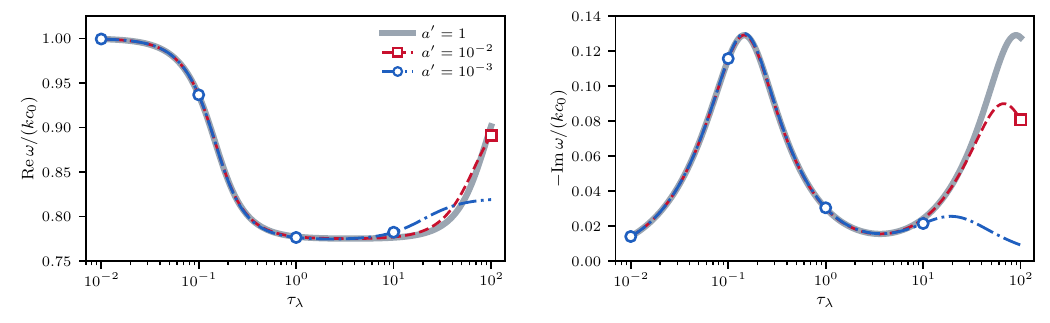}
    \caption{\label{fig:acoustic-waves}Phase speed (left)
    and damping rate (right) of acoustic waves as functions of
    the optical depth per wavelength $\tau_\lambda$. Lines give the
    relativistic predictions of Eq.~\eqref{eq:acoustic-linear} for
    $a=1$ and three radiation clock rates $a'$. Circles ($a'=10^{-3}$)
    and squares ($a'=10^{-2}$) show the numerical values measured over ten
    periods.}
\end{figure*}

In the numerical calculation we retain gas motion and thermal
emission. We solve the special-relativistic gas and gray M1
equations in physical variables. We evolve
$E+F^x$ and $E-F^x$ separately to avoid cancellation near free
streaming. At each stage the gas and radiation receive the
sources $aG_{\rm phys}^\mu$ and $-a'G_{\rm phys}^\mu$, respectively
(Eq.~\ref{eq:two-clock-stresses}).

Figure~\ref{fig:absorbing-pulse} shows that the two pulses with
$a'=1/4$ propagate together even though the gas absorbs energy at
different rates in coordinate time. After traveling $d=1/4$, all
three pulses retain $e^{-1/4}$ of their initial energy. For equal clocks, the gas gains exactly the energy the radiation loses.
For $(a,a')=(1,1/4)$ the pulse takes four times as long to pass
in MHD time and the gas gains four times that energy, as predicted by
Eq.~\eqref{eq:pulse-gain}. Reducing $E_\ast$ by
four in that run matches the weighted radiation energy
$\mathcal E_{\gamma,\rm i}/a'$ of the $a'=1$ run and restores the
equal clock gain.

\subsection{RHD: Damped acoustic waves}\label{sec:test-acoustic}

We use the standing waves of Ref.~\cite{Skinner:2013kfa}
to test how absorption and emission affect sound waves.
The unmagnetized gas is initially at rest in thermal equilibrium
with isotropic radiation, $E_{\rm bg}=a_{\rm R}T_{\rm bg}^4$.
We use $c=1$, $\rho_{\rm bg}=1$, $p=\rho T$ and $\gamma_{\rm ad}=5/3$.
To compare with Ref.~\cite{Skinner:2013kfa} we normalize speeds by
$c_0=(\gamma_{\rm ad}p_{\rm bg}/\rho_{\rm bg})^{1/2}$ and set
\begin{equation*}
 \frac{c}{c_0}=10^4,\qquad
 \frac{E_{\rm bg}}{\rho_{\rm bg}c_0^2}=10^{-3}.
\end{equation*}
The periodic domain spans one wavelength $\lambda=1$ on 512 cells.
We take $\kappa_s=0$ and $\kappa_a\propto\rho$, varying the optical
depth per wavelength $\tau_\lambda=\kappa_{a,\rm bg}\lambda$
from $10^{-2}$ to $10^2$. We fix $a=1$ and set $a'=10^{-3}$ for
$\tau_\lambda\le10$ and $a'=10^{-2}$ for $\tau_\lambda=100$.

We obtain the reference frequencies by linearizing the relativistic
equations of Sec.~\ref{sec:two-clocks} about this equilibrium.
For perturbations proportional to $e^{i(kx-\omega t)}$ let
$k=2\pi/\lambda$, $s=-i\omega/a$ and $s'=-i\omega/a'$.
The M1 closure gives $\delta P^{xx}=\delta E/3$.
Writing $\delta v=\delta v^x$ and $\delta F=\delta F^x$, the
perturbation of the physical four-force in
Eq.~\eqref{eq:radiation-gray-force} is
\begin{align*}
 \delta G_{\rm phys}^t
 &=\kappa_{a,\rm bg}\left(\delta E-4E_{\rm bg}
 \frac{\delta T}{T_{\rm bg}}\right),\\
 \delta G_{\rm phys}^x
 &=\kappa_{a,\rm bg}\left(\delta F-\tfrac43 E_{\rm bg}\delta v\right),
\end{align*}
where $\delta T/T_{\rm bg}=\delta p/p_{\rm bg}-\delta\rho/\rho_{\rm bg}$.
The gas momentum density varies by $\rho_{\rm bg}h_{\rm bg}\delta v$.
Subtracting the rest-mass balance from the gas energy equation
gives the pressure equation. The five linearized equations are
\begin{equation}\label{eq:acoustic-linear}
\begin{aligned}
 s\,\delta\rho+ik\rho_{\rm bg}\delta v&=0,\\
 s\rho_{\rm bg}h_{\rm bg}\delta v+ik\delta p&=\delta G_{\rm phys}^x,\\
 s\,\delta p+ik\gamma_{\rm ad}p_{\rm bg}\delta v
 &=(\gamma_{\rm ad}-1)\delta G_{\rm phys}^t,\\
 s'\delta E+ik\delta F&=-\delta G_{\rm phys}^t,\\
 s'\delta F+\tfrac13 ik\delta E&=-\delta G_{\rm phys}^x .
\end{aligned}
\end{equation}
For $\kappa_a=0$ the gas modes recover the relativistic sound
speed $c_s=c_0/\sqrt{h_{\rm bg}}$ in MHD time.

We solve Eq.~\eqref{eq:acoustic-linear} for $\omega$ and superpose
the two oppositely propagating acoustic modes to give a fractional
density amplitude of $10^{-6}$. We evolve the nonlinear equations
as in Sec.~\ref{sec:test-pulse}.
From successive density maxima at an antinode we measure the mean
period over ten cycles and fit the exponential decay of the amplitude.

Figure~\ref{fig:acoustic-waves} shows that the phase speed drops
from $c_0$ to $0.78c_0$ as $\tau_\lambda$ increases from
$0.01$ to unity. In all cases the
phase speed and damping rate agree with Eq.~\eqref{eq:acoustic-linear}
at the same $a'$.

\begin{samepage}
At $\tau_\lambda=100$ we have $\hat c=100c_0$, so
the diffusion and sound crossing times are
comparable. The measured phase speed and damping rate are $1.1\%$ and $37\%$
below the $a'=1$ predictions, respectively. Just as in the Newtonian case \cite{Skinner:2013kfa}, this demonstrates that a different clock ($a,a'$) should be used with caution, to ensure that the reduced speed of light is always well separated from the matter dynamics, $\hat c \gg c_s \tau$ (Sec.~\ref{sec:newtonian-rsla}).\par
\end{samepage}

\section{Conclusions}\label{sec:conclusions}

Recent developments have opened an era of multiscale accretion
simulations, which achieve inflow--outflow equilibrium over several
orders of magnitude in radius (multizone \cite{Cho:2023wqr,Cho:2024wsp}, cyclic zoom
\cite{Guo:2025sjb}, and time dilation \cite{Hopkins:2025nxt}).
Out of these, time dilation gives a continuous framework that advances
all radii together, which avoids the issues related to the
discontinuities of the other two methods. Its continuous structure also makes it possible to derive energy conservation laws (global and local) not possible with any of the other methods.
However, since it was first
formulated for Newtonian dynamics, its covariant generalization and
interpretation were not straightforward.

In this paper, we derived a general-relativistic formulation of time dilation
for radiation magnetohydrodynamics from kinetic theory, to study how
compact objects regulate their own gas supply. An effective metric describes the local clocks, which slow the
inner accretion flow by a factor $a$ while the gas continues to evolve at all radii. In
the short-wavelength limit the coordinate speeds of MHD and radiation
waves all scale with $a$. This relaxes the Courant constraint near the
horizon without changing the wave speeds measured by the effective
Eulerian observer. Section~\ref{sec:overview} identifies the
physical properties and consistency conditions that a scale-bridging
model must satisfy: total energy and momentum conservation
(\textbf{P1}), energy and angular momentum along the flow (\textbf{P2}),
preservation of steady states (\textbf{P3}), preservation of physical motion
(\textbf{P4}), and invariance of local measurements (\textbf{P5}).

In deriving the equations from kinetic theory, we introduced a
connection with torsion to cancel the spurious force due to spatial
gradients of $a$. On a stationary
spacetime, free particles then follow their original trajectories in
phase space.

The moments of the kinetic equation give the radiation
hydrodynamic stress balances. The moments of the collision terms give
equal and opposite four-forces on the gas and photons. Since photon
propagation and interactions slow down together, the optical depth through a stationary column of gas is
unchanged.

The evolution of the magnetic field does not follow from kinetic
theory and must be derived separately. Multiplying the induction rate by $a$ would in general violate
the magnetic divergence constraint, so we project this rate onto curls.
The projection preserves the constraint, but it can change the magnetic
energy in the fluid frame, and an ideal Lorentz force cannot account for
this work. We have shown that a family of non-ideal fields and currents
can supply the required four-force while preserving the electromagnetic
stress of ideal MHD.

On a stationary spacetime, the dilated and undilated equations admit the same steady solutions for any spatially and temporally varying $a$. At a given
physical state, the energy and angular momentum fluxes are independent
of $a$. When $k$ is Killing, the clock is time independent, and
external four-forces vanish, the volume integral of the total energy
density weighted by $1/a$ changes only through the physical energy flux
across the boundary.
Axial symmetry gives the corresponding angular momentum balance.

We tested properties \textbf{P1}--\textbf{P5} of Sec.~\ref{sec:overview}
with a series of hydrodynamic (Bondi accretion), MHD (Alfv\'en wave and
Blandford--Znajek jet), radiation (light beam), and radiation
hydrodynamic (radiative shock and dust shell) tests. The radiative
shock conserved energy and momentum (\textbf{P1}). The Bondi flow recovered the Bernoulli constant, and even
at maximum dilation the net energy and angular momentum fluxes of the
Blandford--Znajek jet remained nearly constant across the dilated
region (\textbf{P2}). The
Bondi flow recovered the Michel accretion rate, and the radiative shock
reached its undilated steady state (\textbf{P3}). Dilation preserved the light beam's path, and under
steady illumination the dust shell followed the undilated trajectory in
local time (\textbf{P4}). The Alfv\'en wave kept
its locally measured speed (\textbf{P5}).

We also considered distinct local observers for matter
and radiation. Slowing the radiation clock relative to the gas
recovers the reduced-speed-of-light approximation in the Newtonian
limit \cite{Skinner:2013kfa}. The ratio $a'/a$ preserves the steady states but changes the relative
timescales of the gas and radiation responses.

We note a few points for studying radiative feedback with time
dilation. Radiation from a varying inner source reaches the outer gas
with stretched timing. Pulses
emitted with local period $P_s$ at clock rate $a_s$ arrive at the
undilated gas at intervals $P_s/a_s$. However, when the focus is on the momentum
received by an optically thin layer, the stretched timing does not
matter as long as the layer receives many cycles per response time,
because the mean flux then mainly sets the momentum. The feedback remains quasi-steady
if the photon travel or diffusion time and the equilibration time are
also short compared with the response time of the gas. These timescales
can guide the choice of the inner clock.

Relativistic time dilation lets a single covariant radiation GRMHD simulation bridge
spatial and temporal scales over a vast dynamic range. It does so within a
fully continuous framework derived from first principles, complementing
earlier scale-bridging methods. This opens a new range of problems in accretion onto compact objects
that can be studied self-consistently.

\begin{acknowledgments}
The authors gratefully acknowledge insightful discussions with J. Bardati, P. Hopkins, and A. Tchekhovskoy.
HC acknowledges support from a Sherman Fairchild Postdoctoral Prize Fellowship at Caltech. ERM acknowledges support from the U.S. National Science Foundation {(NSF)} under Grant No. AST-2508940. ERM is also supported by a Research Fellowship from the Sloan Foundation and a William H. Hurt Scholarship at Caltech.
The authors acknowledge OpenAI's Researcher Access Program for providing
access to ChatGPT models. We used OpenAI's ChatGPT 6.1-sol, 6.2-sol,
6.2-astra, and 6.3-astra, as well as Anthropic's Opus 5.5, Fable 5.1,
and Fable 5.2, to edit the manuscript, validate the approach with Mathematica,
and set up some of the numerical test problems.
\end{acknowledgments}

\appendix

\section{Spectral and angular radiative transport}\label{app:spectral_rad}

We derive the two gray radiation balances of
Sec.~\ref{sec:final-equations} from the photon distribution in
Sec.~\ref{sec:full-boltzmann-transport}. We label photons by their
energy in the effective Eulerian frame and evaluate emission,
absorption, and scattering in the gas frame.

\subsection{Spectral and gray transfer}\label{app:spectral-transfer}

We apply the orthonormal-frame conservative transport construction
\cite{Shibata:2014vza,Davis:2019xee,Zhu:2026csw} to the compensated
null characteristics of Sec.~\ref{sec:single-particle}. Let
$\epsilon=-\td n_\mu q^\mu$, $s^\mu=q^\mu/\epsilon=\td n^\mu+\ell^\mu$,
and $e_{\hat b}{}^i$ be a smooth orthonormal spatial triad of
$\gamma_{ij}$. The unit direction $\bm\ell$ on the sphere has components
$\ell^{\hat b}=e_{\hat b}{}^i p_i/\epsilon$. In the normalization of
Sec.~\ref{sec:dilated-boltzmann}, $\mathrm dP=\epsilon\,\mathrm d\epsilon\,\mathrm d\Omega$
and the specific intensity per unit energy is $I_\epsilon=\epsilon^3 f$.
We evolve $\ov{\mathcal U}_\epsilon=\sqrt\gamma\,\ov I_\epsilon$, with
$\ov I_\epsilon=I_\epsilon/a$.

Between collisions the rays satisfy Eq.~\eqref{eq:Vtilde}, with
$\td V^i=a(\alpha\ell^i-\beta^i)$ and $\dot p_i=a\Phi_i$.
Define $D_t=\partial_t+\td V^i\partial_i$ on spacetime fields and
$\mathcal Q=\dot\epsilon/\epsilon$, with dots denoting derivatives
along a ray with respect to $t$. Differentiating
$\epsilon^2=\gamma^{ij}p_i p_j$ and $\ell^{\hat b}$ gives
\begin{align}
    \mathcal Q &=
    \frac{p_i p_j}{2\epsilon^2}D_t\gamma^{ij}
       +\frac{a\gamma^{ij}p_j\Phi_i}{\epsilon^2},
       \label{eq:radiation-redshift}\\
    \dot\ell^{\hat b} &=
    \frac{p_i D_t e_{\hat b}{}^i+a e_{\hat b}{}^i\Phi_i}{\epsilon}
       -\mathcal Q\ell^{\hat b}.
       \label{eq:radiation-angular-drift}
\end{align}
The angular rate is tangent to the unit sphere, and both rates are
independent of $\epsilon$.

Transforming $p_i$ to orthonormal components and then to polar
coordinates gives
$\mathrm d^3p_i=\sqrt\gamma\,\epsilon^2\,\mathrm d\epsilon\,\mathrm d\Omega$.
The photon number density in $(x^i,\epsilon,\bm\ell)$ for the
rescaled distribution is therefore
$\mathcal N_\epsilon=\sqrt\gamma\,\epsilon^2\ov f
=\ov{\mathcal U}_\epsilon/\epsilon$. Its flux in energy is
$\dot\epsilon\mathcal N_\epsilon$. Since
\begin{equation*}
 \epsilon\partial_\epsilon(\dot\epsilon\mathcal N_\epsilon)
 =\partial_\epsilon(\epsilon\mathcal Q\ov{\mathcal U}_\epsilon)
   -\mathcal Q\ov{\mathcal U}_\epsilon ,
\end{equation*}
weighting the transformed Eq.~\eqref{eq:boltzmann_fbar} by
$\epsilon$ gives
\begin{equation}\label{eq:radiation-spectral-transport}
\begin{aligned}
    \partial_t\ov{\mathcal U}_\epsilon
    &+\partial_i(\td V^i\ov{\mathcal U}_\epsilon)
    +\nabla_\Omega\cdot(\dot{\bm\ell}\,\ov{\mathcal U}_\epsilon)\\
    &+\partial_\epsilon(\epsilon\mathcal Q\ov{\mathcal U}_\epsilon)
      =(\mathcal Q-\sigma)\ov{\mathcal U}_\epsilon
        +\mathcal S_\epsilon,\\
    \mathcal S_\epsilon &=
      \sqrt\gamma\,\td\alpha\,\epsilon^2\ov{\C}[\ov f].
\end{aligned}
\end{equation}
Here $\nabla_\Omega\cdot$ is the divergence on the unit sphere. The
energy-space flux redistributes photons among energy bins, and
$\mathcal Q\ov{\mathcal U}_\epsilon$ changes the energy carried by
each photon.

Let $\ov{\mathcal U}=\int_0^\infty \ov{\mathcal U}_\epsilon\,\mathrm d\epsilon$
and assume $\epsilon\mathcal Q\ov{\mathcal U}_\epsilon\to0$
at both endpoints.
The gray equation follows by integration,
\begin{equation}\label{eq:radiation-gray-transport}
\begin{aligned}
    \partial_t\ov{\mathcal U}
    &+\partial_i(\td V^i\ov{\mathcal U})
    +\nabla_\Omega\cdot(\dot{\bm\ell}\,\ov{\mathcal U})\\
    &=(\mathcal Q-\sigma)\ov{\mathcal U}
       +\int_0^\infty \mathcal S_\epsilon\,\mathrm d\epsilon .
\end{aligned}
\end{equation}
On a stationary background with a time-independent spatial triad,
$a$ multiplies both the angular drift and redshift rates.
The explicit $\partial_t\gamma^{ij}$ contribution to the redshift
and the $\partial_t e_{\hat b}{}^i$ contribution to the angular drift
are independent of $a$ [Eqs.~\eqref{eq:radiation-redshift}
and~\eqref{eq:radiation-angular-drift}].

\subsection{Radiation moments}\label{sec:radiation-moments}

The spectral moments in Ref.~\cite{Shibata:2011kx} use the photon
energy in the fluid frame. Here we integrate over directions at fixed
Eulerian energy $\epsilon=-\td n_\mu q^\mu$. The spectral stress is
$\ov R_\epsilon^{\mu\nu}=\int
s^\mu s^\nu\ov I_\epsilon\,\mathrm d\Omega$. Since
$s^t=1/\td\alpha$, weighting Eq.~\eqref{eq:radiation-spectral-transport}
by $s^\nu$ and integrating over directions gives the time and spatial
flux densities $\sqrt{-\td g}\,\ov R_\epsilon^{\mu\nu}$.
Integration by parts on the sphere transfers the angular derivative
to $s^\nu$. Combining this term with the spacetime derivatives of
$s^\nu$ and the redshift source gives
$\dot s^\nu+\mathcal Qs^\nu=-\td\alpha\,\h\Gamma^\nu{}_{\mu\lambda}
s^\mu s^\lambda$, by the null transport law~\eqref{eq:geodesic}.
Adding the Levi-Civita connection on the free index then gives
\begin{equation}\label{eq:radiation-spectral-moments}
\begin{aligned}
    \td\nabla_\mu\ov R_\epsilon^{\mu\nu}
       &+\frac{1}{\sqrt{-\td g}}\partial_\epsilon\mathcal W_\epsilon^\nu\\
       &=\A[\ov R_\epsilon]^\nu-\ov G_\epsilon^\nu
          -\sigma\ov R_\epsilon^{t\nu},\\
    \mathcal W_\epsilon^\nu &=
       \int \epsilon\mathcal Qs^\nu\ov{\mathcal U}_\epsilon\,\mathrm d\Omega,\\
    \ov G_\epsilon^\nu &=
       -\int \epsilon^2\ov{\C}[\ov f]s^\nu\,\mathrm d\Omega .
\end{aligned}
\end{equation}
The spacetime derivative holds $\epsilon$ fixed. Differentiating
$\epsilon=-\td n_\mu q^\mu$ along the compensated ray also gives
$\mathcal Q=-\td\alpha\,s^\mu s^\lambda
\h\nabla_\mu\td n_\lambda$. The energy-space flux therefore depends
on the rescaled third moment,
\begin{equation}\label{eq:radiation-third-moment}
\begin{aligned}
    \frac{\mathcal W_\epsilon^\nu}{\sqrt{-\td g}}
       &=-\epsilon\,\ov M_\epsilon^{\nu\mu\lambda}
                        \h\nabla_\mu\td n_\lambda,\\
    \ov M_\epsilon^{\nu\mu\lambda}
       &=\int s^\nu s^\mu s^\lambda\ov I_\epsilon\,\mathrm d\Omega .
\end{aligned}
\end{equation}
A spectral moment scheme must close this contraction as well as the
spatial pressure. Integrating over a finite energy interval gives
the difference of $\mathcal W_\epsilon^\nu$ at the two bin edges.
Over the full spectrum the endpoint terms vanish and we recover
Eq.~\eqref{eq:divR}. The M1 closure in Sec.~\ref{sec:moment-transport}
then supplies the gray pressure.

The Eulerian energy, flux, and pressure are the angular moments of
$\ov I=\int_0^\infty\ov I_\epsilon\,\mathrm d\epsilon$,
\begin{equation}
\begin{aligned}
    \ov E&=\int\ov I\,\mathrm d\Omega,\qquad
    \ov F^i=\int\ell^i\ov I\,\mathrm d\Omega,\\
    \ov P^{ij}&=\int\ell^i\ell^j\ov I\,\mathrm d\Omega.
\end{aligned}
\end{equation}
These reconstruct $\ov R^{\mu\nu}$ through the Eulerian decomposition
of Sec.~\ref{sec:moment-transport}.

\subsection{Collisions in the fluid frame}\label{app:spectral-collisions}

Write $\td u^\mu=\Gamma(\td n^\mu+v^\mu)$ for the gas four-velocity.
The comoving photon energy is $\epsilon_0=-\td u_\mu q^\mu$.
At each event the Doppler factor $\mathcal D=\epsilon_0/\epsilon$
and the comoving photon path length $\mathrm d\lambda_0$ satisfy
\begin{equation}\label{eq:radiation-comoving-path}
    \mathcal D=\Gamma(1-v_i\ell^i),\qquad
    \frac{\mathrm d\lambda_0}{\mathrm dt}
       =\frac{\epsilon_0}{q^t}=\td\alpha\mathcal D=a\alpha\mathcal D.
\end{equation}
The clock scales the path length available for interaction over a
coordinate step. For example, an absorption coefficient $\kappa_a$
gives optical depth $\int \kappa_a\td\alpha\mathcal D\,\mathrm dt$
along the ray.

Let $\mathcal S_{0,\epsilon_0}[f]$ be the comoving change of specific
intensity per unit path length from collisions for distribution $f$.
A subscript $0$ denotes comoving quantities. Invariance of $I_\epsilon/\epsilon^3$
gives $I_{0,\epsilon_0}=\mathcal D^3 I_\epsilon$, and aberration gives
$\mathrm d\Omega_0=\mathcal D^{-2}\mathrm d\Omega$. The corresponding
gray intensity is $I_0=\mathcal D^4 I$
\cite{Shibata:2014vza,Davis:2019xee,Zhu:2026csw}.
At fixed comoving energy the collisional change of $f$ per unit
path length is $\mathcal S_{0,\epsilon_0}[f]/\epsilon_0^3$.
Multiplication by $\mathrm d\lambda_0/\mathrm d\td\lambda=\epsilon_0$
gives $\C[f]=\mathcal S_{0,\epsilon_0}[f]/\epsilon_0^2$.
The source in Eq.~\eqref{eq:radiation-spectral-transport} is consequently
\begin{equation}\label{eq:radiation-spectral-coupling}
\begin{aligned}
    \ov{\mathcal S}_{0,\epsilon_0}
       &\equiv a^{-1}\mathcal S_{0,\epsilon_0}[a\ov f],\\
    \mathcal S_\epsilon
       &=\sqrt\gamma\,\td\alpha\,\mathcal D^{-2}
          \ov{\mathcal S}_{0,\epsilon_0}.
\end{aligned}
\end{equation}
The operator evaluates the local gas state and the measured spectrum
$I_{0,\epsilon_0}=a\ov I_{0,\epsilon_0}$. Integrating over energy adds
one factor $\mathcal D^{-1}$ since
$\mathrm d\epsilon=\mathrm d\epsilon_0/\mathcal D$ at fixed direction.
Thus the gray collision source is
$\sqrt\gamma\,\td\alpha\,\mathcal D^{-3}\ov{\mathcal S}_0$, where
$\ov{\mathcal S}_0=\int_0^\infty\ov{\mathcal S}_{0,\epsilon_0}\,\mathrm d\epsilon_0$.
Since $s^\mu\mathcal D^{-3}\,\mathrm d\Omega
=(q^\mu/\epsilon_0)\,\mathrm d\Omega_0$, the first angular moment
of the source gives the same gas four-force in either frame.

For thermal emission, absorption, and isotropic coherent scattering
in the fluid frame, the spectral operator is
\begin{equation}\label{eq:radiation-comoving-collisions}
\begin{aligned}
    \ov{\mathcal S}_{0,\epsilon_0}
      &=\kappa_{a,\epsilon_0}
          \left(\frac{B_{\epsilon_0}(T)}{a}-\ov I_{0,\epsilon_0}\right)\\
      &\quad+\kappa_{s,\epsilon_0}
          \left(\frac{\ov J_{0,\epsilon_0}}{4\pi}-\ov I_{0,\epsilon_0}\right).
\end{aligned}
\end{equation}
Here $\kappa_{a,\epsilon_0}$ and $\kappa_{s,\epsilon_0}$ are the physical
inverse mean free paths in the fluid frame, $B_{\epsilon_0}(T)$ is the
Planck intensity at the gas temperature, and
$\ov J_{0,\epsilon_0}=\int\ov I_{0,\epsilon_0}\,\mathrm d\Omega_0$.
Both terms vanish for the isotropic Planck spectrum
$\ov I_{0,\epsilon_0}=B_{\epsilon_0}(T)/a$. Scattering alone
leaves any isotropic spectrum unchanged. For pure absorption the
measured intensity decays at the local rate
$\td\alpha\mathcal D\,\kappa_{a,\epsilon_0}$ per unit coordinate time.

The same collision operator transfers four-momentum to the gas.
The invariant measure in the comoving frame gives
\begin{equation}\label{eq:radiation-four-force-integral}
    \ov G^\mu=-\int \frac{q^\mu}{\epsilon_0}\,
      \ov{\mathcal S}_{0,\epsilon_0}\,\mathrm d\epsilon_0\,\mathrm d\Omega_0 .
\end{equation}

To recover the gas source of Sec.~\ref{sec:radiation-coupling}, write
$q^\mu/\epsilon_0=\td u^\mu+\ell_0^\mu$, with $\ell_0^\mu$ the
unit spatial direction in the gas frame. The angular integral of
the scattering term vanishes at each $\epsilon_0$. Its first
moment is $-\kappa_{s,\epsilon_0}\ov F_{0,\epsilon_0}^\mu$, where
$\ov F_{0,\epsilon_0}^\mu=\int\ell_0^\mu\ov I_{0,\epsilon_0}\,\mathrm d\Omega_0$.
Thus
\begin{align*}
 -\td u_\mu\ov G^\mu
 &=\int_0^\infty\kappa_{a,\epsilon_0}
    \left(\ov J_{0,\epsilon_0}-\frac{4\pi B_{\epsilon_0}}{a}\right)
     \mathrm d\epsilon_0 ,\\
 (\delta^\mu{}_\nu+\td u^\mu\td u_\nu)\ov G^\nu
 &=\int_0^\infty(\kappa_{a,\epsilon_0}+\kappa_{s,\epsilon_0})
    \ov F_{0,\epsilon_0}^\mu\,\mathrm d\epsilon_0 .
\end{align*}
For energy-independent opacities, $\int\ov J_{0,\epsilon_0}
\,\mathrm d\epsilon_0=\ov E_0$ and $4\pi\int B_{\epsilon_0}
\,\mathrm d\epsilon_0=a_{\rm R}T^4$ give Eq.~\eqref{eq:radiation-gray-force}.
With energy-dependent opacities, a gray model must specify how
to evaluate the three integrals weighted by the Planck spectrum,
radiation energy, and radiation flux. If the flux direction varies
with energy, the integrated momentum source need not be parallel
to $\ov F_0^\mu$.

\section{Continuum conservation and stationary solutions}
\label{app:continuum-properties}

\subsection{Stress balance in physical variables}
\label{app:physical-operator}

Let $S^{\mu\nu}$ denote the physical MHD or radiation stress and
$X^{\mu\nu}$ its rescaled counterpart in Sec.~\ref{sec:final-equations}.
With $d_t=a$, $d_i=1$, and $\Delta=\sqrt{-\td g}$, the relation
$q^\mu=p^\mu/d_\mu$ and Eq.~\eqref{eq:clocked-faraday-seed} give
\begin{equation*}
 X^{\mu\nu}=\frac{S^{\mu\nu}}{a d_\mu d_\nu},\qquad
 \Delta X^\mu{}_\nu=\sqrt{-g}\,\frac{d_\nu}{d_\mu}S^\mu{}_\nu .
\end{equation*}
Indices on $X$ and $S$ use $\td g$ and $g$, respectively, with
no sum over free indices. The connection correction
\eqref{eq:clock-stress-source} cancels the term
$\sqrt{-g}\,\chi_\nu S^t{}_t$ from differentiating
$\td g_{\rho\sigma}=d_\rho d_\sigma g_{\rho\sigma}$, leaving
\begin{align*}
 \Delta\left(\tfrac12 X^{\rho\sigma}\partial_\nu\td g_{\rho\sigma}
             +\A[X]_\nu\right)
 &=\tfrac12\sqrt{-g}\,S^{\rho\sigma}\partial_\nu g_{\rho\sigma}\\
 &\quad+\Delta X^\mu{}_\nu\partial_\mu\ln d_\nu .
\end{align*}
The last term cancels the derivative of $d_\nu$ in the flux
divergence. The source $-\sigma\Delta X^t{}_\nu$ cancels the
derivative of $1/d_t$. For a physical four-force density $f_\nu$,
the corresponding source is $\sqrt{-g}\,d_\nu f_\nu$. Dividing
by $d_\nu$ gives
\begin{equation}\label{eq:physical-mixed-balance}
 \frac{\partial_t U_\nu}{a}+\partial_i(\sqrt{-g}\,S^i{}_\nu)
 =\sqrt{-g}\left(\frac{S^{\rho\sigma}\partial_\nu g_{\rho\sigma}}
                         {2d_\nu}+f_\nu\right),
\end{equation}
where $U_\nu=\sqrt{-g}\,S^t{}_\nu$. For $\partial_t g_{\rho\sigma}=0$,
only $\partial_t U_\nu$ carries the factor $1/a$. The same
cancellation in the mass equation follows from
$\Delta\ov M^\mu=\sqrt{-g}\,\rho u^\mu/d_\mu$.

\subsection{Admissible magnetic rates}\label{app:magnetic-fixed-points}

For Eq.~\eqref{eq:induction-flux}, take the closure of curls of
periodic vector potentials, or of curls with vanishing normal
component for fixed boundary fluxes, in the norm induced by
\begin{equation*}
 \langle\bm X,\bm Y\rangle_\gamma
 =\int\gamma_{ij}X^iY^j\sqrt\gamma\,\mathrm d^3x .
\end{equation*}
The orthogonal projection onto this closed subspace is unique.
On a flat periodic box the harmonic fields in the Hodge
decomposition \cite{ArnoldFalkWinther2010} are constant, so the
projection removes the spatial mean as well as the gradient part.
On a stationary background with compatible fixed boundary data,
$\bm\nabla\times\bm Q$ is itself an admissible curl. If the projected
rate vanishes, orthogonality gives
$\langle\bm\nabla\times\bm Q,a\bm\nabla\times\bm Q\rangle_\gamma=0$,
so $\bm\nabla\times\bm Q=0$ since $a>0$. Together with
Eq.~\eqref{eq:physical-mixed-balance}, this establishes \textbf{P3} at each time.

\subsection{Transport along magnetic surfaces}
\label{app:continuum-bernoulli}

Let $Q_\xi^\mu=j_\xi^\mu-\rho u^\mu\mathcal B_\xi$. Along a gas
trajectory, Eq.~\eqref{eq:knuTmunu} and mass conservation give
\begin{equation}\label{eq:killing-streamline}
 \frac{\sqrt{-g}\,\rho u^t}{a}\frac{\mathrm d\mathcal B_\xi}{\mathrm dt}
 =-\frac{\partial_t(\sqrt{-g}\,Q_\xi^t)}{a}
  -\partial_i(\sqrt{-g}\,Q_\xi^i).
\end{equation}
Equation~\eqref{eq:bernoulli-clock-ratio} sets only the normal
flux of $Q_\xi^\mu$ to zero. Its density and tangential flux
can still change $\mathcal B_\xi$.

In stationary, axisymmetric ideal MHD, the homogeneous Maxwell equation
gives $\partial_A\mathcal F_{B\phi}=\partial_B\mathcal F_{A\phi}$ for
poloidal indices $A,B$. Thus locally
$\mathcal F_{A\phi}=\partial_A\Psi$ for a magnetic flux function $\Psi$. For
$\mathcal F_{t\phi}=0$, the ideal condition gives
$\mathcal F_{sB}u^B=0$ for $s=t,\phi$, so $u^A\partial_A\Psi=0$.
On a regular surface carrying poloidal mass flux, the covectors
$\mathcal F_{sB}$ are therefore proportional to $\partial_B\Psi$
in the poloidal plane. Hence
\begin{equation*}
 T_{\rm MHD}{}^A{}_s\,\partial_A\Psi
 =(\rho h u^A u_s+\mathcal F^{AB}\mathcal F_{sB})\partial_A\Psi=0
\end{equation*}
by antisymmetry of $\mathcal F^{AB}$. Only radiation can then
transport energy or angular momentum across the surface.

\subsection{Diffusion across a magnetic surface}\label{app:killing-radiation}

The correction to the trapped radiation current in
Eq.~\eqref{eq:killing-thick} comes from the comoving flux
$F_0^\mu=a\ov F_0^\mu$ and the trace-free comoving pressure
$\pi_0^{\mu\nu}$ of $a\ov R^{\mu\nu}$.
The physical flux components are $F_{0,\rm phys}^\mu=L^\mu{}_\nu F_0^\nu$.
With $\td\xi_\nu=d_\nu g_{\nu\lambda}\xi^\lambda$, the correction to the
poloidal current is
\begin{equation}\label{eq:killing-diffusive-current}
 \delta j_\xi^A=(\td u^A F_0^\nu+F_0^A\td u^\nu
                       +\pi_0^{A\nu})\td\xi_\nu .
\end{equation}
Let $\lambda_{\rm tr}=(\kappa_a+\kappa_s)^{-1}$ and
$\delta=\lambda_{\rm tr}/L_{\rm flow}\ll1$. After angular
relaxation, assume smooth variation on the scale $L_{\rm flow}$
and comoving corrections of order $\delta E_0$. Projecting
$\h\nabla_\nu(a\ov R^{\nu\lambda})=-a\ov G^\lambda$ with
$\Delta_u^{\mu\nu}=\td g^{\mu\nu}+\td u^\mu\td u^\nu$ reduces
the source to $-F_0^\mu/\lambda_{\rm tr}$,
as in Eq.~\eqref{eq:radiation-gray-force}. Keeping the isotropic
stress on the left gives
\begin{equation}\label{eq:killing-diffusion}
 F_0^\mu=-\frac{\lambda_{\rm tr}}{3}
 \left(\Delta_u^{\mu\nu}\partial_\nu E_0+
       4E_0\td u^\nu\h\nabla_\nu\td u^\mu\right)+O(\delta^2 E_0).
\end{equation}
The correction to $\mathcal B_\xi$ is $\delta j_\xi^A/(\rho u^A)$
for the chosen component. It can be large even at high optical
depth when the normal mass flux is small.

\subsection{Magnetic work in the fluid frame}
\label{app:ideal-seed-obstruction}

At fixed composition the first law along the flow relates the specific
entropy $s_{\rm g}$ to the specific internal energy and volume,
\begin{equation*}
 T\td u^\mu\partial_\mu s_{\rm g}
 =\td u^\mu\partial_\mu(u/\rho)
  +p\,\td u^\mu\partial_\mu(1/\rho).
\end{equation*}
Contracting the unrescaled gas balance with $\td u_\nu$ and using
this relation and mass conservation gives
\begin{equation*}
 -\rho T\td u^\mu\partial_\mu s_{\rm g}
 =a\td u_\nu\ov G^\nu+b_{\circ\mu}K_\circ^\mu ,
\end{equation*}
since $\td u_\nu F_\circ^{\nu\lambda}=0$ in Eq.~\eqref{eq:hdivT_EM}.
For arbitrary shift, write $H^{\mu\nu}={}^{*}F_\circ^{\mu\nu}$.
The constraint $\partial_i\mathcal B^i=0$ and
Eqs.~\eqref{eq:seed-induction-rate} and~\eqref{eq:induction-flux}
give
\begin{equation*}
 K_\circ^\mu+k_\nu\Omega^\mu{}_\lambda H^{\lambda\nu}
 =\begin{cases}
    \chi_j H^{jt} & \mu=t,\\
    C_B^i/\td\alpha & \mu=i .
  \end{cases}
\end{equation*}
Using $\Omega_{ti}=-\Omega_{it}=\chi_i$, $\Omega_{ij}=\Omega_{tt}=0$, and
$k_\nu H^{\lambda\nu}=b_\circ^\lambda\td u_t-b_{\circ t}\td u^\lambda$ gives
\begin{equation*}
 b_{\circ\mu}k_\nu\Omega^\mu{}_\lambda H^{\lambda\nu}
 =b_{\circ t}\chi_j H^{jt}.
\end{equation*}
The temporal term thus cancels in the contraction, leaving
$b_{\circ\mu}K_\circ^\mu=b_{\circ i}C_B^i/\td\alpha$. For smooth
flows the entropy balance is therefore
\begin{equation}\label{eq:dilated-gas-entropy}
 \rho T\,\td u^\mu\partial_\mu s_{\rm g}
   =-a\td u_\nu\ov G^\nu-\frac{b_{\circ i}C_B^i}{\td\alpha},
\end{equation}
where $-a\td u_\nu\ov G^\nu=-u_\nu G_{\rm phys}^\nu$ is the
radiative heating rate and the last term is the comoving magnetic work.

\section{Growth of the magnetorotational instability}\label{app:mri}

To derive Eq.~\eqref{eq:mri-dispersion} we keep the background
shear, which drops out of the principal symbol. Consider a
Newtonian, unstratified disk in circular equilibrium with physical
angular velocity $\Omega(R)>0$, constant density $\rho_0$, a uniform
vertical field $B_z\ne0$, and negligible radiation force. Take $x,y,z$
along the radial, azimuthal, and vertical directions in a local patch.
We retain the shear $q_{\rm sh}=-\mathrm d\ln\Omega/\mathrm d\ln R$
and treat it and $\Omega$ as constant coefficients across the patch.
Let $\bm u=\delta\bm v$ and
$\bm b=\delta\bm B/\sqrt{\rho_0}$ be axisymmetric incompressible
perturbations, with $\bm\nabla\cdot\bm u=\bm\nabla\cdot\bm b=0$.

In Eq.~\eqref{eq:newtonian-induction} the curl acts on
$\bm v\times\bm B$ before multiplication by $a$, so field winding
depends on the physical shear $R\,\mathrm d\Omega/\mathrm dR$.
No term proportional to $\Omega\,\partial_R a$ enters the curl.
For a spatially uniform clock the change of variable
$\mathrm d\td\tau=a_0(t)\,\mathrm dt$ removes $a_0$ from both the
momentum and induction equations. Indeed, the projection commutes
with multiplication by $a_0(t)$ and leaves a curl unchanged.
For a smooth axisymmetric clock, let
$L_a^{-1}=\sup_{\rm patch}|\bm\nabla\ln a|$ and consider a packet
of meridional width $W$ satisfying $2\pi/|\bm k|\ll W\ll L_a$.
We also take $W$ small compared with the background scale of the
disk. To leading order we may then use
$a_0(t)=a(t,\bm x_0)$ at the center of the patch. This local
approximation requires the packet to remain in that region during
the measurement.

In the elapsed time $\td\tau(t)=\int_{t_0}^t a_0(t')\,\mathrm dt'$,
take perturbations proportional to $\exp[\lambda\td\tau+i(k_x x+k_z z)]$
with $k_z\ne0$. Define $\mu=k_z/|\bm k|$ and
$\omega_{\rm A}=k_zv_{\rm A}$, where $v_{\rm A}=B_z/\sqrt{\rho_0}$.
In the frame rotating with the patch, the background velocity is
$-q_{\rm sh}\Omega x\,\bm e_y$ per unit $\td\tau$. Linearizing
Eqs.~\eqref{eq:newtonian-momentum} and~\eqref{eq:newtonian-induction}
gives
\begin{align*}
 \lambda\bm u+2\Omega\bm e_z\times\bm u
    -q_{\rm sh}\Omega u_x\bm e_y
   &=-i\bm k\,\delta\Pi+i\omega_{\rm A}\bm b,\\
 \lambda\bm b
   &=i\omega_{\rm A}\bm u-q_{\rm sh}\Omega b_x\bm e_y ,
\end{align*}
where $\delta\Pi=(\delta p+B_z\delta B_z)/\rho_0$.
Both terms in the induction equation are transverse to $\bm k$.
The projection perpendicular to $\bm k$ eliminates $\delta\Pi$
from the momentum equation and multiplies the radial Coriolis
term by $1-k_x^2/|\bm k|^2=\mu^2$.
The radial and azimuthal equations are
\begin{align*}
 \lambda u_x &=2\mu^2\Omega u_y+i\omega_{\rm A}b_x,
 & \lambda b_x &=i\omega_{\rm A}u_x,\\
 \lambda u_y &=-(2-q_{\rm sh})\Omega u_x+i\omega_{\rm A}b_y,
 & \lambda b_y &=i\omega_{\rm A}u_y-q_{\rm sh}\Omega b_x .
\end{align*}
The determinant gives Eq.~\eqref{eq:mri-dispersion} with
$\kappa_{\rm ep}^2=2(2-q_{\rm sh})\Omega^2$. For $0<q_{\rm sh}<2$
the two roots in $\lambda^2$ are real and their sum is negative.
Their product is $\omega_{\rm A}^2(\omega_{\rm A}^2-
2\mu^2q_{\rm sh}\Omega^2)$. Thus one root is positive for
$0<\omega_{\rm A}^2<2\mu^2 q_{\rm sh}\Omega^2$.
At the endpoints the mode is marginal. The growing mode
\cite{1991ApJ...376..214B} has
$\lambda=\gamma>0$ with
\begin{align}
 \gamma^2={}&-\omega_{\rm A}^2-\tfrac12\mu^2\kappa_{\rm ep}^2
 +\tfrac12\sqrt{\mu^4\kappa_{\rm ep}^4+
                   16\mu^2\Omega^2\omega_{\rm A}^2}.
 \label{eq:mri-growth}
\end{align}
At fixed $\mu$, setting $\partial\gamma^2/\partial\omega_{\rm A}^2=0$
gives $\omega_{\rm A}^2=\mu^2 q_{\rm sh}(4-q_{\rm sh})\Omega^2/4$
and $\gamma=|\mu|q_{\rm sh}\Omega/2$. The fastest mode is vertical
($k_x=0$), with
\begin{equation}
 \gamma_{\max}=\frac{q_{\rm sh}\Omega}{2}.
 \label{eq:mri-peak}
\end{equation}
The corresponding wavelength is $2\pi/|k_{z,\max}|$, where
$(k_{z,\max}v_{\rm A})^2=q_{\rm sh}(4-q_{\rm sh})\Omega^2/4$.
The local clock rescales the time available for growth while
preserving the unstable band and its fastest wavelength.

Let $\mathcal A(t)$ be the amplitude of a growing mode with local
rate $\gamma$ from Eq.~\eqref{eq:mri-growth}. Its instantaneous
growth rate in coordinate time is
\begin{equation}
 s(t)=\frac{\mathrm d\ln|\mathcal A|}{\mathrm dt}=a_0(t)\gamma .
 \label{eq:mri-instantaneous-rate}
\end{equation}
For a measurement from $t_0$ to $t>t_0$, write the amplification
as $|\mathcal A(t)/\mathcal A(t_0)|=\exp[(t-t_0)s_{\rm eff}(t,t_0)]$.
The effective growth rate over this interval is
\begin{equation}
 s_{\rm eff}(t,t_0)=\frac{\gamma}{t-t_0}\int_{t_0}^t a_0(t')\,\mathrm dt' .
 \label{eq:mri-effective-rate}
\end{equation}
Inserting Eq.~\eqref{eq:mri-peak} into Eq.~\eqref{eq:mri-instantaneous-rate}
gives Eq.~\eqref{eq:mri-coordinate-peak}. Over one orbit,
$\int_{t_0}^t\Omega a_0(t')\,\mathrm dt'=2\pi$, so the fastest
mode grows by $\pi q_{\rm sh}$ e-foldings, or $3\pi/2$ for
Keplerian rotation. The inferred rate is therefore $\gamma$ times the
time average of the clock, even for rapid temporal modulation. For a spatially
varying clock this interpretation applies while the packet samples
$a_0(t)$ to leading order and retains its wave vector.

\bibliography{td}

\end{document}